\documentclass[letterpaper,11pt]{article}
\usepackage{amsmath,amsbsy,amsthm,amssymb}
\usepackage{xspace}
\usepackage{xargs}
\usepackage{authblk}
\newtheorem{theorem}{Theorem}
\newtheorem{proposition}{Proposition}
\newtheorem{lemma}{Lemma}
\newtheorem{corollary}{Corollary}
\newtheorem{remark}{Remark}
\usepackage{graphicx, color, xcolor}
\usepackage{url}
\usepackage[hidelinks]{hyperref}
\usepackage{stmaryrd}
\usepackage{fullpage}
\usepackage{algorithm}
\usepackage{appendix}
\usepackage{footmisc}
\usepackage[noend]{algpseudocode}
\newcommand{\nc}{\newcommand}
\nc\ignore[1]{}
\newcommand{\Prot}[1][\relax]{\ensuremath{\mathsf{#1}}\xspace}
\newcommand{\Pisetupppsc}[2][\relax]%
{\Prot[\textsf{LPrivCh}](#2)}
\newcommand{\Piglobsetupppsc}[2][\relax]{\Prot[\textsf{LPrivCh}]^{\mathsf{\tiny Global}}(#2)}
\newcommand{\Pigenrand}[2][\relax]
{\Prot[RandGen](#2)}
\newcommand{\Pigenrandseed}[2][\relax]
{\Prot[RandGen](#2).\mathsf{GenSeed}}
\newcommand{\Pigenrandnum}[2][\relax]
{\Prot[RandGen](G_u).\mathsf{GenNum}}
\newcommand{\Pithclocmc}[4][\cdot]{\Prot[\textsf{LPrivMC}]_{#2}(#3,#4)}
\newcommand{\Pithclocmccrash}[5][\cdot]{\Prot[\textsf{LPrivMCCrash}]_{#2}(#3,#4,#5)}
\newcommand{\crashlog}[1]{\mathsf{CrashLog}_{#1}}

\newcommand{\polylog}{\textsf{polylog}}
\newcommand{\Exec}{\mathcal{E}}

\newcommand{\Pithcgloblocmc}[3][\cdot]{\Prot[\textsf{LPrivMC}]^{\mathsf{\tiny Global}}(#2,#3)}

\newcommand{\Pithcgloblocmccrash}[4][\cdot]{\Prot[\textsf{LPrivMCCrash}]^{global}(#2,#4,#3)}

\newcommand{\Pilpmis}[2][\relax]{\Prot[\textsf{LPrivMIS}](#2)}

\newlength{\saveparindent}
\newlength{\saveparskip}
\newcounter{ctr}

\newcounter{ectr}

\newenvironment{tiret}{%
\begin{list}{\hspace{1pt}\rule[0.5ex]{6pt}{1pt}\hfill}{\labelwidth=15pt%
\labelsep=3pt \leftmargin=18pt \topsep=1pt%
\setlength{\listparindent}{\saveparindent}%
\setlength{\parsep}{\saveparskip}%
\setlength{\itemsep}{1pt}}}{\end{list}}

\newenvironment{newenum}{%
\begin{list}{{\rm \arabic{ctr}.}\hfill}{\usecounter{ctr}\labelwidth=17pt%
\labelsep=6pt \leftmargin=23pt \topsep=.5pt%
\setlength{\listparindent}{\saveparindent}%
\setlength{\parsep}{\saveparskip}%
\setlength{\itemsep}{5pt} }}{\end{list}}

\newcommand{\Sclpmc}
{\Sim[concurrent\textit{-}lp\textup{-}mc]}

\ifdefined\ShowComment
\def\michele#1{{\color{green}\underline{\textsf{Michele:}}} {\color{blue} \emph{#1}}}
\def\peter#1{{\color{green}\underline{\textsf{Peter:}}} {\color{red} \emph{#1}}}
\def\gopal#1{{\color{red}\underline{\textsf{Gopal:}}} {\color{blue} \emph{#1}}}
\def\fabien#1{{\color{orange}\underline{\textsf{Fabien:}}} {\color{blue} \emph{#1}}}
\def\connor#1{{\color{cyan}\underline{\textsf{Connor:}}} {\color{blue}\emph{#1}}}
\def\juan#1{{\color{cyan}\underline{\textsf{Juan:}}} {\color{blue}\emph{#1}}}
\def\jason#1{{\color{purple}\underline{\textsf{Jason:}}} {\color{purple}\emph{#1}}}
\else
\def\michele#1{}
\def\peter#1{}
\def\gopal#1{}
\def\fabien#1{}
\def\juan#1{}
\def\jason#1{}
\fi
\theoremstyle{definition}
\newtheorem{definition}{Definition}
\newcommand{\Inp}{\mathsf{In}}
\newcommand{\Out}{\mathsf{Out}}
\newcommand{\View}{\mathsf{View}}
\newcommand{\exec}{\mathsf{Exec}}

\newcommand{\poly}{\texttt{poly}}

\begin{document}

\title{Private and Fast Distributed MIS\thanks{An abridged version of this paper appears in {\em Procs. 18th Innovations in Theoretical Computer Science} (ITCS 2027).\jason{full version addition}}}
\author[1]{Fabien Dufoulon}
\author[2]{Juan Garay}
\author[3]{Connor Neibert}
\author[4]{Gopal Pandurangan}
\author[5]{Peter Robinson}
\author[6]{Michele Scquizzato}
\author[7]{Tzu Shen Wang}

\affil[1]{Univ. Bordeaux, CNRS, Bordeaux INP, LaBRI, UMR 5800, France\\
  \texttt{fabien.dufoulon.cs@gmail.com}}
\affil[2]{Texas A\&M University, USA\\
  \texttt{garay@tamu.edu}}
\affil[3]{Department of Computer Science, University of Houston\\
  \texttt{crneiber@cougarnet.uh.edu}}
\affil[4]{Department of Computer Science, University of Houston, USA\\
  \texttt{gopal@cs.uh.edu}}
\affil[5]{Department of Computer Science, Augusta University, Georgia, USA\\
  \texttt{perobinson@augusta.edu}}
\affil[6]{University of Padova, Italy\\
  \texttt{scquizza@math.unipd.it}}
\affil[7]{Texas A\&M University, USA\\
  \texttt{jasonwang017@tamu.edu}}
\date{}

\maketitle

\begin{abstract}
We study distributed network algorithms that guarantee {\em privacy}. We focus on the Maximal Independent Set (MIS) problem, 
one of the fundamental problems in the area. 
For the distributed MIS problem, each node starts with only {\em local knowledge}---i.e., its own ID, degree, and possibly the number of nodes $n$---and the goal is for each node to know whether it belongs to the MIS.
All known distributed MIS algorithms, including Luby's classical algorithm [STOC 1985, SICOMP 1986], {\em do not} ensure 
  privacy in the sense that nodes end up with more knowledge
than their initial local knowledge and their final MIS status.  In particular, upon completion of Luby's algorithm, a node learns the MIS status of all of its neighbors and possibly information about the network's (local) topology.  

In this work, we introduce the notion of {\em Local Privacy} for distributed network algorithms, 
whereby each node learns nothing about its neighbors or the rest of the network, except what is implied by its local initial knowledge and its own output.
A main question driving this work is whether one can design a {\em locally private} distributed algorithm for MIS. We note that the recent significant works on distributed secure (private) network algorithms (e.g., [Parter and Yogev, SODA 2019; Parter, FOCS 2023; Gelles, Komargodski, and Parter, STOC 2026]) assume that nodes have  (initial) knowledge of the entire topology and {\em do not} guarantee local privacy for problems such as MIS that depend on the topology.

Our main result is a 
{locally private} distributed MIS algorithm,
which guarantees that each node learns only its own MIS status and nothing else, except 
for what is implied by its initial knowledge and its own status, at the expense of a slight running-time slowdown with respect to Luby's. We assume that each node is honest-but-curious (i.e., no actively malicious behavior),
is computationally bounded, and does not collude with any other nodes. Our algorithm runs in $O(\polylog(n))$ rounds 
in the LOCAL model of computation. While we focus on 
MIS, our privacy-preserving techniques are generic and can be extended to design fast and locally private distributed algorithms for other graph problems.
\end{abstract}

\thispagestyle{empty}



\setcounter{page}{1}

\section{Introduction}
\label{sec:intro}


In distributed network algorithms, each node typically starts with only some {\em local} information. In fact, a standard assumption
is that each node starts with only the knowledge about itself (i.e., its own ID and initial state),
and the number of edges incident on it (it may know the port numbers of its edges, which are used to send messages to the respective neighbors);
it may not even know the IDs of its neighbors,
nor the port numbers of the other ends of its incident edges.
When the algorithm terminates, each node will know not only its own output but also, usually, the outputs of its neighbors. Moreover, during the course of the algorithm, a node may learn additional information about its neighbors (e.g., their degrees) and possibly beyond them.

To illustrate, consider the Maximal Independent Set (MIS) problem, one of the most extensively studied and central problems in distributed network algorithms. In the MIS problem, each node starts with only {\em local} knowledge, i.e., knowledge only of itself and of its incident edges, and possibly knowledge of $n$, the total number of nodes (or an estimate of it).
At the end of the computation, each node knows whether it belongs to the MIS. By definition of MIS, this obviously implies some knowledge of the output of its neighbors. For example, if a node belongs to the MIS, then none of its neighbors do; similarly, if a node does not belong to the MIS, it knows that at least one of its neighbors does.
However, in all known distributed MIS algorithms that have been studied for over five decades (see, e.g., \cite{Luby86,AlonBI86,Panconesi_1992, Ghaffari_2016_SODA, Barenboim_2016,Pai_2017,Ghaffari_2019_SODA}), including one of the earliest and well-known algorithms due to Luby~\cite{Luby86}, {\em nodes
end up knowing much more than 
what they started with and what their own output implies}. For example, if a node does not belong to the MIS, then it might know 
{\em which} of its incident neighbors belong to the MIS. Further, during the course of the algorithm, they might learn (say, based on the algorithm's communication round in which they come to know their respective MIS statuses) that their degree is more likely to be larger (or smaller)
than their neighbors' degrees. Indeed, this is the case with Luby's algorithm (cf.\ Section~\ref{sec:luby}). Thus, the distributed algorithm {\em reveals} information beyond what is implied by the nodes' initial knowledge and their output.

\subsection{Local Privacy} 
In some settings,  such as a distributed network
of selfish agents or blockchain networks (including those supporting cryptocurrencies), where nodes want to keep their information as private as possible,  such leakage is generally undesirable. Ideally, in such settings, we would like distributed algorithms to guarantee what we call \juan{Added footnote about terminology clash with Differential Privacy.} {\em local privacy}\footnote{Somewhat overloading terminology, as `Local' is also being used in the context of differential privacy (DP), that is sometimes shortened to  `Local Privacy,' beginning with~\cite{DBLP:journals/siamcomp/KasiviswanathanLNRS11} and continuing 
since then. Further, and relatedly, there has been work on 
DP
in the graph setting---e.g.,~\cite{DBLP:conf/uss/ImolaMC21,DBLP:journals/corr/abs-2602-15802}.}, 
where each node {\em only learns (beyond its initial local knowledge) what is implied by its own output and nothing more} (see Section \ref{sec:local_priv} for a formal definition). The reason why we qualify privacy 
as ``local,''
is that this notion (unlike in other related works---see Section \ref{subsec:related-works}) applies to the common assumption in distributed algorithms where a node starts with knowledge of only itself and no knowledge of the topology beyond 
its own neighborhood.
In the MIS problem, this means that each node learns nothing about other nodes (including their output status) or the topology beyond what is implied by its initial knowledge (which determines only its degree) and its own MIS status. (For example, if a node has degree 1, then its MIS status clearly determines that of its only neighbor.) 

To the best of our knowledge, this natural notion of privacy in distributed network algorithms, where each node starts with only local initial knowledge (which is standard), has not been studied before (refer to Section 
\ref{subsec:related-works} for a discussion of related yet distinct 
work).
Other settings where local privacy would be relevant include, for example,
wireless networks, where an MIS computation may happen repeatedly (say, due to dynamic topology changes),
and where a node may not want to reveal how often it enters the MIS (or otherwise)~\cite{dynamicMIS}. 

Thus, a key motivating question for this work is whether one can design a distributed MIS algorithm that guarantees local privacy. 
Furthermore, for problems such as MIS, which admit fast algorithms---i.e., algorithms running in logarithmic or poly-logarithmic (in $n$) communication rounds---we want to ensure privacy without significantly increasing the runtime of the (non-private) MIS algorithm.

\ignore{
\subsection{Privacy in Distributed Network Algorithms}
\label{sec:privacyprior}

\juan{I revised this first paragraph. Not sure we should start with this, but I'm leaving it here for now.}
 The notion of privacy-preserving 
 algorithms  was first addressed in the seminal work of Yao \cite{DBLP:conf/focs/Yao86} and has since  emerged as an important separate area in cryptography under the name {\em secure
multiparty computation} (MPC). 
The seminal protocols  of  Goldreich,
Micali and Wigderson (GMW) \cite{DBLP:conf/stoc/GoldreichMW87}  and 
Ben Or, Goldwasser and Wigderson (BGW) \cite{DBLP:conf/stoc/Ben-OrGW88} give security against both so-called semi-honest (aka ``honest but curious'') and actively malicious participants.
One important difference from the focus of our work is that, in MPC, participants may collude and coordinate their behavior, which is typically modeled by an adversary that may ``corrupt'' and control them.
Nonetheless, in the semi-honest setting, the focus of our work, 
participants correctly execute the protocol, while  being curious to
learn information about other aspects of the computation, such as other participants' 
inputs.
While GMW works in the cryptographic setting and, in the semi-honest case, can tolerate an adversary that controls up to $n-1$ nodes (where $n$ is the total number of nodes), BGW works in the information-theoretic setting, where the adversary can be computationally unbounded and control up to half of the nodes. Most of the work in MPC, however, 
(including GMW and BGW) has focused on {\em complete networks} where nodes
compute an output that is a function of their inputs, and the goal is for each node to know the output (either public or its own) while {\em keeping the inputs of all other nodes private (hidden)} (except of course if they are revealed by the outcome of the computation itself). 

The specific notion of privacy in distributed graph (network) algorithms, as addressed in our paper, is relatively new. 
To our knowledge, the first 
work addressing this topic is by Parter and Yogev~\cite{ParterY19a}, who introduce a framework for preserving privacy in distributed graph algorithms---see also the follow-up works \cite{ParterY19a,Parter23}. Their main result is 
a general compiler that takes any ``natural''\footnote{They call a distributed algorithm ``natural'' 
if the local computation at each node can be performed in polynomial time~\cite{ParterY19}.} non-private distributed algorithm that runs in $r$ rounds and turns it into a privacy-preserving algorithm that runs in $\tilde{O}(r \cdot D \cdot \poly(\Delta))$ rounds, where $\Delta$ is the maximum degree in the graph and $D$ is its diameter.\footnote{In a subsequent work~\cite{Parter23}, the diameter is replaced by a parameter called the ``short-cut quality'' which is at least the diameter (this also leads to a contributing a $O(2^{\log n})$ factor to the run time).} 
As a result, the  privacy-preserving algorithm of \cite{ParterY19}  incurs a 
diameter-factor overhead, which, 
when applied to fast (non-private) algorithms such as Luby's MIS algorithm, 
will result in significant overhead.  But more importantly, as we discuss below, {\em their notion of privacy is not relevant to problems such as MIS, vertex cover, or maximal matching, where the input is the graph topology itself}. This is in contrast to the notion of local privacy as 
defined in this paper. 

In the notion of privacy initiated by the work of Parter and Yogev \cite{ParterY19a} (and also adopted in
subsequent works \cite{ParterY19a,Parter23}) for distributed algorithms,  the key goal is to keep the {\em inputs of the respective nodes} private. To give a canonical example, suppose we are given a network 
$G=(V, E)$ of $n$ nodes
where each node $v \in V$ has an associated input value $x_v$ and the goal is to compute the average
of all the node values ($\frac{1}{n}\sum_{v \in V}x_v$), i.e.,   at the end all nodes should know the the average. A privacy-preserving algorithm (as in Parter and Yogev's work \cite{ParterY19}) will accomplish this, without revealing any information about the respective node's {\em input values}. 
The privacy of their compiled algorithm is {\em information-theoretic} but holds only against a {\em semi-honest} adversary that controls a single node in the network (in other words, one can think of each node as a semi-honest adversary that does not collude with any other nodes). (They also study a more general adversary that controls a subset of $f > 1$ nodes, which is also studied in later works \cite{GellesKP26,}.) In our work, we also assume a semi-honest adversary that controls a single node in the network. However, our privacy is under cryptographic assumptions (cf. Section \ref{sec:}).

A {\em major assumption of their work \cite{ParterY19} (and also the works of \cite{}) is that the (entire)  graph topology is assumed to be common knowledge of all the nodes
in the network}. This assumption makes privacy guarantees for fundamental problems such as MIS, vertex cover, and maximal matching less meaningful, since the output for such problems depends (almost entirely) on the topology (save for the algorithm's random choices, if it is randomized). For one, if each node knows the entire topology, then there is nothing to hide for {\em deterministic} algorithms, as the output is deterministically fixed\cite{ParterY19}. For randomized algorithms on problems such as MIS, the approach guarantees only the privacy of the respective nodes' random choices. 
But note that this approach falls well short of local privacy requirements. 
In particular, if nodes know the global topology, then {\em even for randomized algorithms}, it is easy for some nodes to learn the output states of other nodes, including those beyond their neighborhood (e.g., 2-hop neighbors). For example, consider
the cone graph:  $C = (V,E)$, where $V = \{u_0,u_1, \dots, u_{2k}\}$, for some $k \geq 1$, and 
$E = \{(u_i,u_j) | i,j > 0\} \cup \{(u_0,u_i) | 0 < i \leq  k\}$ \cite{}.
That is, $C$ consists of a clique among the nodes $u_1$ to $u_{2k}$, as well as an edge from $u_0$ to every node from $u_1$ to $u_k$. It is easy to see that any {\em distributed} MIS algorithm (including randomized algorithms) that operates on this topology has the property that
if any node, say, $z$ in the set $\{u_{k+1}, \dots, u_{2k}\}$ belongs to the MIS, then $u_0$ also belongs to the MIS. Thus $z$
has knowledge of the MIS status of $u_0$ even though it is not a neighbor of $z$. In other words, allowing global topological knowledge as
assumed in the line of work initiated in \cite{ParterY19} {\em does not} lead to local privacy as defined in our paper.

} 

\subsection{Our 
Contributions}
\label{sec:result}
A 
conceptual contribution of this paper is positing a formal notion
of {\em local privacy} for distributed network algorithms (Section \ref{sec:local_priv}).
After presenting a number of (locally private) number of building blocks, which may be of broader applicability beyond MIS in Section~\ref{subsec:subprot-lpc},
we 
present our main result (Section \ref{sec:privatemisalgo}):  A (fast) distributed MIS algorithm that guarantees 
the proposed notion; that is, upon completion,
each node learns nothing except its own output and
the information implied by its output and its initial knowledge (which might include $n$). \juan{Revised:} Our algorithm runs 
in $O(\log^2 n)$ fixed number of rounds in the LOCAL model of computation. 
Regarding the adversarial model,
we assume that each node is honest-but-curious (aka ``semi-honest''),
is computationally bounded, and does not collude with any other nodes. 
In terms of cryptographic assumptions, we assume oblivious transfer (OT) 
\cite{DBLP:journals/iacr/Rabin81,DBLP:conf/crypto/LempelGE82} and public key encryption~\cite{DBLP:journals/tit/DiffieH76}, but no PKI (public-key infrastructure) setup.
The privacy-preserving techniques we develop are generic (cf. Section \ref{subsec:subprot-lpc}) and can be extended to design fast and private distributed algorithms for other  problems. 

\subsection{High-Level Overview of our Approach}

Our approach is based on the well-known (non-private) algorithmic approach to MIS due to Luby~\cite{Luby86}, which at a high level
works as follows. In each round, every 
node draws a fresh random value and compares it against the random values drawn by its neighbors. A node joins the MIS if and only if its value is strictly smaller than those of all its neighbors. It then broadcasts to its neighbors whether it has been elected; if any of those received messages signal an election into the  MIS, the receiving node is eliminated from further consideration. A node terminates once it knows its final status: Either it has been elected into the MIS, or it has been eliminated.
It has been shown in~\cite{Luby86} that, within a number of communication rounds logarithmic in the number of nodes, this algorithm terminates with high probability. We note that Luby's protocol requires nodes to communicate their  MIS membership to their neighbors, revealing exactly which neighbors are in the MIS (and what rounds they join), a privacy leakage we seek to prevent. 

At a high-level, we achieve local privacy by ``compiling'' the  MIS computation above 
into a circuit,
which we then evaluate using a secure 2-party computation (2PC) protocol~\cite{DBLP:conf/focs/Yao86,DBLP:conf/stoc/GoldreichMW87} (see Section~\ref{subsec:crypto-prelim}).
Specifically, with 
2PC, a node only learns 
whether its chosen random value is smaller than all of its neighbors' random values, rather than the individual pairwise comparison results, and whether at least one of its neighbors has been elected, rather than which specific neighbor is elected.


However, this introduces another challenge. Recall that when a node $u$ is selected, all of its neighbors are eliminated. Whether $u$ is selected can be determined by comparing $u$'s random value with every node's value in its immediate neighborhood. In the standard Luby 
algorithm, $u$ learns the outcome and broadcasts to all its neighbors whether it has joined the MIS. However, for 
reasons that we will elaborate on later, the result must remain 
hidden until the algorithm's final round---meaning that {\em even $u$ itself} does not have access to the result during intermediate rounds.
We address this as follows. As described in the previous paragraph, each node $u$ compares its random number against each of its neighbors, and each comparison result is secret-shared between $u$ and the corresponding neighbor. If each neighbor then locally broadcasts its share of the result to all the other nodes in the neighborhood, every node in the neighborhood collectively holds enough information to run a secure 2-party computation with $u$ and get the secret share of $u$'s state, which it will then use
 to update its own state.

To enable each node in $u$'s {\em neighborhood} to locally broadcast its secret share to all other nodes in the neighborhood---excluding $u$ itself, which must not learn the result until the final round---we construct point-to-point private and anonymous channels that use $u$ as a {\em relay} to route each secret share to its intended recipient. This gives rise to a star-topology substructure embedded in the graph, with $u$ acting as the {\em center node} relaying messages to its immediate neighbors. In Section~\ref{subsec:subprot-lpc}, we demonstrate how this construction prevents $u$ from learning the content of any relayed message, while also ensuring that no node in the neighborhood learns anything about the topology beyond the fact that it is sending a message to someone within $u$'s neighborhood---without knowing the identity of the recipient. We show that this satisfies the local privacy property (Section~\ref{sec:local_priv}).

We now explain why we require that each node learn whether it is in the MIS only at the {\em final round} of the computation. This restriction is essential  since the round at which a  node learns its status can itself 
reveal information about the graph topology. 
Note that  nodes ``compete'' with their neighbors for MIS membership; therefore, the fact that a node is selected to be in MIS implies 
that none of its neighbors are selected. 
Since a node is more likely to be selected when its neighbors are eliminated early, and a neighbor is more likely to be eliminated early when it has many neighbors of its own (having more neighbors increases the chance that at least one of them draws a smaller random value). Thus, being elected in an early round would reveal  
information about the graph's topology (in particular, the likelihoods of its neighbors' degrees), which we would like to remain unknown.
Therefore, in our 2PC computation, the result is only revealed at
the protocol's very last round\footnote{We give an example of what can go wrong with early termination in Appendix~\ref{appendix:privacy-leak-early-term}.},
\juan{Added:} which brings us to the run-time slowdown mentioned above. Recall that Luby's algorithm runs in {\em expected} $O(\log n)$ iterations, with different nodes determining their MIS status in potentially different rounds. In our approach, we enforce {\em simultaneous} termination  (except with negligible probability) by all nodes by running the algorithm for a fixed $O(\log^2 n)$ rounds\footnote{In fact, $\omega(\log n)$ would do---see Section~\ref{sec:privatemisalgo} for details.}

\ignore{
In addition 
our 2PC protocol design is such
that each node 
continues to send 
``dummy'' random values 
in rounds after it has obliviously decided its final state, thus ensuring 
that it does not compete with nodes that have not yet decided 
their status.
}
\ignore{Different secure 2PC approaches in terms of circuit representation (arithmetic or boolean)
are best suited in terms of efficiency for 
different types of 
operations. We therefore leverage each where it is most efficient: The `GMW' protocol~\cite{DBLP:conf/stoc/GoldreichMW87} for arithmetic and bitwise logic operations over bit-encoded values, and Yao's garbled circuit~\cite{DBLP:conf/focs/Yao86} approach for secure integer comparisons. We also use techniques to convert between Yao's secret sharing and GMW's bit secret sharing~\cite{DBLP:conf/ndss/Demmler0Z15}.
}

Furthermore, {\em unlike} standard secure multi-party computation (MPC)~\cite{DBLP:conf/focs/Yao86,DBLP:conf/stoc/GoldreichMW87},
where each node holds its own input, we prevent a node from knowing its own random number. 
The reason is that if a node were to observe that it holds a small random number in round $i$, and subsequently finds itself not elected into MIS in the last round, then it can infer that it was likely eliminated in some early round $j$, $j<i$, which,  
in turn, 
leaks information about the neighbors' degrees, as discussed earlier.
Therefore, we have a node holding $r^0$, and each of its neighbors individually holding $r_1$, with the random number $r = r^0 \oplus r^1$---i.e., 
no node knows its own random number.
This secret-sharing step enables us to run 
multiple separate 2PCs between the node and each of its neighbors, yielding a secret-shared integer-comparison result.
For efficiency, we employ a constant-round 2PC protocol between the center node and each of its neighbors,
resulting in a 
compiled 
\juan{Changed MIS to comparison:} comparison protocol 
suffering
a small constant blowup with respect to 
its non-private version.

\juan{Commented out the crash-tolerant variant.}
\ignore{
\jason{added the crash-tolerant properties}
Beyond efficiency, focusing on privacy-preserving graph algorithms under local privacy yields stronger guarantees than general topology-hiding computation (\cite{DBLP:conf/tcc/MoranOR15} and follow-ups). In particular, it has been established in~\cite{DBLP:conf/tcc/LaVigneZMMMT18} that, in the presence of crash failures, general topology-hiding computation leaks an arbitrary fraction of one bit of information.
In contrast, as we show in Section~\ref{subsec:crash-tolerant} and Appendix~\ref{appendix:crash-tolerant}, our locally private communication protocol tolerates crash failures without any information leakage.
} 

Lastly, we adapt the simulation-based 
framework of~\cite{DBLP:journals/joc/Canetti00} to derive a light-weight simulation 
approach tailored to our setting, which is sufficient to establish our protocol's privacy guarantees (see Section~\ref{subsec:related-works} for a discussion of related simulation-based frameworks).

\subsection{Related Work}
\label{subsec:related-works}

\ignore{As discussed earlier, a closely related prior work that we are aware of
in the distributed algorithms literature is the line of work initiated
by Parter and Yogev \cite{ParterY19} and studied in subsequent works~\cite{ParterY19,ParterY19a,Parter23,GellesKP26}.
} 

Privacy in distributed graph 
algorithms has also recently
been addressed by Parter and Yogev~\cite{ParterY19a} (see also follow-up works~\cite{ParterY19,ParterY19-1,Parter23,hitron,hitron1,hitron2,GellesKP26} and the references therein), in a similar adversarial model as ours---semi-honest participants/nodes that do not collude with each other. 
The main result in~\cite{ParterY19a} is 
a general compiler that takes any ``natural''\footnote{They call a distributed algorithm ``natural'' 
if the local computation at each node can be performed in polynomial time~\cite{ParterY19}.} non-private distributed algorithm that runs in $r$ rounds and turns it into a privacy-preserving algorithm that runs in $\tilde{O}(r \cdot D \cdot \poly(\Delta))$ rounds, where $\Delta$ is the maximum degree in the graph and $D$ is its diameter.\footnote{In a subsequent work~\cite{Parter23}, the diameter is replaced by a parameter called the ``short-cut quality'' which is at least the diameter (this also leads to contributing a $O(2^{\log n})$ factor to the run time).} 
As a result, the  privacy-preserving version of the algorithm(s) in
\cite{ParterY19a}  {\em incur at least a 
diameter-factor overhead}, which, 
when applied to fast (non-private) algorithms such as Luby's MIS algorithm, 
will result in a significant overhead.  But perhaps more importantly, 
their notion of privacy is akin to the one in MPC, in that the key goal is to keep the {\em inputs} of the respective nodes hidden. (To give a canonical example for such an MPC problem, suppose we are given a network 
$G=(V, E)$ of $n$ nodes
where each node $v \in V$ has an associated input value $x_v$ and the goal is to compute the average
of all the node values ($\frac{1}{n}\sum_{v \in V}x_v$); i.e.,   at the end all nodes should only know the average and no other inputs besides their own.)

An important assumption to note in Parter and Yogev's work \cite{ParterY19a} (and also assumed in subsequent works \cite{ParterY19,ParterY19-1,Parter23,hitron,hitron1,hitron2,GellesKP26}), in contrast to our work, is that 
the {\em (entire)  graph topology is assumed to be common knowledge of all the nodes}
in the network,
and as such not relevant to problems such as MIS, vertex cover, or maximal matching, where the input to the algorithm is 
(local aspects of) 
the graph topology itself, and 
in contrast to the notion of Local Privacy 
defined in this paper. 
For one, if each node knows the entire topology, then there is nothing to hide for {\em deterministic} algorithms, as the output is deterministically fixed~\cite{ParterY19a}. For randomized algorithms on problems such as MIS, the approach guarantees only the privacy of the respective nodes' random choices~\cite{ParterY19a}. 
But note that this  falls well short of local-privacy requirements. 
In particular, if nodes know the global topology, then {\em even for randomized algorithms} with private random choices, it is easy for some nodes to learn the output states of other nodes, including those beyond their neighborhood (e.g., 2-hop neighbors). For example, consider
the cone graph:  $C = (V,E)$, where $V = \{u_0,u_1, \dots, u_{2k}\}$, for some $k \geq 1$, and 
$E = \{(u_i,u_j) | i,j > 0\} \cup \{(u_0,u_i) | 0 < i \leq  k\}$ \cite{FNSW14}.
That is, $C$ consists of a clique among the nodes $u_1$ to $u_{2k}$, as well as an edge from $u_0$ to every node from $u_1$ to $u_k$. It is easy to see that any {\em distributed} MIS algorithm (including randomized algorithms) that operates on this topology has the property that
if any node, say, $z$ in the set $\{u_{k+1}, \dots, u_{2k}\}$ belongs to the MIS, then $u_0$ also belongs to the MIS. Thus, $z$
learns the MIS status of $u_0$ even though it is not a neighbor of $z$. 

We note that the privacy guarantee of \cite{ParterY19a} (and the subsequent follow-up works mentioned earlier) is {\em information-theoretic} but holds only against a {\em semi-honest} adversary that controls a single node in the network (in other words, one can think of each node as a semi-honest adversary that does not collude with any other nodes).\footnote{A more general adversary that controls a subset of $f > 1$ nodes is also studied (see \cite{Parter23,GellesKP26} and 
references therein). There are also works on
secure solutions in the presence of adversarial edges controlled
by an eavesdropping adversary \cite{hitron2,hitron1}. These can be viewed as the edge-analog of the semi-honest node setting.} In our work, we also assume a semi-honest adversary that controls a single node in the network. However, our privacy notion is achieved under cryptographic assumptions.

\ignore{
A {\em major assumption of their work \cite{ParterY19} (and also the works of \cite{}) is that the (entire)  graph topology is assumed to be common knowledge of all the nodes
in the network}. This assumption renders privacy guarantees of fundamental problems such as MIS, vertex cover, and maximal matching  less meaningful, since the output for such problems depends (almost entirely) on the topology (save for the random choices of the algorithm, if it is randomized). For one, if each node knows the entire topology, then there is nothing to hide for {\em deterministic} algorithms, as the output is deterministically fixed\cite{ParterY19}. For randomized algorithms on problems such as MIS, the approach guarantees only the privacy of the respective nodes' random choices. 
But note that this approach falls well short of local privacy requirements. 
In particular, if nodes know the global topology, then {\em even for randomized algorithms}, it is easy for some nodes to learn the output states of other nodes, including those beyond their neighborhood (e.g., 2-hop neighbors). For example, consider
the cone graph:  $C = (V,E)$, where $V = \{u_0,u_1, \dots, u_{2k}\}$, for some $k \geq 1$, and 
$E = \{(u_i,u_j) | i,j > 0\} \cup \{(u_0,u_i) | 0 < i \leq  k\}$ \cite{}.
That is, $C$ consists of a clique among the nodes $u_1$ to $u_{2k}$, as well as an edge from $u_0$ to every node from $u_1$ to $u_k$. It is easy to see that any {\em distributed} MIS algorithm (including randomized algorithms) that operates on this topology has the property that
if any node, say, $z$ in the set $\{u_{k+1}, \dots, u_{2k}\}$ belongs to the MIS, then $u_0$ also belongs to the MIS. Thus $z$
has knowledge of the MIS status of $u_0$ even though it is not a neighbor of $z$. In other words, allowing global topological knowledge as
assumed in the line of work initiated in \cite{ParterY19} {\em does not} lead to local privacy as defined in our paper.
} 

In the cryptographic literature,
a related line of research is
{\em topology-hiding computation} (THC)~\cite{DBLP:conf/tcc/MoranOR15,DBLP:conf/crypto/AkaviaLM17,DBLP:conf/eurocrypt/AkaviaM17,DBLP:conf/tcc/BallBKM23},
which targets 
general 
secure 
computation (MPC), enabling parties to perform the computation over an incomplete network without disclosing its topology information beyond each node's immediate neighborhood.
Besides general computation, THC operates under a broader threat model, including colluding adversaries,
in contrast to our work's
weaker setting of non-colluding adversaries, and where the algorithm/computation is required to be local.
Although the techniques from THC could, in principle, be adopted to our setting,
they would lead to a {\em diameter} overhead in the round complexity, as it aims
to establish secure point-to-point channels between 
all pairs of nodes (even non-neighboring ones).\footnote{\juan{Added:} With foresight, we note that we will occasionally be abusing terminology and use `topology hiding' in the conceptual sense, without implying the use of THC techniques.}

Continuing with THC, ensuing 
work has 
examined the minimal cryptographic assumptions required for THC~\cite{DBLP:conf/tcc/BallBCMM19,DBLP:journals/joc/BallBCKMMM23,DBLP:journals/iacr/BanounBC24,cryptoeprint:2026/996}, which we now elaborate on. 
In~\cite{DBLP:journals/iacr/BanounBC24}, Banoun {\em et al.}~establish that topology-hiding broadcast is feasible under information-theoretic assumptions for restricted graph classes, while in~\cite{cryptoeprint:2026/996},
they show that key agreement~\cite{DBLP:journals/tit/DiffieH76} 
suffices to achieve topology-hiding computation for most graphs of diameter $2$, while tolerating 
one corruption, if no 
restrictions on the minimum and maximum degree are placed on the underlying graph. For general THC, however, key agreement is insufficient, as Ball {\em et al.} \cite{DBLP:conf/tcc/BallBKM23} showed that anonymous topology-hiding broadcast requires 
{\em infinitely-often oblivious transfer}~\cite{DBLP:journals/joc/LindellOZ18}. 
In contrast, our work focuses on {\em local} algorithms in which 
nodes communicate only within their 1-neighborhood, with an emphasis on communication- and round-efficient constructions. 
Even %
if one could come up with a specific design to avoid anonymous topology-hiding broadcast, directly applying the construction using key agreement from~\cite{SCN/BBC26} would 
require a 
linear (in the circuit depth) number of rounds, and a communication blow-up by a factor $\Delta$, the maximum degree of graph, as
the key agreement construction 
requires a $\Delta$-out-of-$\Delta$ secret sharing, needed for MPC.

In contrast, to build an efficient and locally private
distributed graph algorithm, our work requires 
{\em oblivious transfer} (OT)~\cite{DBLP:journals/iacr/Rabin81,DBLP:conf/crypto/LempelGE82},
a strictly stronger assumption than key agreement. This is justified, however, 
as 
our goal is to achieve private
computation with \juan{Added:} small (constant in some cases) round overhead, for which 
OT is, in fact, the minimal assumption needed.
Moreover, our construction requires only $2$-out-of-$2$ secret sharing.

\juan{Commenting out crash failures and THC.}
\ignore{
\jason{paragraph added for tolerating crash failures}
General topology-hiding computation is known to leak an arbitrary fraction of one bit of information in the presence of crash failures~\cite{DBLP:conf/tcc/LaVigneZMMMT18}. In contrast, our locally private communication protocol, specifically designed for local algorithms, tolerates crash failures without any information leakage, as established in Section~\ref{subsec:crash-tolerant} and Appendix~\ref{appendix:crash-tolerant}. This shows that local privacy yields strictly stronger guarantees than general topology-hiding computation in the crash-failure setting.
} 

Regarding the security framework in which to prove our results, prior THC constructions adopt the Universal Composability (UC) framework~\cite{DBLP:journals/jacm/Canetti20}. Since our work focuses on the
no-collusion setting, a natural candidate would be the Collusion Preserving (CP) framework~\cite{DBLP:conf/crypto/AlwenKMZ12,DBLP:conf/csfw/CiampiLZ22}. 
However, as 
shown by Canetti and Vald in their proposed {\em UC with Local Adversaries} (LUC) framework~\cite{DBLP:conf/scn/CanettiV12},
in the no-collusion setting, both UC and CP fail to capture the appropriate security guarantees in certain scenarios, including 
in particular, anonymity, which is a requisite for some of our sub-protocols.
\ignore{
\jason{state that the UC framework might be too much, require further adaptation. leave for future work}
We further note that, while LUC claims to model the non-colluding setting, adopting a per-channel adversary model seems conceptually counterintuitive. \juan{Revise this.}
} 
As we leave a rigorous adaptation of a UC-like security framework to our
setting as an important direction for future work, we opt instead for a relatively ``light-weight'' indistinguishability-based and composition-supporting local privacy definition which is sufficient for our purposes (see Section~\ref{sec:local_priv}).

\jason{full version addition:}
Finally, we already noted the terminology ``clash'' with Local Differential Privacy~\cite{DBLP:journals/siamcomp/KasiviswanathanLNRS11}. In terms of privacy guarantees, our definition is stronger, as Differential Privacy only guarantees 
that neighboring inputs are ``hard'' to tell apart,
in particular with non-negligible probability.
\ignore{
\juan{Revise this. We don't extend Canetti00 as we don't use its functionalities. We do use the real-world protocol formulation.}\jason{revised} Instead, in this work we adopt a composition framework similar to~\cite{DBLP:journals/joc/Canetti00}, working in the simulation paradigm and showing that simulation-secure protocols composed both in parallel and sequentially continue to satisfy the desired simulation security property. This provides a clean composition guarantee sufficient for our constructions, while avoiding the conceptual difficulties raised above.
} 


\ignore{
\juan{Mention also the Ostrovsky paper on private Dijkstra.}
There are also works~\cite{DBLP:conf/fc/AlyCMPV13,DBLP:conf/ccs/BlantonSA13,DBLP:conf/esorics/AlyC22,Ostrovsky24} regarding privacy-preserving graph algorithms. 
\gopal{May be the following stuff has to be moved to intro where we talk about privacy in distributed algos.} \fabien{In which case, we might want to think about delimiting the two parts of this related work by having a paragraph header for the Parter and (distributed) private graph algorithms results, and another for the THC works and discussion on the security frameworks. }
Privacy-preserving graph algorithms treat encoded graph attributes ---vertices, edges, and their attributes---as private input data. The goal is to evaluate some function over the graph data (e.g., shortest paths, PageRank, or independent set).
\fabien{I am a bit uncomfortable with the implicit underlying message that in the distributed setting, we do evaluate functions over graph data. Perhaps we should make it more explicit that we make the comparisons here to our work, and not to general privacy-preserving (even local) distributed graph algorithms?} Whereas in our work, the graph defines the algorithm's communication structure. In other words, the parties are the nodes, and the edge set defines the communication structure. The goal is for each party to know only its immediate neighbors and to run a local algorithm that communicates exclusively with them, without learning anything about the broader graph structure beyond who their neighbors are \fabien{Here also, one may read into this sentence and think that the privacy-preserving graph learns things about this broader graph structure}.

} 


\section{Preliminaries}
We assume an undirected network (underlying graph) $G$ of $n$ nodes, each of which has a unique integer ID chosen from a range that is polynomial in $n$,
and consider the standard LOCAL model of distributed computing~\cite{peleg_book}, where communication is structured into synchronous rounds, and messages can be of arbitrary length (albeit polynomial in
$n$).
Further, we consider the port numbering model, where a node $u$ with degree $d_u$ has $d_u$ bidirectional ports, represented by integers $1,\dots,d_u$, over which it can communicate with its neighbors in $G$ by sending and receiving messages point-to-point. 
That is, at the beginning of each round $r$, node $u$ performs some {\em polynomial-time} local computation, which may depend on its private source of randomness as well as on messages that it has received in previous rounds, and then decides which messages to send to its neighbors.

We model nodes as PPT ITMs,
\gopal{What is PPT ITMs?} 
and assume a {\em semi-honest} (aka `honest-but-curious') potential 
adversarial behavior.
That is, nodes follow the protocol instructions faithfully, but may attempt to infer private information from the messages they receive. We further assume a collusion-free setting, in which nodes do not collude with one another.
Finally, 
we say a function $f: \mathbb{N} \to \mathbb{R}$ is {\em negligible} in security parameter $\lambda$ if for every polynomial $p(\cdot)$, there exists $\lambda_0 \in \mathbb{N}$ such that for all $\lambda > \lambda_0$,
$f(\lambda) < \frac{1}{p(\lambda)}$.
\ignore{
\gopal{We don't really define the power of the adversary, which we should here. I said in the abstract and our contributions that each node is a semi-honest, computationally bounded adversary that does not collude with other nodes. We should add any cryptographic assumptions that we assume --- what the 2PC assumptions?}\jason{added above.}\gopal{I guess, if we say nodes can do only polynomial-time local computation, this means it is computationally bounded?} \juan{Yes.}
}

\ignore{
\paragraph{Light-weight simualtion proof.}
We adopt the simulation-based definition of privacy from~\cite{DBLP:journals/joc/Canetti00} for synchronous cryptographic protocols. Concretely, a protocol $\Pi$ is said to be private if there exists a simulator $S$ that, given only the input and output of a party $v$, produces a simulated view that is computationally indistinguishable from $v$'s real view in the execution of $\Pi$. In other words, the messages exchanged during the protocol leak no information beyond what is already derivable from $v$'s input and output.
}
\ignore{
\paragraph{Composition of protoocols.} \juan{Move to before we use this.}
As stated in subsec.~\ref{subsec:related-works}, our security proof utilizes the simulation paradigm. We show that the private MIS construction leaks nothing beyond the input and output. To this end, we construct a series of sub-protocols and compose them into the overall private MIS protocol. We adopt the following notation for protocol composition:
\begin{itemize}
    \item We write $A \circ B$ to denote the sequential composition of protocols $A$ and $B$, i.e., protocol $A$ is executed first, followed by protocol $B$.
    \item We write $A \| B$ to denote the parallel composition of protocols $A$ and $B$, i.e., $A$ and $B$ are executed simultaneously. More generally, $ \Big\|_i A_i$ denotes the parallel composition of protocols $\{A_i\}$.
\end{itemize}

} 

\paragraph{Graph notation.}
Let $G = (V, E)$ be an undirected graph, where $V = \{v_0, v_1, \ldots, v_{n-1}\}$ is the vertex set and $E \subseteq \{\{u, v\} : u, v \in V,\ u \neq v\}$ is the edge set.
We denote node $u$'s neighboring vertices as $N_u$ and 
the set of edges {\em incident} to $u$ as $E_u$, and 
define the sub-graph $G_u$ to consist of the closed neighborhood of $u$ (i.e., node $u$, $u$'s neighbors and all of the edges in $E_u$).
Formally, 
$G_u \triangleq \left(\{u\} \cup N_u,\ E_u\right)$. 
We assume a maximum degree of the graph $G$, denoted by $\Delta$, is publicly known to all nodes.\gopal{I don't think knowing max degree is necessary for our protocol. It seems we can use $n$ instead. In any case, this is a fairly strong non-local assumption, which we shuold mention as optional, but not required.}
Looking ahead, and with the purpose of hiding 
a node $u$'s degree 
from other nodes in $G_u$, we will have $u$
simulate ``dummy'' nodes so other nodes believe it has degree $\Delta$. We will use $D_u$ to denote 
the set of dummy nodes simulated by $u$.

\subsection{Luby's MIS Algorithm}
\label{sec:luby}
We now recall Luby's classical MIS algorithm~\cite{Luby86,metivier} (see Algorithm \ref{alg:plain-mis})\footnote{There is another well-studied version of Luby~\cite{Luby86}, where a node chooses to become a candidate to enter the MIS with probability proportional to $1/2d(v)$, where $d(v)$ is its (current) degree. We do not consider this algorithm---which also obviously leaks information---here.}.
 Every node whose status is not determined proceeds by drawing a random number. Then each node exchanges its random number with all its neighbors.
A node enters the MIS if its random number is smaller than those of all its neighbors; once a node enters the MIS, all of its neighbors are excluded from the MIS. 
Clearly, and as discussed in Section~\ref{sec:intro}, Luby's algorithm 
reveals information beyond each node's status and its initial knowledge.

Algorithm \ref{alg:plain-mis} is a slightly modified version of Luby's MIS algorithm where all nodes will run for $O(T)$ rounds\footnote{Each iteration of the for loop of Algorithm \ref{alg:plain-mis} can be implemented in $O(1)$ rounds.} (where, looking ahead, $T$ will be appropriately chosen to satisfy correctness and privacy guarantees with non-negligible probability) and continue to broadcast their status (after they have entered the MIS or been excluded from the MIS) until the algorithm terminates. 
\ignore{
The modification is tailored to preventing privacy leakage when compiling the algorithm into a locally-private (see definition~\ref{def:local_priv})version. We show in Appendix~\ref{appendix:privacy-leak-early-term} that allowing nodes to terminate early, as in the original Luby algorithm, leads to privacy leakage.
} 
It follows from the proof of Corollary 1 in \cite{metivier} that after $T$ iterations  the algorithm outputs a valid MIS with probability at least  $1-n^2/2^{T+1}$. 
\juan{Commenting out the paragraph about a specific value for $T$. Check where we can include it later in the paper.}

\subsection{Cryptographic Building Blocks}\label{subsec:crypto-prelim}
We now present the basic cryptographic primitives and protocols used in our locally private MIS algorithm.
\ignore{
We present cryptography notation used in this work in the following table:
\begin{center}
\begin{tabular}{|l|l|}
\hline
\textbf{Notation} & \textbf{Meaning} \\
\hline $[X]$ & Secret share of $X$
\\
\hline
$[X]_i$ & Secret share of $X$ held by party $P_i$ \\
\hline
$\mathbb{G}$ & The underlying algebraic structure of a public or private key. \\
\hline
$\lambda$ & Security parameter, also the length of a ciphertext. \\
\hline
$\hat{C}$ & Garbled circuit from circuit $C$.\\
\hline
$k^{i}_{x_i}$ & Garbled input wire for the $i$-th bit of $x$. \\
\hline
\end{tabular}
\end{center}
} 

\begin{algorithm}[H]
    \begin{algorithmic}[1]
        \State $status(v)$ = undecided
\For{$t = 1, 2, \dots, T$} // $T$ is fixed in this verison of the algorithm
        \If {$d_v = 0$}
        \State   $status(v)$ = yes  // belongs to MIS
        \ElsIf {$status(v)\neq$ undecided}
        \For {$u\in N_v$}
        \State $v$ sends $status(v)$ to $u$
        \EndFor
        \Else
        \State Independently and  uniformly choose
        a \emph{random} (real) number 
        from the interval $[0,1]$ // call this the \emph{rank} of $v$
        \For{$u\in N_v$}
        \State $v$ sends $rank$ to $u$ 
        \EndFor
        \If {$v$ receives $rank'$ from a neighbor}
        \If{$rank'<rank$}
        \State $v$ unmarks itself  // tie-breaking step
        \EndIf
        \If {$v$ is (still) marked}
        \State  $status(v)$  = yes    // $v$ is the lowest ranked among its neighbors and enters MIS
        \For {$u\in N_v$}
        \State $v$ sends $\text{`Not in MIS'}$ to $u$
        \EndFor 
        \EndIf
        \If {$v$ receives a `Not in MIS' message from a neighbor}
        \State $status(v)$ = no // does not belong to MIS
        \EndIf
        \EndIf
        \EndIf
        \EndFor
    \end{algorithmic}
    \caption{Plain MIS Algorithm: Code for node $v$ } \label{alg:plain-mis}
\end{algorithm}

\paragraph{Oblivious Transfer.}
In a 1-out-of-2 oblivious transfer (OT) protocol~\cite{DBLP:journals/iacr/Rabin81,DBLP:conf/crypto/LempelGE82,DBLP:conf/ccs/McQuoidRR20}, a sender $S$ inputs two
messages $m_0, m_1$, and a receiver $R$ inputs a choice bit
$c \in \{0,1\}$. At the end of the protocol, $R$ learns only $m_c$, and
$S$ learns nothing about $c$. 
Each OT instance has communication complexity $O(\lambda)$.

In the 
simulation-based proof 
for OT, security requires that for each party
(sender and receiver) there exists a simulator which, given only that
party's input and output, can generate a view (i.e., all messages and
output) that is indistinguishable from the party's real view in
the protocol. For the sender, the simulator uses only $(m_0, m_1)$ and
the sender's (typically empty) output; for the receiver, the simulator
uses only $c$ and $m_c$. This shows that all information seen in the
protocol can be simulated from each party's legitimate input/output,
so the protocol reveals nothing beyond what the primitive
is
supposed to reveal.

Refer to~\cite{DBLP:journals/cjtcs/Lindell08} for an example of a simulation-based-secure instantiation of OT. 
In our constructions, we will utilize OT protocols in which the OT messages are uniformly random (e.g., ~\cite{DBLP:conf/ccs/McQuoidRR20}).

\ignore{
 In $\binom{2}{1}$-OT~\cite{DBLP:journals/iacr/Rabin81,DBLP:conf/crypto/LempelGE82}, there are two parties: Sender and Receiver. The sender holds as input a pair of bits $(x_0,x_1)$, while the Receiver holds a (selection) bit $b$. An instantiation of the OT 
 primitive outputs $x_b$ to the receiver, with the Sender learning
 no information of which bit was transferred,
 and Receiver learning no information of $x_{1-b}$. $\binom{2}{1}$-OT can be extended to $\binom{N}{1}$-OT (with $N$ being a power of $2$)~\cite{DBLP:conf/stoc/GoldreichMW87}.
 }
\paragraph{Secure 2-Party Computation (2PC).}
In 2PC~\cite{DBLP:conf/focs/Yao82}, two parties $P_0$ and $P_1$ each hold private inputs $x_0$ and $x_1$, respectively,
and jointly evaluate a function $f$ to obtain outputs $(y_0, y_1) = f(x_0, x_1)$, where each party $P_i$ learns only its own output $y_i$. In addition, the security guarantee ensures that $P_i$ learns no information about the other party's input $x_{1-i}$ beyond what can be derived from 
the result of the computation.
\begin{proposition}[\cite{DBLP:conf/focs/Yao82,DBLP:conf/ccs/BellareHR12,DBLP:conf/icalp/KolesnikovS08,DBLP:conf/ndss/Demmler0Z15}]
There exists a constant-round 2PC protocol to securely evaluate arbitrary Boolean circuits, where XOR gates are evaluated for free using the Free-XOR technique~\cite{DBLP:conf/fc/KolesnikovS08}, and each AND gate (and OR gate, implemented via AND and XOR) requires the exchange of $O(1)$ ciphertexts of size $O(\lambda)$ bits, where $\lambda$ is the security parameter (see Glossary of terms below), resulting in $O(\lambda)$ bits of communication per (non-free) gate.
\end{proposition}\label{prop:2pc}

For completeness, we describe the two classical 2PC protocol approaches, including Yao's garbled-circuit protocol, in Appendix~\ref{appendix:gc}.
\paragraph{Secure integer comparison 
via constant-round 2PC.} 
This specific instance of 2PC (known as Yao's ``Millionaires' Problem''~\cite{DBLP:conf/focs/Yao82}) 
asks how two parties can compare two private integers ($x$ and $y$) to see who is richer ($x > y$), without revealing their actual values. 
Efficient garbled-circuit-based implementations (cf.~\cite{DBLP:conf/ndss/Demmler0Z15})
require the communication of $O(\ell)$ garbled gates for comparing bit vectors of length $\ell$, with each garbled gate consisting of $O(1)$ ciphertexts, each of size $O(\lambda)$ bits, resulting in a total of $O(\ell \cdot \lambda)$ bits per comparison.


\paragraph{Glossary.} We conclude this section by summarizing 
the cryptography-related notation used in this paper:
\begin{center}
\begin{tabular}{|l|l|}
\hline
\textbf{Notation} & \textbf{Meaning} \\
\hline 
$\lambda$ & Security parameter
\\
\hline
$[X]$ & Secret share of $X$
\\
\hline
$[X]_i$ & Secret share of $X$ held by party $P_i$ \\
\hline
$\mathbb{G}$ & The underlying algebraic structure of a public or private key \\
\hline

$\hat{C}$ & Garbled circuit from circuit $C$\\
\hline
$k^{i}_{x_i}$ & Garbled input wire for the $i$-th bit of $x$\\
\hline
\end{tabular}
\end{center}
\ignore{
\begin{proposition}
[\cite{DBLP:conf/ndss/Demmler0Z15}]\jason{dont think we need this (will recheck)}
    The party is able to convert Yao's secret shares to binary secret shares locally, and vice versa. \michele{Statement is a bit ambiguous.}
\end{proposition}\label{prop:y2b}
}
\section{Local Privacy}
\label{sec:local_priv}
We now present our definition for Local Privacy.
Let $\Inp_v(G)$ denote the initial knowledge of node $v$ in graph $G$, comprising the maximum degree $\Delta$, neighbors of $v$ and the number of nodes $n$. 
We use $x \gets X$ to denote that
$x$ is sampled from the distribution $X$.
 For a given algorithm $A$ and a graph $G$, let $\exec_A(G)$ denote the probability distribution on the set of \emph{executions} of $A$ on $G$, whereby each execution ${\cal E} \gets  \exec_A(G)$
\gopal{We use $E$ also for set of edges... may be change notation..}\jason{added a footnote about abusing notation} \juan{Changed to caligraphic E, and defined macro Exec. @Jason: can you change the rest?}\jason{done}
comprises the input of all nodes, the transcript of all messages sent, and the nodes' private random bits.
Note that every node $v$ has the same input for all ${\cal E,E'} \in \exec_A(G)$, as the input only depends on the graph topology, and thus we sometimes write $\Inp_v(G)$ (or simply $\Inp_v$ when $G$ is clear from the context) instead of $\Inp_v({\cal E})$. We use $in$ to denote the data inputs for all nodes and $in_v$ for node $v$; similarly, we use $out$ to denote the outputs for all nodes and $out_v$ for node $v$.
We use $\Pi_v(\Exec)$ to denote the transcript of all messages received by $v$ in execution ${\cal E}$, and condition on any fixed randomness of $v$.
Together, these  variables define the \emph{view of node $v$ in execution ${\cal E}$}, i.e.,
   $$\View_v({\cal E}) = (\Inp_v(G), in_v,rand_v, out_v, \Pi_v({\cal E})),$$
where $rand_v$ denotes $v$'s private randomness. For simplicity, we omit $rand_v$ from the view in subsequent discussions, as the simulator is always given $v$'s randomness directly and all security statements are understood to hold for any fixed choice of $rand_v$.

We use random variable $\Out_v({\cal E})$ to denote the output of the algorithm at $v$, and point out that $\Out_v$ is fully determined by $v$'s view. 
We say that an output value $out_v$ is \emph{compatible (with $v$ in $G$)} if $\Pr[\Out_v({\cal E}) = out_v \mid \Inp_v(G) ] > 0$. For 
example, when considering the MIS problem and a graph in which $v$ is a singleton node, $\Out_v=1$ would be compatible, whereas $\Out_v=0$ would violate the maximality of the independent set.

Next, we
recall some basic notions from cryptography (e.g., see \cite{PassShelat2010}).
Consider 
two probability distributions $X_n$ and $Y_n$.
An \emph{efficient distinguisher $D_n$ for $X_n$ and $Y_n$} is a randomized algorithm that maps an input from $X_n$ or $Y_n$ to a binary output in polynomial time. Note that $D_n$ is \emph{non-uniform}, i.e., the description size of the algorithm can be polynomial in $n$. 
We say that distributions $X_n$ and $Y_n$ are \emph{computationally indistinguishable}, denoted $\approx_{\textrm{c}}$, if, for any efficient distinguisher $D_n$, it holds that 
$$\Big| \Pr[ x \gets X_n\colon D(x) \!=\! 1 ] 
- \Pr[ y \gets Y_n\colon D(y) \!=\! 1 ] \Big| 
\le n^{-\omega( 1 )},$$
for sufficiently large $n$.
That is, whether we sample from $X_n$ or $Y_n$, the probability that the distinguisher returns $1$ for the sampled input should be almost the same.

Our privacy definition 
is based on the notion of a \emph{simulator}, which is an efficient (i.e., polynomial-time) procedure that takes some input and executes entirely in a given node's local memory; i.e., a simulator cannot exchange messages with other nodes. 
Note that the simulator is \emph{non-uniform} in the sense that it may depend on the network size $n$.
 
\begin{definition}[Local Privacy] \label{def:local_priv} 
We say that a distributed algorithm $A$ guarantees \emph{local privacy} if, for every node $u$, there exists a  probabilistic polynomial-time simulator $S_{A,v}$ with the following property:
For any graph $G$ and any output value $out_v$ that is compatible with $\Inp_v(G)$,
the simulator $S_{A,v}$ takes $\Inp_v(G)$, $in_v$, and $out_v$ as input and produces a view of $v$ such that the following two probability distributions are indistinguishable:
$$
\{ S_{A,v}(\Inp_v(G),in_v,out_v)\}
\approx_{\mathrm{c}} \{  \View_v({\cal E},in)\colon {\cal E} \gets (\exec_{A}(G,in) \mid \Out_v\!=\! out_v)\},
$$

\ignore{
\begin{align}
\{ S_{A,u}(\Inp_u(G),o) \}
\quad\text{and}\quad
\{ E \gets (\exec_{A}(G) \mid \Out_u\!=\! out_u) \colon \View_u(e)\}\notag
\end{align}
are computationally indistinguishable, where 
\michele{extra `where' or incomplete sentence?}
} 
\end{definition}

\noindent where the left-hand side corresponds to the view distribution produced by the simulator, whereas 
the right-hand side is the view distribution obtained by sampling an execution from all possible executions of algorithm $A$ on $G$, conditioned on $v$'s output being $out_v$. 

To give some intuition behind 
the definition, consider the execution of an MIS algorithm $A$, which means that $\Out_v \in \{ 0,1\}$ for each node $v$. 
In that setting, Definition~\ref{def:local_priv} tells us that  algorithm $A$ is locally private if, given only $v$'s input ($in_v,\Inp_v(G)$) and output ($out_v$), 
it is possible to locally compute a view that ``looks the same'' as the view that $v$ may obtain in a real execution of the algorithm under these constraints. 

Note that in the definition, the algorithm's output is given to the simulator. With foresight, we point out that in 
some cases (sub-protocols and intermediate results), the simulator must be able to generate such internal outputs as well, since they would not be available to the node itself. We present such a variant of the definition---{\em Local Privacy with Simulatable Output}---when we treat the composition of protocols in Section~\ref{subsec:composition}.

\section{Generic Locally Private Computation Protocols}\label{subsec:subprot-lpc}

The locally private 
sub-protocols we construct, which
keep certain aspects of the underlying 
communication graph private,
are applicable beyond MIS. We start by presenting these protocols, followed by the treatment of their parallel composition.


More specifically, we first construct a 
private and 
topology-hiding point-to-point communication 
channel between any two nodes within a node's neighborhood, which are identified by their pseudonyms (i.e., their public keys---see below),
followed by 
a 
private and topology-hiding local multicast protocol, 
which guarantees that
all 
nodes in a node
$u$’s neighborhood 
($N_u$)
have access to a 
``mini-cast'' functionality, 
without learning when receiving a message anything beyond the fact that they have received
a message originating from a node in $N_u$, identified by its pseudonym.
In more detail, the 
multicast protocol guarantees that
(i) the real identities of nodes in $N_u$ remain 
hidden (i.e., only known to $u$);
(ii) for any node 
$v \in N_u$, every (other) node in
$N_u$
correctly receives the message sent by $v$---pseudonymously (i.e., without identifying the source); and (iii) $u$ itself does not learn the
content of the message.

The above sub-protocols, namely, local private channels and local private multicast, serve as foundational building blocks that can be 
used to realize general locally private computation.


\ignore{
At a more technical level, 
in the above protocols each node will 


act as the {\em center node}
and run parallel instances of a 2PC protocol with
each of its neighbors.
Upon completion, every node
$u$ 
and each of its neighbors will hold a secret share of the corresponding computation result. 
Next, each neighbor $v \in N_u$ 
will broadcast its secret share to all nodes in $u$'s neighborhood. However, per our privacy requirement above,
$v$ should not learn the identities of the other nodes in $N_u$. This is achieved by $v$ sending
its encrypted share 
(see key generation step below) to $u$, who will then relay it to the other nodes in $N_u$. 

\ignore{o address this, $v$ first routes its message in ciphertext to $u$, which then relays the message to all nodes in its neighborhood except $v$.
} 

Note that, effectively, 
the communication takes place as in a star network, with each node 
$u$ serving as the center of the star, and with
all messages exchanged within $N_u$ 
being routed through  $u$, which acts as a relay.
}
\ignore{
Below, we first construct a private and anonymous point to point communication, then we construct a topology-hiding local multicast protocol that achieves the following guarantees: every node in $u$'s neighborhood correctly receives the message sent by $v$; $u$ does not learn the content of the message nor does it learn whether two nodes in its neighborhood is connected; $v$ learns neither the identities of the other nodes in $u$'s neighborhood nor the degree of $u$; and all other nodes in $u$'s 1-neighborhood learn nothing beyond the fact that they have received a message originating from within $u$'s neighborhood.
} 


\subsection{Point-to-Point Private Channels Within $G_u$}
\label{sec:lprivch}
We first show how to establish 
private and pseudonymous end-to-end
channels within a node's neighborhood
in a 
topology-hiding manner, meaning that the sender does not 
learn anything beyond the fact that the receiver is in $N_u$;
the receiver receives the correct message and does not 
learn anything beyond the message itself and the fact that it is coming from a node in $N_u$; and any
other node does not learn the message nor do they know whether the sender and receiver are connected in the underlying graph.

The basic idea is for each node $u$ to act as
as a relay 
between all the nodes in $N_u$, routing messages 
based on its neighbors' public keys. The neighborhood's key establishment process is as follows: At the onset of the protocol execution, each $v \in  N_u$ generates a public/secret key pair $(pk_v , sk_v)$ and sends $pk_v$
to $u$, 
who 
collects them 
and 
sends to all the nodes in $N_u$. Now any node $v \in N_u$ can communicate privately with any other 
node $w \in N_u$ by encrypting its message under $pk_w$ and routing it through $u$, 
who forwards it to $w$. Note that the public keys serve as pseudonymous identifiers, preventing
any 
node from 
associating a public key to a specific node identity.
Looking ahead, we will instantiate the underlying 
encryption mechanism using a CPA-secure
public-key encryption scheme~\cite{DBLP:books/crc/KatzLindell2014}, such as 
ElGamal's~\cite{ElGamal1985}.


\ignore{ 
\juan{The following is old and will be deleted, up to XXX}
\begin{newenum}
    \item \textbf{Local key distribution.} Each node establishes a public key within the neighborhood:
    \begin{tiret}
        \item Each $v \in N_u$ generates a public-secret key pair $(pk_v, sk_v)$.
        \item Each $v \in N_u$ sends $pk_v$ to $u$.
        \item $u$ collects all public keys $\{pk_v\}_{v \in N_u}$ and broadcasts the set 
        to every $v \in N_u$.
    \end{tiret}

    \item \textbf{Point-to-point Communication.} A node $v \in N_u$ can communicate 
    privately with another neighbor $v' \in N_u$ by encrypting its message under $pk_{v'}$ 
    and routing it through $u$, who forwards it to $v'$. The public key set serves as 
    pseudonymous identifiers, preventing any party from linking a public key to a specific 
    node identity.

    \item \textbf{Local topology-hiding multicast.} In our setting, we only require each node $v \in N_u$ to 
    multicast a message to all other neighbors $v' \in N_u \setminus \{v\}$. Concretely, $v$ encrypts a message $m$ under each public key 
    in $\{pk_{v'}\}_{v' \in N_u \setminus \{v\}}$, producing the ciphertext set
    \[
        \{\mathsf{Enc}_{pk_{v'}}(m)\}_{v' \in N_u \setminus \{v\}}.
    \]
    Node $v$ routes this ciphertext set to $u$, who then forwards each ciphertext 
    $\mathsf{Enc}_{pk_{v'}}(m)$ to its corresponding recipient $v'$.

One caveat that the key establishment protocol sketched above did not address,
is that by counting the number of public keys received, a node 
will learn $u$'s degree.
\end{newenum}
\juan{XXX}

} 


In order to hide node $u$'s degree from its neighbors,
%
$u$ (sometimes called the ``center node'') ``pads'' messages with ``dummy'' nodes, up to $n$.\footnote{Alternatively, to the graph's maximum degree, if such a quantity is assumed to be known.}
The protocol for private 
point-to-point channels within a neighborhood, $\Pisetupppsc{G_u}$, is shown below.

\begin{lemma}\label{lemma:setup-p2p}
    Protocol $\Pisetupppsc{\cdot}$ satisfies Local Privacy (Definition~\ref{def:local_priv}).
\end{lemma}
    The construction of a simulator $S_{\Pisetupppsc{G_u,v}}$
    for all nodes in $G_u$ is straightforward.
    For the case that $v = u$,
    the simulator generates public keys for each node in $N_u$ and sends to $u$ using the corresponding edge.
For the case $v \in N_u$,
the simulator knows its output 
    so it sends $\{pk_{w}\}_{w \in N_u \setminus \{v\} \cup D_u}$
    to $v$ using edge $(u,v)$.


  Assuming the ElGamal encryption scheme, it is easy to see that  $\Pisetupppsc{G_u}$'s communication cost is
       $O(|N_u| + \Delta |N_u|)$ group elements (public keys).
       

\begin{algorithm}[H]
\caption{Setting up 
private point-to-point channels within $G_u$: $\Pisetupppsc{G_u}$}
\begin{algorithmic}[1]
\Statex \textbf{Input:} All nodes in $N_u$ know $n$ and its bidirectional port connecting them to $u$.
Node $u$ knows the 
bidirectional ports connecting it to each $v\in N_u$.
\ignore{hold the knowledge of the maximum degree $\Delta$ of the graph. \juan{Nodes do not know $\Delta$; it should be $n$.}\jason{can we have things like in general delta==N, but in come case, it is okay to have delta as public information?}
} 
\Statex \textbf{Output:} Every $v \in N_u$ holds the 
public key set $\{pk_{w}\}_{w \in N_u \cup 
D_u}$, where $D_u$, $|D_u| = n - |N_u| - 1$, is the set of dummy nodes, 
while $u$ holds $\{pk_{v},v\}_{v \in N_u}$ and $\{pk_{w}\}_{w\in D_u}$.

\Statex \textbf{Protocol:}
\State Each $v \in N_u$ randomly generates a public/secret key pair $(pk_v, sk_v)$,
and sends $pk_v$ to $u$.
\State $u$ collects all public keys $\{pk_v\}_{v \in N_u}$. 
\If{$|N_u| < \Delta$}
 $u$ samples $\Delta - |N_u|$ uniformly random group elements as ``dummy'' public keys and adds them to $D_u$.

 \EndIf
\State $u$ 
sends
$\{pk_{v}\}_{v \in N_u\cup D_u}$
to all $v \in N_u$.
\ignore{
\If{$|N_u| < \Delta$}
    \State $u$ samples $\Delta - |N_u|$ uniformly random group elements as dummy public keys, denote the set as $\{pk_{\mathbf{dummy}}\}$
    } 
\ignore{
\EndIf
\State $u$ broadcasts $\{pk_{v'}\}_{v' \in N_u}\cup\{pk_{\mathbf{dummy}}\}$ to all $v\in N_u$.
} 
\end{algorithmic}\label{alg:privp2p}
\end{algorithm}

\begin{remark}\label{remark:uniform-pks} 
Note that in the above protocol, each node samples a fresh uniformly random public key per instance. Consequently, when composing multiple instances in parallel, the number of public keys will grow linearly with the number of instances. One may be
tempted to assume that a node could reuse the same key across all instances and still satisfy Definition~\ref{def:local_priv}. However, we show in Section~\ref{subsec:composition} that reusing the same key across instances leads to privacy violations. We therefore introduce a stronger definition of Local Privacy (Definition~\ref{def:local_priv-rand-out}), which requires that it be satisfied
under {\em parallel composition}, for which
uniformly random keys for each instance are necessary.
\end{remark}
    \ignore{
    For the center node $u$, $u$ receives as output the set $\{pk_{v},v\}_{v \in N_u}$. The simulator holds $u$'s input,
    including edges $(u,v)$, 
    \juan{Simulator doesn't instruct $v$.}
    
    As for simulating the view of the non-center node $v$, $v$ receives as output the set $\{pk_{v'}\}_{v' \in N_u\setminus\{v\} \cup D_u}$. With the knowledge of input, the simulator knows that $u$ is the center node. The simulator instruct center node $u$ to send $\{pk_{v'}\}_{v' \in N_u\setminus\{v\} \cup D_u}$ to $v$.
    } 

\ignore{
We assume the maximum degree 
    $\Delta$ of the graph is public; however, no node should learn the actual degree 
    of its neighbors. To enforce this, the center node $u$ acts as dummy nodes, padding 
    the number of apparent edges to $\Delta$.

    } 
    \ignore{
    \begin{tiret}
        \item Since $u$ must not learn the multicast messages of its neighbors, $u$ 
        samples a uniformly random group element as each dummy node's ``public key'', 
        rather than generating it from a secret key. For example, in the ElGamal 
        encryption scheme, a key pair is generated as $(pk, sk) = (g^s, s)$, where 
        $pk = g^s$ is itself a uniformly random group element. Hence, a randomly sampled 
        group element is computationally indistinguishable from a correctly generated 
        public key.
        
        \item Since neighbors of $u$ only observe public keys and encrypt under them, 
        they cannot distinguish a real neighbor from a dummy node. Furthermore, since 
        $u$ does not hold the corresponding secret key for the dummy public keys, it 
        cannot decrypt any ciphertext encrypted under them, and thus learns nothing 
        about the messages its neighbors multicast.
    \end{tiret}
    }

\subsection{Private 
Multicast Within $G_u$}
We just saw how every nodes $v\in N_u$ 
is able to establish a private point-to-point channel with all other $w\in N_u$. When $v$ intends to send a private message $m$ to $w$, 
it encrypts 
it as $c \leftarrow Enc_{pk_{w}}(m)$, and sends $(c,pk_{w})$ to $u$; $u$ then forwards $c$ to $w$, who decrypts it with its secret key.
    In fact, once private point-to-point channels are established as above, then a private neighborhood {\em multicast} operation is readily established, which allows nodes in $N_u$ to send messages to all other nodes, without learning $N_u$'s membership. This is done by basically encrypting the message with all the public keys received from $u$ and forwarding the resulting ciphertexts to $u$, who then forwards them appropriately.
    \ignore{
    where the sender is an arbitrary node is readily established, by having 
    For a node $v$, instead of only sends message $m$ to one nodes in $v\in N_u$, it sends to all nodes in $N_u$.
    } 
For completeness, we present the algorithm 
    below:

\begin{algorithm}[H]
\caption{
Locally private multicast:
$\Pithclocmc{v}{m}{G_u}$} 
\begin{algorithmic}[1]
\Statex \textbf{Input:} Node $v \in N_u$ is the sender, and holds message $m$, 
as well as the public key set $\{pk_{w}\}_{w \in N_u}\cup \{pk_{x}\}_{x \in D_u}$. All other nodes in $N_u$ also hold $\{pk_{w}\}_{w \in G_u}\cup \{pk_{x}\}_{x \in D_u}$.
\Statex \textbf{Output:} Every node $w \in N_u$ 
receives $m$.
\Statex \textbf{Protocol:}
\State $v$ encrypts $m$ under each public key in $\{pk_{w}\}_{w \in N_u \setminus \{v\}}\cup \
\{pk_{x}\}_{x \in D_u}$
producing the ciphertext set
$    \{\mathsf{Enc}_{pk_{w}}(m),pk_{w}\}_{w \in N_u \cup D_u} \}$, and sends it to $u$.
\State $u$ forwards each ciphertext $\mathsf{Enc}_{pk_{w}}(m)$ to its corresponding recipient $w\in N_u$, who decrypts it and obtains $m$.
\end{algorithmic}\label{alg:thc-loc-mc}
\end{algorithm}
\ignore{
\begin{algorithm}[H]
\caption{Topology-Hiding Neighborhood Communication Protocol}
\begin{algorithmic}[1]
\State Each $v \in N_u$ generates a public-secret key pair $(pk_v, sk_v)$.
\State Each $v \in N_u$ sends $pk_v$ to $u$.
\State $u$ collects all public keys $\{pk_v\}_{v \in N_u}$ and broadcasts the set to every $v \in N_u$.
\State Each $v \in N_u$ multicasts a message $m$ to all other neighbors $v' \in N_u \setminus \{v\}$ (excluding the center node $u$) as follows:
\Statex a:\quad $v$ encrypts $m$ under each public key in $\{pk_{v'}\}_{v' \in N_u \setminus \{v\}}$, producing the ciphertext set:
\[
    \{\mathsf{Enc}_{pk_{v'}}(m)\}_{v' \in N_u \setminus \{v\}}.
\]
\Statex b:\quad $v$ routes this ciphertext set to $u$, who forwards each ciphertext $\mathsf{Enc}_{pk_{v'}}(m)$ to its corresponding recipient $v'$.
\State The maximum degree $\Delta$ is public, but no node should learn the actual degree of its neighbors. The center node $u$ acts as dummy nodes, padding the apparent edge count to $\Delta$:
\State $u$ samples a uniformly random group element as each dummy node's ``public key'', rather than generating it from a secret key. (E.g., in ElGamal, $(pk, sk) = (g^s, s)$, so $pk = g^s$ is itself a uniformly random group element, making a random sample computationally indistinguishable from a correctly generated public key.)
\State Since neighbors of $u$ only observe public keys and encrypt under them, they cannot distinguish a real neighbor from a dummy node. Moreover, since $u$ holds no secret key for the dummy public keys, it cannot decrypt any ciphertext encrypted under them, and thus learns nothing about the multicast messages.

\end{algorithmic}
\end{algorithm}
}

\ignore{
\begin{theorem}\label{theorem:thc-loc-mc}
    In our construction of $\Pithclocmc{u}{m}$, we show that with node $v$ local multicast a message $m$ to $u$'s 1-neighborhood achieves the following:  \begin{enumerate}
        \item \textbf{Correctness:} Every node in $u$'s $1$-neighborhood correctly receives the message $m$ sent by $v$.
        \item \textbf{Relay privacy:} $u$ learns neither the content of $m$ nor whether any two nodes in its neighborhood are connected.
        \item \textbf{Multicaster privacy:} $v$ learns neither the identities of the other nodes in $u$'s neighborhood nor the degree of $u$.
        \item \textbf{Receiver privacy:} A node $v$ learns nothing about $u$'s neighborhood --- including edge and vertex information, or anything derivable from these --- besides it is a member of the neighborhood and the maximum degree of the graph, which is already known by $v$.
    \end{enumerate}
\end{theorem}

For correctness, it follows from the correctness of the underlying ElGamal public key encryption.
As for privacy properties, we first claim and prove lemma.~\ref{lemma:eq-sim-thc-loc-mc}.
}
\begin{lemma}\label{lemma:sim-plm}
    Protocol $\Pithclocmc{v}{\cdot}{\cdot}$ satisfies Local Privacy
    (Definition~\ref{def:local_priv}). 
\end{lemma}
\begin{proof}
  Recall from Definition~\ref{def:local_priv} that a protocol satisfies Local Privacy if, for every node $v'$ participating in the computation, there exists a probabilistic polynomial-time simulator $S_{\Pithclocmc{v}{m}{G_u},v'}$ such that 
    with only the knowledge of $v^\prime$'s input/output and $\Inp_{v'}(G)$, 
    \ignore{which implies the protocol
    given the initial knowledge that $v'$ has (e.g., the size of $G$ and its neighborhood),
    } 
    it produces a view for $v'$ that is computationally indistinguishable from the one produced by the actual protocol execution, which implies that the protocol does not leak anything beyond $\Inp_{v'}(G)$ and $out_{v'}$.
    \ignore{
    and the output of the execution, 
    For any graph $G$, with $Inp_{v'}(G)$
    includes $v'$'s knowledge of $G$, e.g., the edges connected to $v'$'s neighbor. 
The simulator $S_{\Pithclocmc{v}{m}{G_u},v',n}$ takes $\Inp_u(G)$ and the output $out=m$ as input and produces a view of $v$ such that the probability distributions 
$$
\{ S_{\Pithclocmc{v}{m}{N_u},v,n}(\Inp_v(G),o)\}
\approx_{\mathrm{c}} \{E \gets (\exec_{A}(G) \mid \Out_v\!=\! o) \colon \View_v(E)\}.
$$

In other words, the simulator generates the transcript with only the knowledge of output and $\Inp_v(G)$, which implies the protocol $\Pithclocmc{v}{m}{N_u}$ does not leak anything beyond $\Inp_v(G)$ and $o$.
} 
We split the proof into three cases: 
\ignore{(1) $v$ being the sender, (2) $v$ being one of the receivers, and (3) $v$ being the centered node (i.e., $v=u$).
} 

\begin{newenum}
    
\item \textbf{$v'$ is the sender:}
$v^\prime$'s input include its original knowledge about the graph, including in particular that it is in $N_u$ and message $m$, and it does not receive 
an output; therefore, the simulator construction is straightforward.

For the case where $v'$ is a dummy node simulated by the sender, the proof follows trivially by the same argument as above.
\ignore{We need to prove sender privacy in theorem.~\ref{theorem:thc-loc-mc}.
The output $o$ is null. $\Inp_{v'}(G)$ only contains information of $v'$'s neighborhood, which does not has information of the identities of the centered node's neighborhood and its degree.}

\item \textbf{$v'$ is a receiver:}
In this case, $v'$ receives message $m$ as output. 
The simulator can compute the ciphertext that $v'$ receives by the fact that in the input of Algorithm~\ref{alg:thc-loc-mc}, it already has $v'$'s public key $pk_{v'}$. Therefore, the simulator sends $\mathsf{Enc}_{pk_{v'}}(m)$ to $v'$ 
over edge $(u,v')$, which is included in $\Inp_{v'}(G)$.
Based on the semantic secure property of the encryption scheme (e.g., ElGamal's),
the real and simulated ciphertexts 
are indistinguishable and both correctly decrypt to message $m$.

\item \textbf{$v' = u$:} 
In this case, the simulator needs to simulate the message the center node receives from the sender.
The simulator sends encryptions $\{\mathsf{Enc}_{pk_{w}}(0),pk_{w}\}_{w \in N_u \cup D_u} \}$ on the edge connecting the sender with $u$ 
which is included in $\Inp_{v'}(G)$. Combining the fact that 
$u$ does not hold any secret keys of its neighbors and dummy nodes with the  semantic secure property of the encryption scheme, indistinguishability follows.
\end{newenum} 
\end{proof}
\ignore{
Know we are ready to prove theorem.~\ref{theorem:thc-loc-mc}, using what we proved in lemma.~\ref{lemma:eq-sim-thc-loc-mc}, by showing the construction of $\Pithclocmc{}{}$ satisfy the definition of local privacy (def.~\ref{def:local_priv}).
We show there exist a simulator $S_{\Pithclocmc{u}{m},v,n}$ that simulates the transcript of $\Pithclocmc{u}{m}$ for node $v$, with only the output of $v$ and $v$'s initial knowledge of the graph $G$, denoted as $\Inp_v(G)$ --- includes $v$'s neighborhood and public info such as the maximum degree of the graph $G$.

We also separate the node $v$ into three cases: ((1) $v$ being the multicaster (2) $v$ being one of the receivers (3) $v$ being the centered node (i.e., $v==u$).

\textbf{$v$ being the multicaster}: In this case $v$ do not get messages and output, so the simulator do nothing.

\textbf{$v$ being one of the receivers:} $v$ receives a message $m$ as output. The simulator needs to simulate $v$ receives an ciphertext $Enc_{pk_{v}}(m)$. The simulator can computes the ciphertext by the fact that in the input of algorithm.~\ref{alg:thc-loc-mc}, it already has $v$'s public key $pk_{v}$. Therefore, the simulator instruct the center $u$ to send $Enc_{pk_{v}}(m)$ to $v$, using the knowledge of edge $(u,v)$ in $\Inp_{v}(G)$.
The ciphertexts are simulated correctly from the semantic secure property of ElGamal PKE and are both decrypted correctly to $m$.

\textbf{$v$ being the center:} In this case, the simulator needs to simulates the message it receives from $u$ --- the ciphertext of $u$'s message encrypted under the public keys of the nodes in the neighborhood and the dummies; in the input of $\Pithclocmc{u}{m}$, the center holds the public key set. The simulator send encryptions $0$ with the public keys. The center do not hold any secret keys of its neighbors and dummies. Also with each ciphertext, by the semantic secure property of the public key scheme, the ciphertext of $0$ and $m$ is indistinguishable. 
Therefore, we claim that the view is simulated correctly for $v$.
}

It is easy to see that the communication cost of $\Pithclocmc{v}{m}{G_u}$ is $O(\Delta)$ group elements (including ciphertexts and public keys), and the number of communication rounds is constant ($2$).

\ignore{
Assume a public key lies in a group $\mathbb{G}$; i.e., $pk\in\mathbb{G}$. For a node $v \in N_u$, its public key is first routed to $u$, which then forwards it 
to every $v' \in N_u \setminus \{v\}$. This incurs a communication complexity of 
$|\mathbb{G}| *|N_u|$ for $v$ to distribute its public key to all such $v'$.

For $u$ broadcasting a dummy node's public key to all $v \in N_u$, the communication 
complexity is $|\mathbb{G}| * |N_u|$.

Combining both contributions, the total communication complexity is
\[
    |N_u|^{2} * |\mathbb{G}| \;+\; |N_u|*\Delta * |\mathbb{G}| 
\]

\textbf{\Pithclocmc{u}{m}:} When a node $v\in N_u$, intends to local multi-cast to other nodes in $u$'s $1$-neighborhood, it sends $\Delta-1$ ciphertexts along with $\Delta-1$ public keys to node $u$. Node $u$ then sends a ciphertext to each real node in $N_{u}\setminus\{v\}$.

This leads to $(2*(|N_u|-1)+\Delta-1-|N_u|) =  (|N_u|+\Delta-3)$ ciphertexts and $\Delta-1$ public keys.

} 

\ignore{Combining above, the amortized communication complexity per node in $\{u\} \cup N_u$ is
\[
\frac{\lambda*|N_u|(|N_u|+\Delta-3)}{|N_u|+1}
\]
}

\ignore{
When $u$ simulate a dummy node local multicasting to nodes in $u$'s $1$-neighborhood, $u$ sends an ciphertext to each node in $N_u$, resulting in communication complexity $|N_u|$ ciphertexts.

} 
\subsection{Composition of Locally Private Protocols}
\label{subsec:composition}
As 
shown above, the communication between a node $u$ and its immediate neighborhood $N_u$ takes place in a star-graph fashion,
with $u$ at its center and acting 
as a relayer to establish private and pseudonymous point-to-point channels 
between the nodes in $N_u$. For a 
single neighborhood instance, the above suffices; in the general case, however, 
multiple such instances will be running in parallel, one centered at each node.
\ignore{
To execute the full local-privacy computation, we extend this to a global setting by running, in parallel, one such instance for every neighborhood --- defined by a center node $u$ together with its immediate neighbors.
} 
In this section we show that the 
privacy guarantees we desire will still hold under parallel protocol composition, in a way 
reminiscent of the general case of composition of synchronous cryptographic protocols (cf.~\cite{DBLP:journals/joc/Canetti00}).
First we introduce some notation. We will write:

\begin{tiret}
\item $A \| B$ to denote the {\em parallel} composition of protocols $A$ and $B$, i.e., when $A$ and $B$ are executed simultaneously. More generally, $ \Big\|_i A_i$ will denote the parallel composition of protocols $\{A_i\}$.
    \item $A \circ B$ to denote the {\em sequential} composition of protocols $A$ and $B$, i.e., protocol $A$ is executed first, followed by protocol $B$ (and so on).
\end{tiret}
Next, we apply the above notation to represent the process of {\em global} point-to-point private channel set-up, where $n$ copies of the protocol from Section~\ref{sec:lprivch} will be run in parallel; i.e., $\Pisetupppsc{G_{v_i}}$, for all $v_{i}\in G$, $0 \leq i\leq n-1$, can be expressed as follows:

\ignore{
We first define the notation of the global private P2P channel set up protocol $\Piglobsetupppsc{G}$.

The protocol $\Piglobsetupppsc{G}$ runs all neighborhood set up protocol $\Pisetupppsc{G_{v_i}}$ for all $v_{i}\in G$ with $0 \leq i\leq n-1$ in parallel.
}

\vspace{-.1in}

$$\Piglobsetupppsc{G} \triangleq 
\Pisetupppsc{G_{v_0}}\| \Pisetupppsc{G_{v_1}}\|\ldots \|\Pisetupppsc{G_{v_{n-1}}}.$$

Further, we define the view of node $v$ during the execution of
$\Pisetupppsc{G_{v_i}}$ as $\View_v(\Pisetupppsc{G_{v_i}})$, comprising the set of messages received by $v$: 
$msg_v(\Pisetupppsc{G_{v_i}})$; its inputs:
$(in_v,\Inp_v)$ and its output:
$out_v(\Pisetupppsc{G_{v_i}})$, both of which are null if $v \notin N_{v_i}$. $v$'s 
global view 
is then defined as
\[
\View_v(\Piglobsetupppsc{G}) \triangleq \bigcup_{v_i \in G} \View_v(\Pisetupppsc{G_{v_i}}) = \bigcup_{v_i \in G}\bigl(out_v(\Pisetupppsc{G_{v_i}}),\ msg_v(\Pisetupppsc{G_{v_i}})\bigr).
\]

Next, we turn to the strengthening of the Local Privacy definition (Definition~\ref{def:local_priv}) to account for the need to keep intermediate outputs hidden when protocols are composed.
Recall that in Definition~\ref{def:local_priv}, local privacy is achieved if given $v$'s 
initial graph information 
and its output, there exist a simulator that can generate a view indistinguishable from the one generated during the protocol execution,
which
suffices 
in cases where the output is given to the node regardless. 
\ignore{
However, when a protocol is used as a building block within a larger protocol or executed in parallel, the 
privacy guarantees given by Definition~\ref{def:local_priv} are insufficient,
as it prevents any leakage beyond a node's output and its initial graph information, which
suffices 
in cases where the output is given to the node regardless.
}
However, when the 
protocol is used as a building block within a larger protocol, one must distinguish between the output of the building block and the output of the overall protocol. As the building block's output may remain undisclosed,
appearing only within the local transcript, a simulator must be capable of generating this internal output as well.
In other words, the simulator should be able to simulate, with the information that is given, 
a consistent output {\em distribution}, implying that the building block's output leaks nothing beyond the initial input and the final output of the overall protocol.

The following example illustrates how 
%
Definition~\ref{def:local_priv} fails when running parallel instances of 
$\Pisetupppsc{G_{v_i}}$. 
Recall that the definition allows a protocol 
to reveal information derivable from the output. However, the output itself may reveal information about the graph beyond a node's initial graph information $\Inp_v (G)$. 
Concretely, consider a node $v$ participating in multiple neighborhood instances. If $v$ reuses its public key across all instances, then another node $v'$ that shares more than one neighborhood with $v$ 
would be able to infer that $v$ appears in each of those neighborhoods---information that lies strictly beyond the initial graph information included in $\Inp_{v'} (G)$ (cf. 
Remark~\ref{remark:uniform-pks}). 

Thus, hiding the topology needs some degree of {\em anonymity}. If 
a protocol is partitioned into separate sub-protocols by the topological structure, whether a node participates in multiple sub-protocols should be concealed. 
Next, we 
present a strengthened version of the Local Privacy property 
in which the output itself is simulatable from a node $v$'s initial graph knowledge and its input when $v$ participates in multiple sub-protocols.
This 
condition implies, in particular, that the messages observed by $v$ carry no information that could allow $v$ to link other nodes' participation across different instances. 
As a result, since the simulator can reproduce the view from only $\Inp_v(G)$, which contains no information about whether any other node participates in multiple specific instances, node $v$ cannot infer any such participation pattern or correlation across instances. This independence is precisely what prevents a node from inferring topology information by correlating messages across instances, which is the anonymity guarantee required in the topology-hiding setting that 
standard simulation security does not capture.
The strengthened version of the Local Privacy property is as follows:

\begin{definition}[Local Privacy with Simulatable Output]\label{def:local_priv-rand-out}
We say that an algorithm $A$ guarantees \emph{local privacy with simulatable output} if, for every node $v$, there exists a probabilistic polynomial-time simulator
$S_{A,v}$ with the following property: For every graph $G$,
\[
\bigl\{\, (out_v, S_{A,v}(\Inp_v(G), in_v, out_v)) : out_v \leftarrow \mathsf{OutDist}_{A,v}(\Inp_v(G),in_v) \,\bigr\}
\]
\[
\;\approx_{\mathrm{c}}\;
\bigl\{\, (\Out_v({\cal E}), \View_v({\cal E})) : {\cal E} \gets \exec_A(G,in) \,\bigr\},
\]
\noindent where $\Out_v({\cal E})$ is the output of the real protocol at node $v$, and $\mathsf{OutDist}_{A,v}(\Inp_v(G),in_v)$ denotes the (random) output distribution of node $v$. 
\end{definition}
\ignore{
With Def.\ref{def:local_priv-rand-out}, there still exist a concern: in Def.\ref{def:local_priv-rand-out} we assume the input is given to the simulator, which may not be true for sub-protocols. Therefore, we need to prove that the input distribution can also be simulated for sub-protocols.
\jason{dont think we need this.}
\begin{lemma}\label{lemma:sim-in-out-indis}
    we show that if Def.~\ref{def:local_priv-rand-out} holds for all sub protocol that do not share the same output of the overall protocol, then the joint distribution of $(in_u,o_u)$ for node $u$ in all sub protocols are the same between the real world and simulated world.
\end{lemma}
\begin{proof}
    Without loss of generality, we partition the overall protocol into sequential phases. Each phase may comprise multiple instances of a common sub-protocol executed in parallel, with all instances within a given phase initiating simultaneously. For example, a phase may consist of parallel executions of $\Pi_{\mathsf{setup}}^{\mathsf{ppsc}}(G_u)$.

    We categorize the sub-protocols into two cases. In the first case, the sub-protocol takes the same input as the overall protocol. In the second case, the input is derived from the node's local randomness, received messages, outputs of sub-protocols from previous phases, the node's initial input, and its initial graph knowledge.

    For sub-protocols whose input coincides with that of the overall protocol, the input is identical in both the real and simulated worlds. Therefore, given that Definition~\ref{def:local_priv-rand-out} holds, the output distribution is identical across both worlds.

    For sub-protocols belonging to the second case, we proceed by induction. Suppose that the joint distribution of inputs and outputs is identical across both worlds for all sub-protocols in previous phases. Since the input to a sub-protocol in the current phase is derived from the node's local randomness, received messages, and inputs/outputs of prior sub-protocols, and given that the joint input-output distribution is identical for all sub-protocols in previous phases between real and simulated world, it follows that the message distributions are also identical across both worlds. Consequently, the input distribution to the current phase's sub-protocols is identical in the real and ideal worlds. By Definition~\ref{def:local_priv-rand-out}, the output distribution is therefore identical in both worlds as well.
\end{proof}
}
Next, we prove that running multiple $\Pisetupppsc{G_{v_i}}$ instances in parallel satisfies Definition~\ref{def:local_priv-rand-out}.
The intuition of the proof is as follows. Even though a node may participate in multiple instances,
Algorithm~\ref{alg:privp2p} instructs each node to independently sample fresh random public keys for each instance. 
As all the public keys are sampled uniformly at random, so does the simulator.
Consequently, node identities cannot be linked 
across instances by observing repeated public keys (except with negligible probability).
We prove the following lemma:
\begin{lemma}\label{lemma:parallel-p2p}

Protocol $\Piglobsetupppsc{\cdot}$ 
satisfies 
     Local Privacy with Simulatable Output 
(Definition~\ref{def:local_priv-rand-out}). 
\end{lemma}

\begin{proof}
    We construct a simulator $S_{\Pisetupppsc{G},v}$
    that satisfies Definition~\ref{def:local_priv-rand-out}. 
    In other words, for all $v$ it holds that: 
    \[
    \bigl\{\, (out_v, S_{\Piglobsetupppsc{G},v}(\Inp_v(G), in_v,out_v)) : out_v \leftarrow \mathsf{OutDist}_{A,v}(\Inp_v(G),in_v) \,\bigr\}
    \]
    \[
    \;\approx_{\mathrm{c}}\;
    \bigl\{\, (\Out_v({\cal E}), \View_v({\cal E})) : {\cal E} \gets \exec_{\Piglobsetupppsc{G}}(G,in) \,\bigr\}
    \]

   
   Recall that we decompose the execution of $\Piglobsetupppsc{G}$ on the graph $G$ into parallel executions of $\Pisetupppsc{G_{v_i}}$ on each subgraph $G_{v_i}$, for all $v_i \in V$.
   \ignore{
   \[
    \Piglobsetupppsc{G}\triangleq \Pisetupppsc{G_{v_0}}\| \Pisetupppsc{G_{v_1}}\|\allowbreak  \ldots \|\Pisetupppsc{G_{v_{n-1}}}
    \]
    } 
    Furthermore, the view of node $v$ is:
    \[
    \View_v(\Piglobsetupppsc{G}) \triangleq \bigcup_{v_i\in V}(\Out_v(\Pisetupppsc{G_{v_i}}),\View_{v}(\Pisetupppsc{G_{v_i}})).
    \]
   The proof proceeds by a hybrid argument, where 
   $H_i$, $0 \leq i \leq n$, is the experiment in which the real protocol execution 
   is replaced by their simulated counterparts. That is:
    \[
    H_i \triangleq \underbrace{\Pisetupppsc{G_{v_0}} \| \cdots \| \Pisetupppsc{G_{v_{i-1}}}}_{\text{real}} \;\Big\|\; \underbrace{S_{\Pisetupppsc{G_{v_i}}} \| \cdots \| S_{\Pisetupppsc{G_{v_{n-1}}}}}_{\text{simulated}},
    \]
    and where $H_0$ corresponds to the fully simulated execution and $H_n$ corresponds to the full real execution.
 We then prove that for every $1\leq j \leq n$, the view of node $v$ in $H_j$ is indistinguishable from its view
 in $H_{j-1}$. 
    
    Observe that $H_j$ and $H_{j-1}$ differ only in $\Pisetupppsc{G_{v_{j-1}}}$; hence, it suffices to argue indistinguishability for this component and that the remaining components are independent of $\Pisetupppsc{G_{v_{j-1}}}$. 
    To simulate the view of $v$ in $\Pisetupppsc{G_{v_{j-1}}}$, we construct $S_{\Pisetupppsc{G_{v_{j-1}}},v}$ in a similar fashion as in Lemma~\ref{lemma:setup-p2p}, except that here the simulator needs to simulate the output itself. The construction of the simulator is as follows:
    \begin{tiret}
    \item $v = v_{j-1}$: $S_{\Pisetupppsc{G_{v_{j-1}}},v}$ uniformly samples random public keys $\{pk_{v'}\}_{v' \in N_{v_{j-1}}}$ and sends $\{pk_{v'}, v'\}_{v' \in N_{v_{j-1}}}$ to $v$.
    
    \item $v \in N_{v_{j-1}}$: $S_{\Pisetupppsc{G_{v_{j-1}}},v}$ uniformly samples a set of 
    random public keys of size $|D_{v_{j-1}}| + |N_{v_{j-1}}|$ and sends it to $v$.
    
    \item $v \notin G_{v_{j-1}}$: $v$ neither sends nor receives anything in this instance; hence, the simulator does nothing.
\end{tiret}

We now argue that the simulated view is indistinguishable from the real view in each case. In the first case, $v_{j-1}$ receives $\{pk_{v'}, v'\}_{v' \in N_{v_{j-1}}}$ in both the real and simulated 
executions. Since each public key $pk_{v'}$ is sampled uniformly at random, and the identity $v'$ is independent of $pk_{v'}$, each pair $(pk_{v'}, v')$ is identically distributed in both 
executions. As the keys are sampled independently across all $v' \in N_{v_{j-1}}$, the entire set $\{pk_{v'}, v'\}_{v' \in N_{v_{j-1}}}$ is identically distributed in both the real and simulated execution, 
the views are identical. In the second case, since $v$ only observes a set of uniformly random public keys without any information about their origin, and the real public keys are also sampled uniformly at random, the key set is again identically distributed in both executions. In the third case, 
$v$'s view is empty in both 
executions and hence trivially identical.
 
Lastly, we show that the execution of $\Pisetupppsc{G_{v_{j-1}}}$ is independent of all other instances $\Pisetupppsc{G_{v_k}}$, for all $k \neq j-1$. Since all public keys are sampled uniformly at random in both the real and simulated executions,
the execution of $\Pisetupppsc{G_{v_{j-1}}}$ carries no correlation with any other instance. Therefore, any distinguisher between $H_{j-1}$ and $H_j$ can be reduced to a distinguisher against $\Pisetupppsc{G_{v_{j-1}}}$ alone, and hence $H_{j-1} \approx_c H_j$.\footnote{If a node $v' \neq v$ uses the same key across multiple instances, the simulator for $v$, which only holds $\Inp_{v}(G)$, cannot faithfully generate such view. Since $\Inp_{v}(G)$ carries no information about whether $v'$ appears in multiple overlapping neighborhoods of $v$, the simulator cannot determine in which instances $v'$'s key should appear. In particular, ensuring that the same key for $v'$ appears consistently across all such instances is impossible without knowledge of the underlying graph structure.} 
    
  Repeating the above argument for every $j \in \{1, \dots, n\}$ and invoking the transitivity of computational indistinguishability, we conclude that
\[
H_0 \approx_c H_1 \approx_c \cdots \approx_c H_n,
\]
and hence the fully simulated 
experiment $H_0$ is computationally indistinguishable from the real 
experiment $H_n$.  
\end{proof}


Next, 
we proceed to show the security of composing parallel instances of the multicast protocol, $\Pithclocmc{v}{\cdot}{G_{v_j}}$.
This is another example 
where randomness 
should not be reused 
across neighborhood instances.

For $\Pithcgloblocmc{\cdot}{G}$, composing parallel instances of $\Pithclocmc{v}{\cdot}{G_{v_j}}$ (for every $G_{v_j}\subset G$) to serve as a general building for locally private
algorithms, we further impose
an additional
restriction besides Definition~\ref{def:local_priv-rand-out}, namely, that for all $\Pithclocmc{v}{m}{G_v}$, the message $m$ 
be independent and uniformly random. Otherwise, consider a node $v$ participating in multiple neighborhood instances. If $v$'s randomness is fixed 
across instances, the message $v$ multicasts will follow some distribution, and then another node $v'$ that shares more than one neighborhood with $v$ could infer that there exists a node connected to more than one of $v'$'s neighbors---information that 
is beyond its initial graph information included in $\Inp_{v'}$.

Similar to $\Piglobsetupppsc{G}$, we define the global locally private multicast protocol by composing parallel executions 
of the protocol within each neighborhood $G_{v_i}$. Without loss of generality, we consider the scenario where each node $w \in N_{v_i}$ multicasts a message to other nodes in $N_{v_i}$. Each local multicast instance is indexed by $(G_{v_i}, w)$, denoting that node $w$ multicasts a message $m^{G_{v_i}}_{w}$ to all nodes within $N_{v_i}$. Furthermore, 
we let $M$ denote 
the set 
of all such messages across all instances, 
i.e.:
\[
M \triangleq \bigcup_{v_i \in V} \Big(\bigcup_{w \in D_{v_i}\cup N_{v_i}} m^{G_{v_i}}_{w}\Big)
\]

    With the notation and setup established above, we 
    now express the global local private multicast protocol as follows:
\begin{equation}
\Pithcgloblocmc{M}{G}\triangleq \Big\|_{v_i \in V} \Big(\Big\|_{w \in D_{v_i}\cup N_{v_i}} \Pithclocmc{w}{m^{G_{v_i}}_{w}}{G_{v_i}}\Big).
\label{LPrivMC}
\end{equation}

\ignore{
We then prove the privacy properties of parallel instances of $\Pithclocmc{v}{m}{G_{v_i}}$ when $m$ is independent and uniformly random.
} 


\begin{lemma}\label{lemma:parallal-thc-loc-mc}
 Protocol $\Pithcgloblocmc{\cdot}{\cdot}$
 satisfies Local Privacy with Simulatable Output 
 (Definition~\ref{def:local_priv-rand-out}) when all $m\in M$ are 
 uniformly random. 
\end{lemma}
\begin{proof}
 We show a simulator $S_{\Pithcgloblocmc{M}{G},v}$
    that satisfies Definition~\ref{def:local_priv-rand-out}. 
    That is,
    \[
    \bigl\{ (out_v, S_{\Pithcgloblocmc{M}{G},v}(\Inp_v(G), out_v,in_v)) : out_v \leftarrow \mathsf{OutDist}_{A,v}(\Inp_v(G),in_v) \bigr\}
    \]
    \[
    \;\approx_{\mathrm{c}}\;
    \bigl\{ (\Out_v({\cal E}), \View_v({\cal E})) : {\cal E} \gets \exec_{\Pithcgloblocmc{M}{G}}(G,in) \bigr\}
    \]
    when all the messages that are multicast
    are independent and uniformly random.
    
    In the execution of a protocol---in our private MIS construction in particular---there may be multiple 
    nodes intending to multicast a message to their respective neighborhoods in parallel.
    Without loss of generality (which is also the 
    case in our private MIS construction), we 
    consider the scenario where every node 
    multicasts a different message.

    \ignore{
    To simulate the view of node $v$ in $\Pithcgloblocmc{\cdot}$, we decompose $\Pithcgloblocmc{\cdot}$ into parallel executions indexed by pairs ($G_{v_i},w$), for all $v_i \in V$ and node \juan{Use $w$ instead of $v'$.}\jason{i use $x$ since w is the specific node, v is the all nodes in V} $w \in D_u \cup N_u$. In the instance indexed by ($G_{v_i},w$), $w$ sends a message $m^{G_{v_i}}_{w}$ to all nodes within $N_{v_i}$.\\
}
    Recall 
\ignore{\[
\Pithcgloblocmc{M}\triangleq \Big\|_{v_i \in V} \Big(\Big\|_{w \in D_{v_i}\cup N_{v_i}} \Pithclocmc{w}{m^{G_{v_i}}_{w}}{G_{v_i}}\Big).
\]
} 
the formulation of $\Pithcgloblocmc{M}{G}$ from Equation~\ref{LPrivMC}.
Without loss of generality, fix an arbitrary ordering of the instances $\Pithclocmc{w}{m^{G_{v_i}}_{w}}{G_{v_i}}$ and label them $1, \dots, q$, where $q$ is the total number of instances. 
%
The proof---existing of a simulator---makes use of a hybrid argument.
    For $i = 0, 1, \dots, q$,
    define the hybrid $H_i$ as the experiment in which the first $i$ instances $\Pithclocmc{w
    }{m^{G_{v_k}}_{w}}{G_{v_k}}$ (according to the fixed ordering) are executed as the real protocol, while the remaining $q - i$ instances are replaced by their simulated counterparts. That is:
\[
H_i \triangleq \underbrace{\Big\|_{k=1}^{i} \Pi_{k}}_{\textit{real}} \; \underbrace{\Big\|_{k=i+1}^{q} S_{k}}_{\textit{simulated}},
\]
where $\Pi_k$ denotes the $k$-th  $\Pithclocmc{w}{m^{G_{v_k}}_{w}}{G_{v_k}}$ protocol, under the fixed labeling, 
and $S_k$ denotes the $k$-th $S_{\Pithclocmc{w}{m^{G_{v_k}}_{w}}{G_{v_k}},v}$ simulator.
Note that $H_0$ corresponds to the fully simulated execution and $H_q$ corresponds to the full real execution.

We now show that for every $1\leq i \leq q$, the hybrids $H_{i}$ and $H_{i-1}$ are computationally indistinguishable. 
$H_{i-1}$ and $H_i$ differ only in the $i$-th instance: In $H_{i-1}$, instance $i$ is simulated via $S_i$, whereas in $H_i$, instance $i$ is the real protocol $\Pi_i$. 
Hence, it suffices to argue indistinguishability in the $i$-th instance and that the remaining instances are independent of 
the $i$-th instance.

Without loss of generality, in the $i$-th instance, a node $w\in N_{v_k}\cup D_{v_k}$ 
multicasts message $m^{G_{v_k}}_{w}$ to all other nodes 
in $N_{v_{k}}\setminus\{w \}$.  Thus, we 
can write the $i$-th instance as $\Pithclocmc{w}{m^{G_{v_k}}_{w}}{G_{v_k}}$ and its corresponding simulator as $S_{\Pithclocmc{w}{m^{G_{v_k}}_w}{G_{v_k}},v}$.
To perform the simulation,
the simulator samples a uniformly random message $m^{G_{v_k}}_{w}$, and then 
acts as 
the simulator in Lemma~\ref{lemma:sim-plm}. 

Since the output $m^{G_{v_k}}_{w}$ fed into both the real and simulated executions is uniformly at random, and the indistinguishability of the protocol messages follows directly from Lemma~\ref{lemma:sim-plm}, the joint distribution of protocol messages and outputs is identical in the real and simulated experiments.

Furthermore, 
since $m^{G_{v_k}}_{w}$ is uniformly random, the $i$-th instance is independent of all other instances in the hybrids. We argue this formally for each case.
For the perimeter nodes in $G_{v_k}$, the messages consist of encryptions of $m$ under the receiving node's public key, together with the plaintext $m$ itself. Since $m$ is sampled uniformly at random across all instances, and the encryption of an uniformly random plaintext yields an uniformly random ciphertext, the views of the perimeter nodes are independent across all instances.
Regarding
the center node $v_k$, recall that it receives only a set of ciphertexts and public keys. Since the public keys are fixed and identically distributed in both the real and simulated 
experiments (as they are part of the input fed into both executions) and the ciphertexts are encryptions of uniformly random plaintexts, the view of the center node carries no correlation across instances, and is therefore independent of all other instances in both 
experiments. Thus, $H_{i}$ and $H_{i-1}$ are indistinguishable.

Repeating the above argument for every $i \in \{1, \dots, q\}$ and invoking the transitivity of computational indistinguishability, we conclude that
\[
H_0 \approx_c H_1 \approx_c \cdots \approx_c H_q,
\]
and hence the fully simulated execution $H_0$ is computationally indistinguishable from the real execution $H_q$.
\end{proof}

Regarding communication costs, 
the communication complexity of $\Piglobsetupppsc{G}$ is $O(\Delta \cdot (|N_{v_j}| + n|N_{v_j}|))$ group elements, where $n$ denotes the number of nodes in the graph, while
the communication complexity of $\Pithcgloblocmc{M}{G}$ is $O(|M| \cdot \Delta )$ group elements.
The round complexity remains constant, as all composed instances are executed in parallel.

\ignore{
\subsection{Crash-tolerant Locally Private Multicast}\label{subsec:crash-tolerant}
\jason{todo: move to conclusion}
In Appendix.~\ref{appendix:crash-tolerant}, we show that our local private multicast construction can be extended to tolerate crash failures. 

The intuition is as follows. In the real world, each node learns whether its neighbors have crashed; hence the crash information of each node's neighbors is provided as output. Given this crash information, each node acts accordingly. For the center node, upon detecting that a perimeter node has crashed, it treats the crashed node as a dummy node; the security of this follows from the fact that other perimeter nodes cannot distinguish whether a multicaster is a real node or a dummy, as established in the previous subsections. Conversely, if the center node crashes, the perimeter nodes abort the protocol instance. Since the abort decision is fully determined by the crash failure, which is part of the output and thus given to the simulator, we can easily construct a simulator that acts consistently with the real world --- aborting if and only if the center node crashes.

For more details, refer to  Appendix.~\ref{appendix:crash-tolerant}.
}
\ignore{
    The simulator can be constructed by composing multiple simulators we constructed in the proof of lemma.~\ref{lemma:sim-plm}, i.e., $S_{\Pithclocmc{v}{m}{N_u},v,n}$. The $S_{\Pithclocmc{v}{m}{N_u},v,n}$ is composed of the set of simulators: $\{S_{\Pithclocmc{v}{m}{N_u},v,n}\}_{u\in N_v}$.

     For each simulator , 
    $S_{\Pithclocmc{}{}{},v,n}$ chose independent uniform random message $m$ and use the simulator $S_{\Pithclocmc{v}{m}{N_u},v,n}$ to simulate the transcript whenever $v$ receives a message in $v's$ immediate neighborhood communication instance.

    For real world message $m'$, $S_{\Pithclocmc{v}{m'}{N_u},v,n}$ simulates the view for node $v$ with using $m'$ and $\Inp_v (G)$.
    By assumption, $m'$ is independent uniform random in the real world, shares the same distribution with the independent uniform randomly message $m$ chosen by the simulator. Therefore, enabling simulator $S_{\Pithclocmc{v}{m}{N_u},v,n}$ to generate message that is indistinguishable from the real world.

   The output indistinguishable follows from the message $m$ is independent uniform random from both the real world and simulator.
   }
    \ignore{
    For the instance where node $v$ acts as the center node, since there are no output for $v$ (center node only act as a relayer), it is suffice to simulate the message received during the local multicast. Whenever a node $v'\in N_v$ intends to multicast a message $m$ all other nodes in $v''\in N_v$, the simulator instruct $v'$ to send $\{Enc_{pk_v''}(0)\}_{v''\in N_v\setminus{v'}\cup \mathbf{dummy}^{v}}$, this is indistinguishable from the ciphertexts of real message $m$ from the semantic secure property of the public ket scheme.

    For the instances where node $v$ is the perimeter node, with the center node denote as $u$. Whenever $v$ receives an output $m$ in the real protocol, \Sclpmc chose a random $m'$ and feed with $\Inp_v(G)$ to the smaller simulator constructed when proving lemma.~\ref{lemma:thc-loc-mc}, the smaller simulator instruct $u$ to send $Enc_{pk_{u,v}}(m)$ to $v$. 

     The simulator is able to simulate the protocol message, since the simulation process only uses the knowledge of the output message of node $v$, and all messages are random.

    Following the messages are independently randomly, the output is also indistinguishable.     
    }

\section{A Locally Private MIS Algorithm}
\label{sec:privatemisalgo}

\ignore{
There is a vast literature on algorithms for local problems such as computing a maximal independent set (MIS) and vertex coloring.
These algorithms, however, do not --- nor is their purpose to --- ensure local privacy when used directly. 
The messages sent by Luby's MIS algorithm~\cite{Luby86}, for example, may 
reveal 
information about the 
graph's topology; 
specifically, if a node $u$ has two neighbors $v$ and $w$, and receives only a message over the port connecting to $v$ in the first iteration, then $u$ 
will learn that the degree of $v$ is likely to be smaller than that of $w$, thus violating local privacy. In this section, we show how to modify these protocols so as to provide (local) topology privacy guarantees, starting with sub-protocols designed for generic tasks, as they might be employed elsewhere.
}
In this section, we first present sub-protocols specifically designed for our locally private MIS protocol, 
followed by the MIS protocol itself.
\subsection{MIS-specific Locally Private Computation Protocols}\label{subsec:mis-bb}
\paragraph{Generating secret-shared random numbers within $N_u$.}

For generating a random number for the center node $u$, we require that the random number 
remains hidden from all parties, including $u$ itself (see the 
discussion about privacy leakage when $u$ learns its random number in Section~\ref{sec:result}.). The idea is to secret-share the randomness of $u$ as a bit vector of length $\ell$ between $u$ and its neighborhood $N_u$: $u$ holds a local share $r^0 \leftarrow \{0,1\}^\ell$, while all nodes in $N_u$ collectively hold a shared value $r^1 \in \{0,1\}^\ell$, such that $u$'s random number is $r = r^0 \oplus r^1 \in \{0,1\}^\ell$, where $\ell = l(\lambda)$ with $l(\lambda) = c \cdot \lambda$ for some small constant $c \geq 1$, denoting the bit length of the random number as a function of the security parameter $\lambda$.
This is achieved by having each node $v \in N_u \cup D_u$ draw a uniformly random partial seed $\mathsf{seed}_v \leftarrow \{0,1\}^\ell$, and invoke $\Pithclocmc{v}{\mathsf{seed}_v}{G_u}$\footnote{With ElGamal encryption, we can encode elements of $\{0,1\}^\ell$ into $\mathbb{Z}_p$ for a prime $p > 2^\ell$, and feed the encoded value directly into the ElGamal encryption algorithm. Since $\ell = l(\lambda)$ and the group order $p$ satisfies $|p| \geq l(\lambda)$, we have $2^\ell \leq p$, so the encoding is injective. This encoding preserves the IND-CPA semantic security guarantee of ElGamal --- for any two distinct elements in $\{0,1\}^\ell$, their encryptions remain computationally indistinguishable. We omit the details of the encoding.} to multicast $\mathsf{seed}_v$ to all other nodes in $N_u$. The combined seed held by each $v \in N_u$ is then $\mathsf{seed} = \bigoplus_{v \in N_u \cup D_u} \mathsf{seed}_v \in \{0,1\}^\ell$. Each node can then locally derive a uniform (pseudo-)random value $r^1 \leftarrow \mathsf{PRG}(\mathsf{seed}) \in \{0,1\}^\ell$.\footnote{A shorter seed is possilbe. However, seed length must satisfy $s \geq \lambda$, this does not affect the asymptotic communication complexity. So for simplicity, we set the seed length to $\ell$ and omit the distinction.}
See Algorithm~\ref{alg:seed-gen} for details.
\ignore{
\begin{newenum}
    \item \textbf{Seed generation.} Each node $v \in N_u$ samples a local random seed 
    $\mathsf{seed}_v$, and uses the topology-hiding multicast protocol $\Pithclocmc{v}{\mathsf{seed}_v}{G_u}$ to send it to all 
    other nodes $v' \in N_u \setminus \{v\}$. In addition, $u$ simulates $\Delta-N_u$ dummy 
    nodes (as described above), sampling $\mathsf{seed}_{w}$ for each $w\in D_u$, and then run 
    local topological hiding multi-cast $\Pithclocmc{w}{\mathsf{seed}_{w}}{G_u}$, sending them to all $v \in N_u$.

    \item \textbf{Shared PRG seed.} Every node $v \in N_u$ (i.e., excluding $u$) computes the 
    shared PRG seed as
    \[
        \mathsf{seed} = \sum_{v \in N_u \cup D_u} \mathsf{seed}_v.
    \]
    Note that $\mathsf{seed}$ is 
    hidden from $u$, since $u$ does not 
    receive any $\mathsf{seed}_v$ from its neighbors (by the topology-hiding multicast). 

    \item \textbf{Random number generation.} When a random number is required within $N_u$:
    \begin{enumerate}
        \item The center node $u$ samples a local share $r_0 \stackrel{\$}{\leftarrow} 
        \mathbb{F}$ uniformly at random.\jason{change this to ring 2k}
        \item All other nodes $v \in N_u$ collectively compute the shared value
        \[
            r_1 = \mathsf{PRG}(\mathsf{seed}),
        \]
        using the shared PRG seed established above.
        \item The resulting random number is $r = r_0 + r_1$, which is hidden from all 
        parties: $r_1$ is hidden from $u$ (since $\mathsf{seed}$ is hidden from $u$), 
        and $r_0$ is hidden from all $v \in N_u$ (since it is sampled locally by $u$).
    \end{enumerate}
\end{newenum}
}
\begin{algorithm}[H]
\caption{Topology-hiding shared randomness generation: $\Pigenrand{G_u}$} 
\begin{algorithmic}[1]
\medskip
    \Statex \textbf{PRG seed generation:} 
    \State Each $v \in N_u$ samples a local random seed $\mathsf{seed}_v$, and 
    invokes $\Pithclocmc{v}{\mathsf{seed}_v}{G_u}$ to multicast it to all nodes in
    $N_u \setminus \{v\}$.
    \State $u$ simulates each dummy node $w\in D_u$ by sampling $\mathsf{seed}_{w}$ 
    and runs $\Pithclocmc{w}{\mathsf{seed}_{w}}{G_u}$ to multicast it to all other nodes
    $v' \in N_u \setminus \{v\}$.

\State  Every $v \in N_u$ (i.e., excluding $u$) computes the shared 
PRG seed as
\[
    \mathsf{seed} = \bigoplus_{v \in N_u \cup D_u} \mathsf{seed}_v.
\]
\Statex \hspace{1.5em} 

\Statex \textbf{Random number generation:} 
    \State $u$ samples a local share 
    $r^0 {\leftarrow} \{0,1\}^{\ell}$ uniformly at random.
    \State All $v \in N_u$ 
    compute 
    the same shared value
    \[
        r^1 = \mathsf{PRG}(\mathsf{seed}),
    \]
    using the shared PRG seed established above.
\end{algorithmic}\label{alg:seed-gen}
\end{algorithm}

\begin{lemma}\label{lemma:correctness-seed-gen}
    Algorithm~\ref{alg:seed-gen} guarantees that each $v\in N_u$ receives a uniformly random $\mathsf{seed}$ over $\{0,1\}^{\ell}$.
\end{lemma}
\ignore{
\begin{proof}
    Each node $v \in D_u \cup N_u$ multicasts a uniformly random seed $\mathsf{seed}_v$ to all other nodes in $N_u$. By the uniform randomness of each $\mathsf{seed}_v$, the combined seed $\mathsf{seed} = \sum_{v \in N_u \cup D_u} \mathsf{seed}_v \pmod{2^k}$ is also uniformly random over $\mathbb{Z}_{2^k}$.
\end{proof}
} 
\noindent The proof is immediate.
\begin{lemma}\label{lemma:security:seed-gen}
    Upon completion of Algorithm~\ref{alg:seed-gen}, each node $v\in G_u$ does not 
    gain any knowledge about $G$ beyond $\Inp_v(G)$. Moreover, $u$ does not learn 
    $\mathsf{seed}$.
\end{lemma}
\begin{proof}
We split the proof into two cases.

\begin{tiret}
    \item \textbf{$v \neq u$:} The only communication that takes place occurs during the invocation of $\Pithclocmc{v}{\mathsf{seed}_v}{G_u}$; hence, topology-hiding is guaranteed by the topology-hiding property of $\Pithclocmc{v}{m}{G_u}$.

    \item \textbf{$v = u$:} By Lemma~\ref{lemma:sim-plm} (local privacy of multicast),
    there exists a simulator that, given only $\Inp_u(G)$, can generate the messages $u$ receives during the execution of $\Pithclocmc{v}{\mathsf{seed}_v}{G_u}$. This implies that $u$ learns nothing beyond $\Inp_u(G)$, and in particular learns no information about $\mathsf{seed}_v$.
\end{tiret}

In both cases, since the multicast message $\mathsf{seed}_v$ is uniformly random, it follows from Lemma~\ref{lemma:parallal-thc-loc-mc} that the parallel composition 
of $\Pigenrand{G_u}$ instances remains private.
\end{proof}
\ignore{
Next, we argue that neither the local topology nor the generated random number is revealed to the nodes in $N-u$. The topology hiding part follows directly from Lemma~\ref{lemma:sim-plm}. 
As for 
$\mathsf{seed}$ remaining hidden from 
$u$, this follows from the privacy guarantees of protocol
$\Pithclocmc{v}{\mathsf{seed}_v}{G_u}$.
Privacy from nodes in $N_u$ follows from
$r_0$ being hidden from all $v \in N_u$, since it is sampled locally by $u$.
}
Regarding the communication complexity of $\Pigenrand{G_u}$, 
requires 
each node $v\in N_u$ to call $\Pithclocmc{v}{m}{G_u}$ once and node $u$ to simulate $\Delta-|N_u|$ dummy nodes, resulting in the communication of
$O(|N_u|\cdot\Delta)$ group 
elements.
\ignore{
\[
|N_u|(|N_u|+\Delta-3)+|N_u|*(\Delta-|N_u|) = |N_u|(2\Delta-3)
\]
ciphertexts and
\[
|N_u|(\Delta-1)
\]
public keys
}


\paragraph{
Locally private pair-wise integer comparison.
}\label{subsec:2pc-compare} 
Given the symmetric structure of the protocol, 
all 
nodes hold secret shares of their neighbors' random numbers. The comparison proceeds as follows:

\begin{newenum}
  \item \textbf{Garbled-circuit-based 2PC.}
  Node $u$ and each $v \in N_u$ jointly evaluate a two-party garbled circuit to compute the comparison bit:
  \[
    [b_{u,v}] = ([r_u] < [r_v]).
  \]

  \item \textbf{Share dissemination.} Each $v \in N_u$ uses
  $\Pithclocmc{v}{[b_{u,v}]}{G_u}$ to distribute its share $[b_{u,v}]$ to all other nodes in $N_u$. For each dummy node $v'\in D_u$, $u$ secret shares $b_{u,v'}=1$ to every $v \in N_u$.  
\end{newenum}

\paragraph{Oblivious state update.}\label{subsec:obliv-state-up}
After the share dissemination step, $u$ and each 
node $v \in N_u$ secret-shares the 
private comparison results between $u$'s random number and the random numbers of every node in $N_u$. Each pair $(u,v)_{v\in N_u}$ then runs 2PC to obliviously update $u$'s state. This update
proceeds in three steps:

\begin{newenum}
  \item \textbf{Joint AND via 2PC.}  $u$ and each of its neighbors $v$ run 2PC to compute the conjunction of the comparison bits:
  \[
    [\mathit{joint\_and}] = \bigwedge_{v \in N_u\cup D_u} [b_{u,v}],
  \]
  which evaluates to $1$ if and only if $u$ has the smallest random number amongst all of its neighbors.

  \item \textbf{MIS membership update.} Assume that in the setup phase, each node shares its state $[\mathit{in\_MIS}]$ and $[\mathit{decide}]$, initialized to $0$, with its neighbors.
  The MIS membership bit is updated obliviously via 2PC: 
\ignore{  \[
    [\mathit{in\_MIS}] \;\leftarrow\; \neg[\mathit{decided}]\cdot[\mathit{joint\_and}] \;+\; [\mathit{decided}]\cdot[\mathit{in\_MIS}]
  \]
  } 

  \[
    [\mathit{in\_MIS}] \;\leftarrow\; (\neg[\mathit{decided}]\wedge[\mathit{joint\_and}]) \;\vee\; ([\mathit{decided}]\wedge[\mathit{in\_MIS}]).
  \]
  Note that nodes that have already decided (i.e., $[\mathit{decided}] = 1$) retain their current state, while undecided nodes enter the MIS if they win the local comparison.
  \item \textbf{Exclusion update.} To enforce the MIS independence constraint, for each pair $(u, v)_{v\in N_u}$, $u$ and $v$ jointly compute:
  \[
    [\mathit{decided}_{u,v}] \leftarrow\; [\mathit{in\_MIS}_u] \vee [\mathit{in\_MIS}_v].
  \]
  Recall that given the symmetric structure of the protocol, all 
  nodes hold secret shares of their neighbors' state, so both $u$ and $v$ posses secret shares 
  $[\mathit{in\_MIS}_u]$ and $[\mathit{in\_MIS}_v]$.
 
  Next, $v$ runs 
  $\Pithclocmc{v}{[\mathit{decided}_{u,v}]}{G_u}$ to broadcast $[\mathit{decided}_{u,v}]$ to all $v' \in N_u \cup D_u$, and for each dummy node $v' \in D_u$, $u$ runs $\Pithclocmc{v'}{[0]}{G_u}$ on its behalf to broadcast $[0]$ to all $v \in N_u$. Each pair $(u, v)$ then jointly evaluates:
\[
    [\mathit{decided}_u] \leftarrow \bigvee_{v \in N_u\cup D_u} [\mathit{decided}_{u,v}]
\]
  As a result, a node is marked as `decided' once it or any of its neighbors has joined the MIS.
\end{newenum}

\begin{lemma}
\label{lemma:correctness-oblivious-update}
 The oblivious state update protocol correctly updates the state of $u$ according to the following properties:
\begin{tiret}
    \item \textbf{MIS membership update:} If $u$ has not yet decided (i.e., $[\mathit{decided}_u] = 0$), $u$ joins the MIS if and only $u$'s random number is strictly smaller than all of its neighbors' random numbers.
    \item \textbf{Exclusion update:} 
    If $u$ has not yet decided, $u$ is eliminated from the MIS election if and only if at least one of its neighbors gets elected.
    \item \textbf{State immutability upon decision:} If $u$ has decided (i.e., $[\mathit{decided}_u] = 1$) prior to the update, $u$'s state remains unchanged---i.e., neither $[\mathit{in\_MIS}_u]$ nor $[\mathit{decided}_u]$ are modified.
    \item \textbf{Dummy node non-interference:} Dummy nodes do not affect the state update.
\end{tiret}
\end{lemma}
\begin{proof}
Correctness mainly follows from the correctness of 2PC; in addition, we 
show that once a node has decided, it does not change its own state (enforced by the 
MIS membership update circuit).
\begin{tiret}
\item \textbf{MIS membership update:} Follows from the correctness of 2PC and the correct circuit evaluation of
\[
[\mathit{joint\_and}] = \bigwedge_{v \in N_u\cup D_u} [b_{u,v}]
\]
and 

\[
    [\mathit{in\_MIS}] \;\leftarrow\; (\neg[\mathit{decided}]\wedge[\mathit{joint\_and}]) \;\vee\; ([\mathit{decided}]\wedge[\mathit{in\_MIS}]).
  \]
\ignore{\[
[\mathit{in\_MIS}] \leftarrow \neg[\mathit{decided}] \cdot [\mathit{joint\_and}] + [\mathit{decided}] \cdot [\mathit{in\_MIS}].
\]
} 
Concretely, $u$ runs a 2PC 
computation with each neighbor $v \in N_u$, after which $u$ and $v$ jointly hold secret shares of $[\mathit{joint\_and}]$,
which are then used to update the $[\mathit{in\_MIS}]$ state via the above circuit.

\item \textbf{Exclusion update:} This follows from the correctness of 2PC evaluation of
\[
[\mathit{decided}_{u,v}] \leftarrow [\mathit{in\_MIS}_u] \vee [\mathit{in\_MIS}_v]
\]
and
\[
[\mathit{decided}_u] \leftarrow \bigvee_{v \in N_u\cup D_u} [\mathit{decided}_{u,v}].
\]
Concretely, $u$ runs a 2PC 
computation with each neighbor $v \in N_u$, after which $u$ and $v$ jointly hold secret shares of $[\mathit{decided}_{u,v}]$. Each $v$ then multicasts its share of $[\mathit{decided}_{u,v}]$ to all other nodes in $N_u$. After this share dissemination, $u$ and every $v \in N_u$ hold secret shares of 
$[\mathit{decided}_{u,v}]$, enabling the secure evaluation of $[\mathit{decided}_u] \leftarrow \bigvee_{v \in N_u} [\mathit{decided}_{u,v}]$.

\item \textbf{State immutability upon decision:} This follows directly from the circuit structure: The 
clause 
$\neg[\mathit{decided}] \wedge [\mathit{joint\_and}]$ 
ensures that once $[\mathit{decided}_u] = 1$, the $[\mathit{in\_MIS}]$ state is preserved via the 
clause 
$[\mathit{decided}] \wedge [\mathit{in\_MIS}]$, and no further updates are applied to $u$'s 
state.
\item \textbf{Dummy node non-interference:}
This follows from the observation that dummy nodes contribution are an input wire value of $1$ to the AND gate, and $0$ to the OR gate, which are the identity elements for their respective operations and therefore leave the output unchanged.
\end{tiret}
\end{proof}
\paragraph{No-Op.}\label{subsec:no-op}
A party whose MIS status 
has already been decided
should not influence its neighbors in future rounds, as a node that has already been eliminated 
should not compete for MIS membership against undecided neighbors. In order to enforce this, we rewrite the secure comparison circuit as:

\[
  [b_{u,v}] \;=\; \neg[\mathit{decided}_u] \;\wedge\; (([\mathit{r}_u] < [\mathit{r}_v]) \;\vee\; [\mathit{decided}_v])
\]

\begin{lemma}
\label{lemma:correctness-noop}
Once a node $v$ has already decided, it does not prevent its undecided neighbors from joining the MIS.
\end{lemma}
\begin{proof}
Intuitively, node $u$ wins the comparison against neighbor $v$ if and only if one of the following two conditions holds: (i) $u$ holds a strictly greater random number than $v$, or (ii) $v$ has already decided and thus poses no competition. Formally, this is captured by the 
expression
\[
([\mathit{r}_u] > [\mathit{r}_v]) \vee [\mathit{decided}_v],
\]
which evaluates to $1$ whenever $v$ has already decided, regardless of the values of random numbers. The correctness of this evaluation follows directly from the correctness of 2PC, which guarantees that $([\mathit{r}_u] > [\mathit{r}_v]) \vee [\mathit{decided}_v]$ is correctly evaluated.
\end{proof}
\ignore{
\paragraph{Sending secret-shared messages.}
\jason{rewrite this as a point to point secure channel?}
In this paragraph, we describe how node $a$ secret shares its message $x$ to node $b$ and its proxy $p_b$.
We start at node $a$ and it's proxy $p_a$ holds the secret shares of node $a$'s message $x$. I.e., node $a$ and its proxy $p_a$ holds $x_0,x_1$, respectively. We intend to have node $b$ holds $x_1$ and node $p_b$ holds $x_0$.

\textbf{Node $a$ is not node b's proxy:}
Before the protocol start, node $p_b$ generates key pair $pk_{pb},sk_{pb}$. $p_b$ sends $pk_{pb}$ to $b$, $b$ then forward $pk_{pb}$ to $a$. Node $b$ also create key pair $pk_{ab},sk_{ab}$. $b$ sends $pk_{ab}$ to $a$, $a$ then forward $pk_{ab}$ to its proxy $p_a$.
\jason{observe here that there is a number of key blowup, the kab can not be reused to talk with other node. If another node d also chose c as its proxy, c will see two times kab, knowing that a and b are connected to a same node. A expensive solution/tradeoff, using MPC. One node has public key as input, another has the secret share. So the party holding the message will not know who this is for. Or we need a weaker security property.}

$p_a$ encrypts $x_1$ with $k_{ab}$, sends it to $a$. $a$ then forward $enc_{k_{ab}}(x_1)$ to $b$, $b$ decrypts and get $x_1$. 

$a$ encrypts $x_0$ with $k_{pb}$, sends it to $b$. $b$ then forward $enc_{k_{pb}}(x_0)$ to $pb$, $pb$ decrypts and get $x_0$. 
\textbf{Node $a$ is node $b$'s proxy:}
In this case, $b$ already holds the secret share of $a$'s message.

\textbf{Notes for achieving fully oblivious.}
The process above needs to run in parallel multiple instances. Each instance choose a different node as proxy, but only one instance contains the real computation (see the sending junk messages paragraph below).
We also require knowledge of maximum degree, and padds the number of messages to proxy equal to the maximum degree. The padding avoid the proxy learning how many neighbors the node has.
\jason{or we need a weaker property}
\jason{This means a blowup in the messages. The blowup factor is linear max-degree*neighbor}

\paragraph{Oblivious state update}
The node and its proxy holding secret shares of the message received and the node's state.
Observer in algorithm.~\ref{alg:plain-mis}, a node updates its state when a condition is met, based on its current state and the messages received from neighboring nodes.
With executing 2pc with the proxy, the node and the proxy holds secret share of the condition flag $flag$. If $flag$ is $1$ then update to the new state, if the $flag$ is 0, keep the old state. This can be done by running 2pc arithmetic computation to securely evaluate $flag*new\textit{-}val+(1-flag)*old\textit{-}val$.
\paragraph{Sending junk messages}
For every message sent, sender includes a secret shared bit $b$. If the message is a junk message, $b$ is $1$. Bit $b$ can then be used for running no-ops. E.g., When a node compares its rank with its neighbor, if neighbor's junk bit $b$ is $1$, then always output $1$ (smaller than), this can be achieved by securely OR $b$; when receiving neighbors 'Not in MIS', if neighbor's junk bit $b$ is $1$ always output $0$ (so does not effect the status), this can be achieve by securely AND $\lnot{b}$.

\paragraph{2pc Comparison.}
This can be done by garbled circuit~\cite{DBLP:conf/focs/Yao86,DBLP:conf/uss/MalkhiNPS04,DBLP:conf/icalp/KolesnikovS08}. 
\paragraph{2pc arithmetic computation}
This can be done by~\cite{DBLP:conf/stoc/GoldreichMW87}.
\paragraph{Open at last round.}
We achieve this by only have neighbor nodes reveal its  secret share to the center node at the last round. 
} 

\ignore{
\juan{Commented out `Open at last round.'}
\jason{I want to add it back for the security proof} \juan{This is not a subprotocol. Let's just mention it at the reight place.}\jason{should I have another subsection: secure evaluation of MIS circuit component?}
} 

\paragraph{Privacy analysis.}
We now argue that the subprotocols presented in this section---pair-wise integer comparison, oblivious state update and no-op---satisfy local privacy.

In general, the sub-protocols perform two tasks: Locally private multicast and 2PC evaluation. 
Regarding the former---and the privacy of the secret-shared data---note that each node $v \in N_u$ 
employs $\Pithclocmc{v}{m}{G_u}$ to multicast a secret share to all other nodes in $N_u$, while the remaining part of the secret share is held exclusively by the center node $u$. By the 
privacy guarantee of $\Pithclocmc{v}{m}{G_u}$, the center does not learn $v$'s 
multicast message,
so no privacy is leaked to $u$. As the other half 
of the secret share is held exclusively by $u$, the multicast message appears uniformly random to $v$ and all other nodes in $N_u$, and therefore no privacy is leaked to $v$ either. Thus, the topology hiding property is guaranteed by Lemma~\ref{lemma:sim-plm}.
Moreover, the secret share itself is uniformly random, therefore satisfying the assumption in Lemma~\ref{lemma:parallal-thc-loc-mc}, 
and preserving privacy  when composing multiple instances of $\Pithclocmc{v}{m}{G_v}$.

Regarding the latter---private evaluation 
of 
a 2PC circuit, 
%
our protocol(s) utilize 2PC and only open the result of the computation at the last round.
%
For 
any intermediate round, we 
argue the simulatability
of both evaluator and garbler of the 2PC computation as follows:
\begin{lemma}\label{lemma:2pc-sec}
    Given function $f$ and node $u$
 as the garbler holding input $x$ and 
    node $v$ as the evaluator holding input $y$, the garbled-circuit-based 2PC protocol
    privately 
    (according to Definition~\ref{def:local_priv-rand-out}) evaluates $f(x,y)$ (without opening the output---see discussion
    in Section~\ref{sec:intro}).
\end{lemma}
\begin{proof}
Let $x_i$ (resp., $y_i$) denote
the $i$-th bit of $x$ (resp., $y$),
and $\ell$ the bit length of $x$ and $y$.

\medskip
\noindent \textbf{Case 1: Garbler's view simulation:}
$u$'s view, $\View_u$, consists of its input $x$ (the secret share it holds.), 
and the messages $\{m^i_{\mathsf{OT}}\}_{i\in \ell}$ received from its neighbor 
$v$ (the garbled-circuit evaluator) during the $\ell$ OT instances. The simulator $S_u$ is given only $x$ and proceeds as follows:
\begin{tiret}
    \item For each OT instance $i$, sample $\tilde{m}^i_{\mathsf{OT}} \leftarrow \{0,1\}^{l(\lambda)}$ uniformly at random to simulate the message from the evaluator, where $\ell = l(\lambda)$, with $l(\lambda)=c \cdot \lambda$ for some small constant $c \geq 1$, denoting the 
    size of the garbled wire key. 
    \item Output $\View'_u = (x, \{\tilde{m}^i_{\mathsf{OT}}\}_{i\in \ell})$, where $\tilde{m}^i_{\mathsf{OT}}$ represents the message received in the $i$-th OT. 
\end{tiret}
By the simulation security of $\Pi_{\mathsf{OT}}$ (see Section~\ref{subsec:crypto-prelim}), the messages $u$ sends during OT reveal nothing about $y_i$ and are computationally indistinguishable from uniform random strings (based on OT constructions that has uniformly random messages; e.g., from~\cite{DBLP:conf/ccs/McQuoidRR20}), independently across all $\ell$ instances. Therefore, we have: 
\[
\View_u \approx_{\mathrm{c}} \View'_u
\]
up to the internal randomness.

\medskip
\noindent \textbf{Case 2: Evaluator's view simulation:}
$v$'s view,
$\View_v$, consists of its input $y$, 
the garbled circuit 
$C$, as well as the 
wire keys $\{k^{i}_{y_i}\}_{i\in\ell}$ 
received from 
$\Pi_{\mathsf{OT}}$ and $u$'s garbled inputs 
$\{k^{i}_{x_i}\}_{i\in\ell}$. The simulator $S_v$ is given only $y$ and proceeds as follows:
\begin{tiret}
    \item For each input wire $i$ for $y_i$, sample $\tilde{k}^{i}_{y_i} \leftarrow \{0,1\}^\ell$.
    \item For each input wire $i$ for $x_i$, sample  $\tilde{k}^{i}_{x_i} \leftarrow \{0,1\}^\ell$ uniformly at random.
    \item Sample a uniformly random garbled circuit $\tilde{C}$ of the correct size, consistent with the 
    keys $\{\tilde{k}^{i}_{y_i}\}_{i\in\ell},\{\tilde{k}^{i}_{x_i}\}_{i\in\ell}$.
    \item Output $\View^{'}_v = (y, \tilde{C}, \{\tilde{k}^i_{y_i}\}_{i\in\ell},\{\tilde{k}^{i}_{x_i}\}_{i\in\ell})$.
\end{tiret}
As each active garbled key is sampled uniformly at random by 
$u$ in the real world, the simulated keys are identically distributed to the real 
keys. By the send-privacy 
property of $\Pi_{\mathsf{OT}}$, $v$ learns nothing about the inactive keys 
$k_{1-y_i}^{i}$. Moreover, $v$ has no information about $k_{1-x_i}^{i}$. Since $v$ holds only the active keys and can decrypt only one path through the circuit, all remaining garbled gates are computationally indistinguishable from random ciphertexts; hence $\tilde{C}$ is computationally indistinguishable from the real $C$. 
Therefore, we have: 
\[
\View_v \approx_{\mathrm{c}} \View'_v
\]
up to the internal randomness.
\end{proof}

It is easy to see that the 2PC computation without opening trivially satisfies Definition~\ref{def:local_priv-rand-out}.

The above argues the privacy of one 2PC evaluation between two nodes. 
As the center node $u$ runs a separate 2PC instance with each of its neighbors individually, it needs to be argued that such a composition preserves topology hiding. This follows since
$u$ 
communicates with every neighbor $v \in N_u$ (whose edges 
are in $\Inp_u(G)$) separately, 
and each neighbor $v$ communicates only with the center node $u$ 
(via an edge that is also in $\Inp_v(G)$). In addition, the messages exchanged in each 2PC instance are uniformly random (by the security of the garbled-circuit protocol), and as such they carry no information that could reveal the participation pattern across instances. 

As for opening at the very last round, where 
$u$ opens the output wire key to 
$v$ upon completion of the evaluation, this can be easily simulated. $S_u$ runs the garbler's algorithm honestly to generate all wire keys $\{(k^i_0, k^i_1)\}_{i\in\ell}$. 
The simulator $S_u$ simulates the message received by $u$ in the opening phase by sending the output wire key $k^{\mathsf{out}}_{f(x,y)}$ corresponding to the correct output. 
This is consistent by construction and requires no additional information beyond what $S_u$ already holds.
\ignore{
\section{Compiling \textsf{LOCAL} to \textsf{MR}}

Our compiler, essentially, allows each message between two nodes (and in particular, from one node to its neighbor) to be delivered within a fixed amount of rounds, without the destination learning the ID of the sender. To hide the senders' IDs, the compiler uses public key cryptography combined with a proxy system, and assumes 
nodes know 
all neighbors' public keys. 

\paragraph{Proxies.} To hide the sender of any message $m_u$ going from node $u$ to another node $v$, node $v$ will select one of its neighbors $w$, chosen uniformly at random (from among $N_v$), to serve as its (i.e., $v$'s) proxy for the duration of the protocol. This proxy will be used as an intermediary when a message is sent to $v$. Before the protocol is run, each node $v$ will broadcast the public key of its proxy $w$ to its neighbors.


\paragraph{Doubly encrypted messages.} To hide the sender of any message $m_u$ going from node $u$ to another node $v$, node $u$ prepares a doubly encrypted message $m_u'$. More precisely, $u$ first encrypts $m^1_u=(m_u, k_v)$ using the public key of $v$ (where $k_v$ is the public key of $v$), then encrypts the output $m'_u=(m^1_u,k_w)$ using the public key of $v$'s proxy $w$,  and the end result is $m'_u$.

\paragraph{Private Message Passing} Using the above notions, we can specify how messages are sent to maintain privacy. When a node $u$ wants to send a message to its neighbor $v$ it will first prepare a doubly-encrypted message $m'_u$ and send it to $v$. Once $v$ receives the message and is unable to read its contents (after trying to decrypt it), it will send the original message to its proxy $w$. Following this, $w$ will decrypt the message (since it was encrypted with $w$'s public key), thereby removing the first layer of encryption, yielding $m^1_u$. It will be unable to read the contents of the message and will send it back to $v$. Now, $v$ will be able to remove the second layer of encryption, resulting in the original message $m_u$, which $v$ is able to read. This modification to message passing prevents nodes from learning the original sender of a message.

\begin{theorem}
    Sending a message using the message compiler takes $3$ rounds.
\end{theorem}
\begin{proof}
    Node $u$ wants to send a message $m$ to node $v$ using the message compiler. In the first round, node $u$ sends $m'_u$ to node $v$ who decrypts the message and is unable to read its contents. In the second round, node $v$ will send the message to its proxy $w$ who will remove the first layer of the encryption. In the third round, node $w$ will send the message $m^1_u$ to node $v$ who will decrypt it and read its contents.
\end{proof}

\begin{theorem}
    The message compiler simulates the multiset receive model.
\end{theorem}
\begin{proof}
    Fix a node $u$ with proxy $p$ and let $v\in N_u$. Let $m_v$ be a message sent from $v$ to $u$. Following the message compiler described above once $u$ receives $E_u(m_v)$ it also has received $E_p(E_u(m_v))$. With high probability if $u$ encrypts $E_u(m_v)$ with the public key of $p$ it differs from the $E_p(E_u(m_v))$ it received. Therefore, with probability at most $1/d_u$ $u$ will be able to determine the original sender of a message.

\end{proof}

\begin{corollary}
    An algorithm using the message compiler satisfies local privacy.
\end{corollary}

} 

\subsection{The Locally Private MIS Algorithm}

Finally, in this section we 
present our locally private MIS algorithm, $\Pilpmis{\cdot}$. 
At a high level, each neighborhood $G_{u}$ first establishes private channels via $\Pisetupppsc{G_{u}}$, and then generate a shared random seed using 
$\Pigenrand{G_u}$.
Nodes then execute a local privacy-preserving version of Luby's algorithm. The protocol 
consists of a main loop, where in each iteration, node $u$ generates a local random value $r^0$ while each node $v \in N_{u}$ locally generates a random value $r^1$ 
using the random seed established in the setup phase, resulting in $u$'s random number $r_u = r^0 \oplus r^1 \in \{0,1\}^{\ell}$
By the symmetric structure of the protocol, node $v$ acts as a perimeter node in each $G_u$ instance, for all $u \in N_{v}$;
consequently, $u$ and $v$ 
also secret-share $v$'s random number $r_v$, enabling them to perform 
a private integer
comparison via 2PC of $r_u$ and $r_v$
and obtain the output share of the comparison result. 

After the 2PC 
comparison, each perimeter node in $N_{u}$ multicasts its output share to the other nodes in $N_{u}\setminus\{v\}$. 
With the outcome of the comparison result between $u$ and each $v \in N_u$ secret-shared between each pair $(u, v)$, each such pair obliviously updates $u$'s state via 2PC, deciding whether $u$ should join the MIS (if $u$'s random number is smaller than all of $v$'s, $v \in N_{u}$), or not. Subsequently, each pair further relies on 2PC to obliviously determine whether node $u$ should be eliminated, conditioned on whether one of its neighbors has joined the MIS.

After $O(T)$ iterations, the nodes exit the main loop, with each perimeter node sending its output share to the center node, which reconstructs the secret-shared result and learns whether it is in the MIS or not.

We require the algorithm to output a valid and locally private MIS with overwhelming probability in $\lambda$, the security parameter,
which we achieve by setting the number of rounds to $T = O(\mathsf{polylog}(n))$ 
and assuming $n = O(\lambda)$.

\paragraph{The MIS algorithm in detail.}
$\Pilpmis{G}$ is presented in Algorithm~\ref{alg:pp-mis} below. 
\begin{algorithm}[H]
{\small
\begin{algorithmic}[1]

\Statex \hspace{\algorithmicindent} 
    Each neighborhood $G_u$ runs the algorithm in parallel, with $u$ acting as the center node of that instance.
    \medskip
    
\Statex \textbf{Setup Phase} (it runs once before the main loop)
\State Node $u$, $u \in V$, initializes binary secret shares $[\mathit{in\_MIS}](u) \leftarrow 0$, $[\mathit{decided}](u) \leftarrow 0$ with all its neighbors.
\State Node $u$ invokes $\Pisetupppsc{G_u}$ 
to establish private channels within $G_u$. We denote the set of public keys of nodes in $N_u$ as $\{pk_{v}\}_{v\in N_u}$.
Recall that in $\Pisetupppsc{G_u}$, $u$ also simulates $\Delta-|N_u|$ dummy nodes; we denote the set of dummy nodes as $D_u$, and the set of their public keys as $\{pk_{w}\}_{w\in D_u}$. 
\State Nodes in $G_u$ execute 
$\Pigenrandseed{G_u}$, 
resulting in each $v\in N_u$ individually holding the PRG seed $seed_u$.
\newcounter{myfoot}
\addtocounter{footnote}{1}
\setcounter{myfoot}{\value{footnote}}
    \algstore{myalg}
    \end{algorithmic}
}
\caption{Locally Private 
MIS Algorithm: $\Pilpmis{G}$
}
\label{alg:pp-mis}
\end{algorithm}

\begin{algorithm}[H]
{\small
\begin{algorithmic}[1]
\algrestore{myalg}
\Statex
\Statex \textbf{Main Loop} (repeats for $T=c\log^{2}{n}$ rounds.$^{\arabic{myfoot}}$
)

\For{$t = 1, 2, \dots, T$} 
    \State \quad $u$ and nodes in $N_u$ run $\Pigenrandnum{G_u}$, resulting in $u$ holds $r^0$ and all $v\in N_u$ hold $r^1$, with $r_u=r^0\oplus r^1$.
    
    \Comment{Symmetrically, each $v \in N_u$ also acts as a center node in its own $G_v$ 
    instance; 
    hence $u \in N_v$, and both $u$ and $v$ hold secret shares of $v$'s random number $r_v$.}
    \Statex 
    \For{each $v \in N_u$}
        \State $u$ and $v$ jointly evaluate a garbled-circuit-based 2PC 
        with $u$ as the garbler and $v$ as the evaluator, to compute:
       \begin{equation}
          [b_{u,v}] \;=\; \neg[\mathit{decided}_u] \;\wedge\;
          \bigl(([\mathit{r}_u] < [\mathit{r}_v]) \;\vee\; [\mathit{decided}_v]\bigr).
  \label{eq:comp}
\end{equation}
    \EndFor
    \State Nodes in $N_u \cup D_u$ 
    invoke $\Pithclocmc{\cdot}{\cdot}{G_u}$ to send their secret shares to other nodes in $N_u$:

\quad Each $v \in N_u$ invokes $\Pithclocmc{v}{[b_{u,v}]}{G_u}$ 
    to distribute its share of $[b_{u,v}]$ to all nodes in 
    $N_u \setminus \{v\}$;
 
 \quad node $u$ simulates the dummy nodes comparison results:
For each $w \in D_u$, $u$ creates $b_{uw} = 1$,

\quad generates secret share $[b_{uw}]$, and sends $\mathsf{Enc}_{pk_v}([b_{uw}])$ to all $v \in N_u \setminus \{v\}$.


\State $u$ and each $v \in N_u$ run a garbled-circuit-based 2PC garbled circuit, with $u$ as the garbler and $v$ as the evaluator, to compute:
    \begin{equation}
      [\mathit{joint\_and}] \;=\; \bigwedge_{v \in N_u \cup D_u} [b_{u,v}]
      \label{eq:joint-and}
    \end{equation}
    
    \State MIS membership is updated obliviously via 2PC between $u$ and each $v\in N_u$:
    \begin{equation}
      [\mathit{in\_MIS}](u)\;\leftarrow\;
       (\neg[\mathit{decided}](u)\land[\mathit{joint\_and}])
      \;\lor\; ([\mathit{decided}](u)\land[\mathit{in\_{MIS}}](u)).
  \label{eq:update-MIS}\end{equation}

\Comment{Symmetrically, each $v \in N_u$ also acts as a center node in its own 
instance; hence $u \in N_v$, and both $u$ and $v$ hold secret shares of $v$'s in MIS bit $[\mathit{in\_{MIS}}](v)$.}
   
    
  \For{each $v \in N_u$} (the decided bit is updated via 2PC)
        \State $u$ and $v$ jointly evaluate a garbled-circuit-based 2PC to compute:
    \begin{equation}
      [\mathit{decided_{u,v}}] \;\leftarrow\;
    [\mathit{in\_{MIS}(u)}] \;\vee\; [\mathit{in\_{MIS}}(v)].
    \label{eq:update-pair-dec}\end{equation}
    \EndFor
 

    \State Nodes $v$ in $N_u \cup D_u$ invoke $\Pithclocmc{v}{}{G_u}$ to send secret shares to other nodes in $N_u$:
 
 \quad Each $v \in N_u$ calls $\Pithclocmc{v}{[decided_{u,v}]}{G_u}$ 
    to distribute its share of $[decided_{u,v}]$ to all $v' \in N_u \setminus \{ v\}$;
 
    \quad $u$ simulates the dummy nodes results as secret-shared bits equal to $0$ to all $v\in N_u$: For each 
    
    \quad $w\in D_u$, $u$ creates $decided_{uw}=0$, generates secret share  $[decicided_{uw}]$, and
    calls $\Pithclocmc{v}{[decided_{uw}]}{G_u}$ 
    
    \quad to send $[decided_{uw}]$ to all $v\in N_u$.
    \State $u$ and each $v \in N_u$ run 2PC 
    to compute:
    \begin{equation}
      [\mathit{decided}(u)] \;=\; \bigvee_{v \in N_u \cup D_u} [decided_{u,v}].
      \label{eq:update-dec}
    \end{equation}
\EndFor
\Statex
\Statex \textbf{Output} (Output MIS result for each node individually)
\State Each node in $v\in N_u$ sends $[in\_{MIS}]$ to $u$.
\State $u$ outputs $in\_{MIS}$.
\end{algorithmic}
}
\end{algorithm}
\footnotetext{In fact, to achieve negligible error, setting $T = \omega(\log n)$ suffices (assuming $n = O(\lambda)$). For simplicity, we set $T = c\log^2 n$ for a small constant $c$.}
\addtocounter{footnote}{1}
\ignore{ 
\subsection{Proxy-aided Construction}
Utilizing the compiler described above we can a few modifications to Luby's algorithm for computing the MIS to obtain a \emph{locally private} algorithm.

\begin{algorithm}[h]
    \begin{algorithmic}[1]
        \State $status(v)$ = undecided
        
        \While {True}
        \If {$d(v) = 0$}
        \State   $status(v)$ = yes  // belongs to MIS
        \Else
        \State Independently and  uniformly choose
        a \emph{random} (real) number 
        \State from the interval $[0,1]$. Call this the \emph{rank} of $v$.
        \For{$u\in N_v$}
        \State $p$ is proxy for $u$
        \State $v$ sends $E_{p}(E_u(rank))$ to $u$ with $count=0$
        \EndFor
        \EndIf
        \If {$v$ receives a message $m$ from $w$ with $count<2$}
        \If {$m'=D_v(m)$ is not junk}
        \If{$m'$ has a lower rank than $v$}
        \State $v$ unmarks itself  // tie-breaking step
        \State $v$ sends junk message to its neighbors
        \EndIf
        \If {$v$ is (still) marked}
        \State  $status(v)$  = yes    // $v$ is the lowest ranked among its neighbors
        \For {$u\in N_v$}
        \State $p$ is proxy for $u$
        \State $v$ sends $E_{p}(E_u(\text{Not in MIS}))$ to $u$ with $count=0$
        \EndFor 
        \EndIf
        \If {$v$ receives a message from a neighbor that says Not in MIS}
        \State $status(v)$ = no // not belongs to MIS
        \State $v$ sends junk message to its neighbors
        \EndIf
        \Else
        \If {$proxy=True$}
        \State $v$ sends $m'$ to $w$ with $count=count+1$
        \Else
        \State $v$ sends $m$ to $p$ with $count=count+1$
        \EndIf
        \State $v$ sends junk messages to its other neighbors
        \EndIf
        \Else
        \State $v$ sends junk message to its neighbors
        \EndIf
        \EndWhile
    \end{algorithmic}
    \caption{MIS Algorithm: for node $v$ } \label{alg:mis}
\end{algorithm}

\begin{algorithm}[h]
    \begin{algorithmic}[1]
        \State $status(v)$ = undecided
        \While {True}
        \If {$d(v) = 0$}
        \State   $status(v)$ = yes  // belongs to MIS
        \Else
        \State Independently and  uniformly choose
        a \emph{random} (real) number 
        \State from the interval $[0,1]$. Call this the \emph{rank} of $v$.
        \For{$u\in N_v$}
        \State $p$ is proxy for $u$
        \State $v$ sends $E_{p}(E_u(rank))$ to $u$ with $num\_hops=0$
        \EndFor
        \If{$v$ receives a message $m$ with $num\_hops=0$}
        \State $v$ sends $m$ to its proxy with $num\_hops=num\_hops+1$
        \ElsIf{$v$ receives a message $m$ from $u$ with $num\_hops=1$}
        \State send $D_v(m)$ to $u$ with $num\_hops=num\_hops+1$
        \ElsIf{$v$ receives a message $m$ with $num\_hops=2$}
        \If{$m'=D_v(m)$ is not junk}
        \If{$m'$ has a lower rank than $v$}
        \State $v$ unmarks itself // tie-breaking step
        \State $v$ sends junk message to its neighbors
        \EndIf
        \If {$v$ is (still) marked}
        \State $status(v)=yes$ // $v$ is the lowest ranked among its neighbors
        \For{$u\in N_u$}
        \State $p$ is proxy for $u$
        \State $v$ sends $E_p(E_u(\text{Not in MIS}))$ with $num\_hops=0$
        \EndFor
        \EndIf
        \If{$m'$ says "Not in MIS"}
        \State $status(v)=no$
        \State $v$ sends junk message to its neighbors  
        \EndIf
        \EndIf
        \EndIf
        \EndIf
        \EndWhile
    \end{algorithmic}
    \caption{MIS Algorithm: for node $v$ } \label{alg:mis}
\end{algorithm}

\begin{theorem}
    Algorithm 1 preserves local privacy for the MIS property.
\end{theorem}
\begin{proof}
    
\end{proof}

\subsection{Setup} 
Each node will have a public and private key associated with it for encrypting messages. Before the protocol begins, each node will send its public key to each of its neighbors. Next, each node $v$ will select one of its neighbor's public key and this node $w$ will serve as $v$'s proxy. Then, $v$ will broadcast the public key of $w$ to each of its neighbors.

\subsection{Joining the MIS}
When a node $u$ decides that it belongs to the MIS then it will broadcast to each of its neighbors $v$ a message stating that $v$ is not in the MIS and continues broadcasting this message to its neighbors for the remainder of the protocol. This is where the homomorphic encryption will be utilized as it prevents $v$ from learning how many of its neighbors joined the MIS. Instead, it will only be able to learn that at least one of its neighbors is in the MIS.

\subsection{Protocol}
Utilizing the modifications described above we can now describe the protocol.

\subsection{Guarantees?}
Is this section needed here. We may need to set it up with the locally private definition separately or locally private is specifically described for each algorithm.

\subsection{Analysis}

} 

\paragraph{Correctness and privacy analysis.}
Correctness of $\Pilpmis{\cdot}$ follows from the correctness of 
2PC and the public-key encryption scheme, in conjunction with the respective building-block statements
established in Section~\ref{subsec:obliv-state-up},
which show that the state is updated correctly according to Luby's algorithm, and that both dumy nodes and already-decided nodes do not interfere with the state updates of their neighbors.
\ignore{
\jason{TODO: add definition of the global localmc...}
Before we start the security proof, recall that we only define local private multicast $\Pithclocmc{v}{m}{G_u}$ within a single instance $G_u$. We now define the global local private multicast $\Pithcgloblocmc{M}{G}$.
In our scenario every node $v$ intends to send a different message to each neighborhood $G_{v_i}$, which $v$ resides in. Recall that to hide the degree of the center of each neighborhood, the center acts as the dummy node, to padd the message number to maximum degree $\Delta$. Each node therefore receives exactly $\Delta-1$ (node does not sent to itself) messages in each neighborhood it resides in, making the number of messages received identical regardless of the true degree of the $v_i$; therefore, since $\Inp_v$ does not contain the degree of $v_i$, the simulator, fed only with $\Inp_v$, can faithfully simulate this without any additional knowledge.

    We decompose $\Pithcgloblocmc{\cdot}{\cdot}$ into parallel executions indexed by pairs ($G_{v_i},w$), for all $v_i \in V$ and node \juan{Use $w$ instead of $v'$.}\jason{i use $x$ since w is the specific node, v is the all nodes in V} $w \in D_u \cup N_u$. In the instance indexed by ($G_{v_i},w$), $w$ sends a message $m^{G_{v_i}}_{w}$ to all nodes within $N_{v_i}$.\\
    Concretely, we define:
\[
\Pithcgloblocmc{\cdot}{G}\triangleq \Big\|_{v_i \in V} \Big(\Big\|_{w \in D_{v_i}\cup N_{v_i}} \Pithclocmc{w}{m^{G_{v_i}}_{w}}{G_{v_i}}\Big).
\]

The simulator $S_{\Pithcgloblocmc{G},v}$ is composed of the simulators $S_{\Pithclocmc{w}{m^{G_{v_i}}_{w}}{G_{v_i}},v}$ for each instance. We show in lemma~\ref{lemma:priv-mis-proof} that the each message $m^{G_{v_i}}_{w}$ used in $\Pilpmis{G}$ are uniformly random; consequently, each instance is independent of all others, and the parallel composition is therefore valid.

We prove formally that when the messages are uniformly random, then there exist a simulator $S_{\Pithcgloblocmc{G},v}$ that simulates $\Pithcgloblocmc{G}$ satisfying def.~\ref{def:local_priv-rand-out}.
\begin{lemma}\label{lemma:parallal-thc-loc-mc}
 Protocol $\Pithcgloblocmc{}$
 satisfies local privacy with simulatable output 
 (Def.~\ref{def:local_priv-rand-out}) when $m$ is 
 uniformly random. 
\end{lemma}
\begin{proof}
Without loss of generality, fix an arbitrary ordering of the instances $\Pithclocmc{w}{m^{G_{v_i}}_{w}}{G_{v_i}}$ and label them $1, \dots, m$, where $m$ is the total number of instances.

    We proceed to prove the security in hybrid argument.
    For $i = 0, 1, \dots, m$, define the hybrid $H_i$ as the experiment in which the first $i$ instances $\Pithclocmc{w
    }{m^{G_{v_i}}_{w}}{G_{v_i}}$ (according to the fixed ordering) are executed as the real protocol, while the remaining $m - i$ instances are replaced by their simulated counterparts. That is:
\[
H_i \triangleq \underbrace{\Big\|_{k=1}^{i} \Pi_{k}}_{\textit{real}} \; \underbrace{\Big\|_{k=i+1}^{m} S_{k}}_{\textit{simulated}},
\]
where $\Pi_k$ denotes the $k$-th  $\Pithclocmc{w}{m^{G_{v_i}}_{w}}{G_{v_i}}$, under the fixed labeling, and $S_k$ denotes the $k$-th $S_{\Pithclocmc{w}{m^{G_{v_i}}_{w}}{G_{v_i}},v}$.\jason{Thinking of change the protocol to superscript, i.e., $S^{A}_{v}$. The protocol name is too long...}
Observe that $H_0$ corresponds to the fully simulated execution and $H_m$ corresponds to the real execution.

We now show that for every $1\leq i \leq m$, the hybrids $H_{i}$ and $H_{i-1}$ are computationally indistinguishable. 

$H_{i-1}$ and $H_i$ differ only in the $i$-th instance: in $H_{i-1}$, instance $i$ is simulated via $S_i$, whereas in $H_i$, instance $i$ is the real protocol $\Pi_i$. All other instances $k \neq i$ are identical across $H_{i-1}$ and $H_i$. Hence, it suffices to argue indistinguishability in the $i$-th instance and that the remaining instances are independent of 
the $i$-th instance.

Concretely, in the $i$-th instance, node $w\in N_{v_j}\cup D_{v_j}$ multicast message $m^{G_{v_j}}_{w}$ to all nodes $w'\in N_{v_{j}}\setminus\{w \}$, we therefore can write the $i$-th instance as $\Pithclocmc{w}{m^{G_{v_j}}_{w}}{G_{v_j}}$ and its corresponding simulator as $S_{\Pithclocmc{w}{m^{G_{v_j}}_w}{G_{v_j}},v}$

To simulate, the simulator samples an uniformly random message $m^{G_{v_j}}_{w}$ then reuse the same construction of simulator in lemma.~\ref{lemma:sim-plm}. 

Since the output $m^{G_{v_j}}_{w}$ fed into both the real and simulated executions is uniformly at random, and the indistinguishability of the protocol messages follows directly from lemma.~\ref{lemma:sim-plm}, the joint distribution of protocol messages and outputs is identical in the real and simulated worlds.

Furthermore, by the uniform randomness of $m^{G_{v_j}}_{w}$, the $i$-th instance is independent of all other instances in the hybrids. We argue this formally for each case:

For the perimeter nodes in $G_{v_j}$: the messages consist of encryptions of $m$ under the receiving node's public keys, together with the plaintext $m$ itself. Since $m$ is sampled uniformly at random across all instances, and the encryption of an uniformly random plaintext yields an uniformly random ciphertext, the view of the perimeter node are independent across all instances.

For the center node $v_j$: it receives only a set of ciphertexts and public keys. Since the public keys are fixed and identically distributed in both the real and simulated worlds (as they are part of the input fed into both executions) and the ciphertexts are encryptions of uniformly random plaintexts, the view of the center node carries no correlation across instances, and is therefore independent of all other instances in both worlds.

Thus, $H_{i}$ and $H_{i-1}$ are indistinguishable.

Repeating the above argument for every $i \in \{1, \dots, m\}$ and invoking transitivity of computational indistinguishability, we conclude that
\[
H_0 \approx_c H_1 \approx_c \cdots \approx_c H_m,
\]
and hence the fully simulated execution $H_0$ is computationally indistinguishable from the real execution $H_m$.
\end{proof}

}
Next, we show 
that $\Pilpmis{\cdot}$ satisfies privacy according to Definition~\ref{def:local_priv}.
\begin{theorem}\label{theorem:priv-mis-proof}
Protocol $\Pilpmis{\cdot}$
satisfies Local Privacy.
\end{theorem}
\begin{proof}
   Recall the definition of Local Privacy (Definition~\ref{def:local_priv}). We construct  a simulator $S_{\Pilpmis{G},w}$ that satisfies: 
    $$
\{ S_{\Pilpmis{G},v}(\Inp_v(G),out_v)\}
\approx_{\mathrm{c}} \{{\cal E} \gets (\exec_{\Pilpmis{G}}(G) \mid \Out_v\!=\! out_v) \colon \View_v({\cal E})\}.
$$

Each node $v \in V$ receives output $out_v\in\{0,1\}$, denoting whether it is in the MIS or not.
As input, the simulator takes $G$, same as the MIS algorithm.
\ignore{The protocol $\Pilpmis$ can be written as composition of sequential execution phase. Each phase may comprise multiple instances of a common sub-protocol executed in parallel (e.g., $\Piglobsetupppsc{G}$ comprise of parallel $\Pisetupppsc{G_{v_i}}$), with all instances within a given phase initiating simultaneously. 
}
The protocol $\Pilpmis{G}$ can be written as a sequential composition of subprotocols, where each subprotocol is itself a parallel composition of smaller subprotocol instances (e.g., $\Piglobsetupppsc{G}$ comprises of parallel $\Pisetupppsc{G_{v_i}}$ instances), with those smaller instances within each sub-protocol initiated synchronously and simultaneously. Thus, observe from Algorithm~\ref{alg:pp-mis}, we can decompose $\Pilpmis{G}$ as:
\begin{align*}
&\Piglobsetupppsc{G} \circ \Pithcgloblocmc{\cdot}{G}
\circ
\\
&\Big(\Pi^\mathsf{no\textit{-}open}_\mathsf{GC}(\cdot) \circ \Pithcgloblocmc{\cdot}{G} \circ \Pi^\mathsf{no\textit{-}open}_\mathsf{GC}(\cdot) \circ \Pithcgloblocmc{\cdot}{G} \circ \Pi^\mathsf{no\textit{-}open}_\mathsf{GC}(\cdot)\Big) ^{O(T)}\circ
\\
&\Pi_\mathsf{GC}^\mathsf{open}(\cdot),
\end{align*}
where
the $\Pithcgloblocmc{\cdot}{G}$ execution after $\Piglobsetupppsc{G}$ corresponds to the parallel composition of
$\Pigenrandseed{G_u}$ executions, for all $G_u\in G$;
 $\Pi^\mathsf{no\textit{-}open}_\mathsf{GC}$ denotes garbled-circuit-based 2PC without opening; $\Pi_\mathsf{GC}^\mathsf{open}$ denotes the opening phase of the garbled-circuit-based 2PC; and 
 $\Big( \Pi\Big) ^{O(T)}$ denotes a loop of 
 $O(T)$ iterations of protocol $\Pi$.

At a high level,
all sub-protocols except the final opening phase satisfy Definition~\ref{def:local_priv-rand-out}, as established in Section~\ref{subsec:subprot-lpc}. The final opening is handled separately: Since its output coincides with the private MIS output, which is revealed to the node, 
it suffices for it to satisfy  Definition~\ref{def:local_priv}. 
For the remaining sub-protocols, we established in Sections~\ref{subsec:composition} and~\ref{subsec:mis-bb} that they satisfy Definition~\ref{def:local_priv-rand-out}, provided their outputs are also simulatable.
In our case, the outputs are uniformly random and therefore trivially simulatable. To illustrate further:

\begin{tiret}
    \item $\Pi^{\mathsf{no\text{-}open}}_{\mathsf{GC}}$: The output is null, and by Lemma~\ref{lemma:2pc-sec}, it satisfies Definition~\ref{def:local_priv-rand-out}.
    \item $\Piglobsetupppsc{G}$: The output consists of uniformly randomly sampled public keys. By Lemma~\ref{lemma:parallel-p2p}, it satisfies Definition~\ref{def:local_priv-rand-out}.
    \item $\Pithcgloblocmc{\cdot}{G}$: The messages received are either garbled wire keys (which appear independently and uniformly random to the receiver, as the receiver holds only one of the two keys for each wire and cannot distinguish it from a uniformly random string), uniformly random public keys, or uniformly random seeds. By Lemma~\ref{lemma:parallal-thc-loc-mc}, it satisfies Definition~\ref{def:local_priv-rand-out}.
\end{tiret}
Consequently, the simulator for a node $v$, with only $v$'s initial graph knowledge and the subprotocol's data input,
can simulate a joint distribution of outputs and messages that is identical to that of the real-world execution, for all subprotocols excluding the final opening.

Next, we proceed to prove the composition of all subprotocols except for the final opening phase using a hybrid argument.
We label each subprotocol from $1$ to $q$ based on the order the execution takes place.
For $i = 0, 1, \dots, q$, define the hybrid $H_i$ as the experiment in which the first $i$ subprotocols (according to the execution ordering) are executed as the corresponding real protocol, while the remaining $q - i$ subprotocols are replaced by their simulated counterparts. More formally,
\[
H_i \triangleq \Pi_{1} \circ\, \ldots \,\circ \Pi_{i} \circ S_{i+1} \circ\, \ldots \,\circ S_{q}.
\]

\noindent Thus, $H_0$ corresponds to the fully simulated execution and $H_q$ corresponds to the real execution.

We show that for any $i$, the view of a node $v$ in $H_{i-1}$ and $H_i$ are identically distributed. It is easy to see that $Hr_i$ and $H_{i-1}$ are identical from protocol instance $1, \dots, i-1$.
We observe 
that the input to the $i$-th subprotocol is fully determined by the initial input together with 
the messages and outputs of all preceding sub-protocols $1, \dots, i-1$, all of which are identically distributed in $H_{i-1}$ and $H_i$; consequently, the input to the $i$-th subprotocol is identically distributed in both hybrids, conditioned on any fixed node randomness. Since the $i$-th sub-protocol receives the same input distribution in both hybrids and satisfies Definition~\ref{def:local_priv-rand-out}, its messages and output are therefore also identically distributed in $H_{i-1}$ and $H_i$. 
Applying this argument inductively for each $j \in \{i+1, \dots, q\}$, the input to the $j$-th sub-protocol is identically distributed in both hybrids,
and so are the messages and output of every subsequent sub-protocol are also identically distributed in both hybrids. We therefore conclude that the joint distribution of all messages and outputs is identical in $H_{i-1}$ and $H_i$, and hence:
\[
H_{i-1} \approx_c H_i.
\]

Repeating the above argument for every $i \in \{1, \dots, q\}$ 
we conclude by transitivity that
\[
H_0 \approx_c H_1 \approx_c \cdots \approx_c H_q,
\]
and hence $H_0 \approx_c H_q$---i.e., the fully simulated execution is computationally indistinguishable from the real execution.

Finally, we show
that the opening phase satisfies Definition~\ref{def:local_priv}. The only message exchanged in the opening phase corresponds to the perimeter node sending the garbled output wire key to the center node. In $\Pilpmis{G}$, the center node receives the garbled output wire key corresponding to its output $out \in \{0,1\}$. Since the simulator for the center node runs the garbler's algorithm honestly, it holds all wire keys $\{(k^i_0, k^i_1)\}_i$ as well as the output. Therefore, the simulator sends the output wire key $k^{\mathsf{output}}_{out}$ 
corresponding to the correct output to the center node. Since the simulator generated the keys itself and knows the output, this is consistent by construction, and the simulated opening is identically distributed to the real opening and therefore satisfies Definition~\ref{def:local_priv}.
\ignore{

   We construct simulator $S_{\Pilpmis,v,n}$ by composing simulators $S_{\Pithclocmc{}{},v,n}$, $S_{\Pisetupppsc{},v,n}$ and simulating the garbled circuit's input and output.

   For messages received with $\Pithclocmc{}{}$ and $\Pisetupppsc{}$, $S_{\Pilpmis,v,n}$ calls $S_{\Pithclocmc{}{},v,n}$ and $S_{\Pisetupppsc{},v,n}$ to simulate the messages, respectively.

   As per the garbled circuit evaluation: \\
   \textbf{$v$ is in the perimeter} When $v$ is not the center node, it is the evaluator in the garbled circuit. $v$ receives garbled circuits and garbled inputs as messages and it does not receive the evaluation output. With both the garbled input and garbled circuit is computational indistinguishable~\cite{DBLP:conf/focs/Yao86, DBLP:conf/ccs/BellareHR12} from a uniform random string, the simulator just send uniform random strings to $v$.\\
   \jason{todo: integrate the only open at last phase}
  \textbf{$v$ is in the center:} For the instances $v$ is the center node, $v$ is the garbler for the garble circuit. $v$ receives messages in the oblivious transfer protocol (when sending garbled inputs to the evaluator ) and the final output.
  The messages in oblivious transfer protocol is simulatable by the simulation secure guaranteed by the oblivious transfer. The output is fed to simulator $S_{\Pilpmis,v,n}$ as input. With the knowledge of the output, the simulator sends the garbled output wire corresponding to the output.
   }
\end{proof}
\paragraph{Round and communication 
complexity.}\label{subsec:mis-comm-complexity}
Regarding the number of rounds, by using a constant-round garble-circuit-based 2PC protocol, 
the total round complexity \juan{Changed:} is $O(\polylog(n))$. 

Next, we examine the communication cost of each protocol component separately.
The Setup Phase initialization can be done without interaction by each party setting its share(s) to $0$.
For establishing point-to-point private channels within each neighborhood $G_u$, the communication complexity is 
$O(|N_u| + \Delta \cdot  |N_u|)$ group elements for each neighborhood $G_u$ (see Section~\ref{subsec:subprot-lpc}).
For generating shared random seeds, the communication complexity is 
$O(\Delta\cdot |N_u|)$) group elements for each neighborhood $G_u$
(see Section~\ref{subsec:subprot-lpc}).
As a result, the total communication complexity in the Setup Phase is $O(\Delta \cdot (\Delta+|N_u|))$ group elements for each neighborhood $G_u$. 

Regarding the Main Loop, let $\ell$ denote the bit length of the random numbers, representing elements in $[0,2^{\ell})$, where $\ell = l(\lambda)$ with $l(\lambda) = c \cdot \lambda$ for some small constant $c \geq 1$. 
At each round, the 2PC protocol for comparison with each neighbor (Eq.~\ref{eq:comp}) 
requires communication of $\ell+2$ garbled gates and $\ell+2$ OT computations. 
Thus, at each round, the protocol incurs the communication 
of $O(|N_u|(\ell + \Delta))$ 
garbled gates and $O(|N_u|(\ell + \Delta))$ OT instances for each neighborhood $G_u$. This complexity is dominated by two contributions: 
$O(\ell)$ garbled gates and OT instances for each edge in $G_u$, arising from the comparison circuit (Eq.~\ref{eq:comp}), and 
$O(\Delta)$ garbled gates and OT instances for each edge in $G_u$ (Eqs.~\ref{eq:joint-and} and~\ref{eq:update-dec}).
In addition, at each round,
the protocol invokes
$2$ instances of $\Pithcgloblocmc{\cdot}{G}$ per neighborhood, in which each node in $N_u$ sends an encrypted secret share to every other node in $N_u$, and the center node $u$ simulates $\Delta - |N_u|$ dummy nodes, each sending an encrypted secret share to every node in $N_u$, incurring a communication cost of $O(\Delta \cdot|N_u|)$ group elements for each neighborhood $G_u$.

In summary, the total communication complexity for each $G_u$ 
consists of $O(\Delta \cdot|N_u|\cdot \lambda)$ bits for the local private multicast (assuming each group element has size $O(\lambda)$);
$O(|N_u|(\ell + \Delta)\lambda)$ bits for garbled gates (where each garbled gate consists of $O(1)$ ciphertexts of size $O(\lambda)$ bits);
and $O(|N_u|(\ell + \Delta)\lambda)$ bits for OT instances (assuming each OT instance has communication complexity $O(\lambda)$) per round.

\ignore{
For each node $v$ distribute binary secret shares of comparison result to all $v'\in N_u\setminus\{v\}$, incurs a topology-hiding local multicast, which requires communication $O(\Delta \cdot |\mathbb{G}|(\Delta+|N_u|))$ for each neighborhood $G_u$.
}

\ignore{
As for eq.~\ref{eq:joint-and}, it requires communication complexity $\Delta$ garbled gates and $\Delta$ OT relations.

For obliviously update MIS membership in eq.~\ref{eq:update-MIS}, it requires $2$ garbled gates and $4$ OT relations.

For pairwise or for the $\mathit{in\_MIS}$, it takes $1$ garbled gates and $2$ OT relations in eq.~\ref{eq:update-pair-dec}.

For each node $v$ distribute binary secret shares of comparison result to all $v'\in N_u\setminus\{v\}$, incurs a topology-hiding local multicast, which requires communication $(\Delta+|N_u|-3)$ ciphertexts in total.
In addition, the center node $u$ simulates the dummy nodes, sending encryption of binary shares of bit $1$ to all $v\in N_u$, this results communication complexity $|N_u|*(\Delta-|N_u|)$ ciphertexts in
total.

Finally, for obliviously update the decision bit for node $u$, it takes communication complexity $\Delta$ garbled gates and $\Delta$ OT relations.

To conclude the total communication complexity for node $u$'s instance is $|N_u|(l+5+2\Delta)$ garbled gates, $|N_u|(l+8+2\Delta)$ OT relations and $|N_u|(4\Delta-6)$ ciphertexts
in each iteration in the main loop.

The upperbound happens when $N_u = \Delta$. Combining with every node runs an instance as the center node, the maximum communication complexity is $\Delta(2\Delta+l+5)$ garbled gates, $\Delta(2\Delta+l+8)$ OT relations and $\Delta(4\Delta-6)$ ciphertexts, per node in each iteration in the main loop.
}

\section{Conclusion and Directions for Future Work}
\label{sec:conc}
In this paper, we study a natural notion of privacy we call {\em Local Privacy} that is relevant to distributed network problems, especially those whose outputs depend on the local topology. A canonical and well-studied example is MIS, which is the problem we address in this paper, developing 
techniques that allow nodes to fully preserve their privacy (as guaranteed by our definition).
\jason{full version addition}
In particular, we show how to make a fast (non-private) algorithm, such as Luby's classical algorithm, private, without (significantly) increasing its running time. We note that the generic 
building blocks we implemented can be 
applied rather straightforwardly to the Minimal Dominating Set (MDS), $(\Delta+1)$-coloring, 
and the Minimal Vertex Cover (MVC) problems to obtain their Locally Private counterparts (note that an MIS is also an MDS and 
the complement of an MIS is an MVC). Further, we believe our Local Privacy techniques could be extended to other (node-centric) problems, such as 
$O(1)$-approximate MVC,
$O(\log n)$-approximate MDS,
\juan{Added. Add time complexity.}
and 
$O(\polylog (n))$-list coloring. We leave this for future work.

\paragraph{AI Disclosure.} 
The authors of this paper utilized AI tools (Claude, Gemini, ChatGPT) to help grammar, notation consistency, style polishing and LaTeX typesetting, 
and verified the correctness and originality of all content including references.

\juan{Commented out crash blurb.}

\ignore{
\subsection{Crash-Tolerant Locally Private Multicast}\label{subsec:crash-tolerant}
\jason{todo: add something in intro/contribution}\jason{done}
In Appendix~\ref{appendix:crash-tolerant}, we show that our local private multicast construction can be extended to tolerate crash failures. 

Unlike~\cite{DBLP:conf/tcc/LaVigneZMMMT18}, which adopt random walk where nodes are not able to detect whether other nodes in the walk crashed; our protocol only require communication between neighbors, and nodes naturally have the ability to detect the crash of their neighbors.

The intuition is as follows. In the real world, each node learns whether its neighbors have crashed; hence the crash information of each node's neighbors is provided as output. Given this crash information, each node acts accordingly. For the center node, upon detecting that a perimeter node has crashed, it treats the crashed node as a dummy node; the security of this follows from the fact that other perimeter nodes cannot distinguish whether a multicaster is a real node or a dummy, as established in the previous subsections. Conversely, if the center node crashes, the perimeter nodes abort the protocol instance. Since the abort decision is fully determined by the crash failure, which is part of the output and thus given to the simulator, we can easily construct a simulator that acts consistently with the real world---aborting if and only if the center node crashes.


However, the primary challenge in constructing a crash-fault-tolerant private MIS lies at the algorithmic level: if an elected node crashes, it may still prevent its neighbors from being selected into the MIS, as the underlying Luby algorithm does not specify a recovery procedure for node crashes. Beyond this, a further complication arises from our protocol structure, in which the center node is responsible for forwarding messages to all its neighbors: if the center node sends messages to only a strict subset of its neighbors before crashing, the remaining neighbors may hold inconsistent states upon its recovery. Combining the above, the construction of a local private MIS algorithm tolerant to crash failures is beyond the scope of this work; we nevertheless identify it as an interesting direction for future work.

} 

\bibliographystyle{plain}
{\small
\bibliography{references}
} 


\appendix
\section{Privacy Leak from Early Termination MIS}\label{appendix:privacy-leak-early-term}

 In this section, we 
 show that opening the MIS result at  the very last round is necessary for privacy. In other words, we show that early termination leaks privacy: a node's termination round reveals information about the graph topology beyond its output.
Consider two graphs on four nodes $\{v_0, v_1, v_2, v_3,v_4\}$:
\begin{tiret}
    \item $A_0$: a path $v_0 - v_1 - v_2 - v_3$.
    \item $A_1$: consisting of edges $(v_0, v_1),(v_2,v_3),(v_3,v_4)$ 
\end{tiret}
In our example, we fix $v_0$'s output being $0$ (not in MIS). We show privacy leakage by showing a distinguisher $\mathcal{D}$ taking $v_0$'s view are able to distinguish whether the graph is $A_0$ or $A_1$ with non-negligible probability. 

In this section, we demonstrate privacy leakage via a game-based security argument. Since game-based security is a strictly weaker notion than simulation-based security, any privacy leakage established in the game-based setting directly implies privacy leakage in the stronger simulation-based security (our definition in Definition~\ref{def:local_priv}). 

In $A_1$: $v_0$ is connected only to $v_1$. $v_0$ is eliminated in the MIS iff $r_{v_0} > r_{v_1}$. Hence, conditioned on $v_0$ outputting $0$, $v_0$ terminates in round $1$ with probability $1-negl(\lambda)$ ($negl(\lambda)$ comes from the event $r_{v_0}=r_{v_1}$):
\[
\Pr[v_0 \text{ terminates in round } 1 \mid out_{v_0} = 0, A_1] = 1.
\]

In $A_0$, $v_0$ is connected to $v_1$, and $v_1$ is connected to $v_2$. Conditioned on $v_0$ outputs $0$, based on Algorithm~\ref{alg:plain-mis} and~\ref{alg:pp-mis}, $v_0$ terminates in round 1 if and only if the $v_1$'s random number of $r_{v_1}$ is smaller than $v_2$'s random number of $r_{v_2}$, which happens with probability $1/2-negl(\lambda)$ ($negl(\lambda)$ comes from the event $r_{v_0}=r_{v_1}$). Hence:
\[
\Pr[v_0 \text{ terminates in round } 1 \mid out_{v_0}=0, A_0] = \frac{1}{2}.
\]

Define the distinguisher $\mathcal{D}$ as follows: Given the view of $v_0$ (denoted $\View_{v_0}$), output $b' = 1$ (guessing $A_1$) if $v_0$ terminates in round 1; otherwise, output $b' = 0$ (guessing $A_0$).
The distinguishing game is defined as follows:
\smallskip
\begin{newenum}
    \item The challenger samples $b \leftarrow \{0,1\}$ uniformly at random.
    \item The challenger runs the protocol on graph $G_b$ and sends the view of $v_0$ to $\mathcal{D}$.
    \item $\mathcal{D}$ outputs a guess $b' \in \{0,1\}$.
\end{newenum}
\smallskip
$\mathcal{D}$'s advantage is then defined as:
\begin{equation*}
\mathsf{Adv}(\mathcal{D}) = \left|\Pr[\mathcal{D}(\View_{v_0}) = 1 \mid out_{v_0}=0, G_1] - \Pr[\mathcal{D}(\View_{v_0}) = 1 \mid out_{v_0}=0, G_0]\right|.
\end{equation*}

Expanding the above expression, we obtain:

\begin{align*}
\hspace{3.5em}\mathsf{Adv}(\mathcal{D}) &= \left|\Pr[\mathcal{D}(\View_{v_0}) = 1 \mid out_{v_0}=0, G_1] - \Pr[\mathcal{D}(\View_{v_0}) = 1 \mid out_{v_0}=0, G_0]\right| \\
&= \left|\Pr[v_0 \text{ terminates in round } 1 \mid out_{v_0}=0, G_1] - \Pr[v_0 \text{ terminates in round } 1 \mid out_{v_0}=0, G_0]\right| \\
&= \left|1 - \frac{1}{2}-negl(\lambda)\right| = \frac{1}{2}-negl(\lambda).
\end{align*}

Since $\mathcal{D}$ achieves advantage $1/2$, which is non-negligible, the view of $v_0$ is distinguishable between $A_0$ and $A_1$. Therefore, early termination leaks topology information beyond $v_0$'s input and output, and the protocol cannot be locally private without deferring the opening to the final round.
\section{Constant-Round 2PC}
\label{appendix:gc}
In this section, we describe Yao's garbled circuit protocol for 2PC~\cite{DBLP:conf/focs/Yao86}.
 \ignore{
 \smallskip
\noindent \textbf{The GMW approach:}\jason{dont think we need gmw (will recheck)}
In the (2-party version of the) GMW protocol~\cite{DBLP:conf/stoc/GoldreichMW87}, 2 parties ($P_0,P_1$) hold additive shares over $\mathbb{F}_2$ of their respective input values.
Each input value $v$ is shared such that $v = \bigoplus_{i=0}^1 [v]_i$.

\begin{itemize}
\item \textbf{XOR Gate.} For $w = u \oplus v$, each party $P_i$ computes locally:
\[
[w]_i = [u]_i \oplus [v]_i.
\]
Since XOR is linear over $\mathbb{F}_2$, this requires no interaction between the parties.

  \item \textbf{AND Gate.} For $w = u \wedge v$, observe that:
\[
w = (u_0 \oplus u_1) \wedge (v_0 \oplus v_1) = (u_0 \wedge v_0) \oplus (u_0 \wedge v_1) \oplus (u_1 \wedge v_0) \oplus (u_1 \wedge v_1).
\]
The local terms $(u_0 \wedge v_0)$ and $(u_1 \wedge v_1)$ are computed independently by $P_0$ and $P_1$ respectively. The cross terms $([u]_0 \wedge [v]_1) \oplus ([u]_1 \wedge [v]_0)$ are evaluated jointly via OT: $P_0$ acts as the $\binom{4}{1}$-OT sender with four messages:
\[
m_{ab} = ([u]_0 \wedge a) \oplus (b \wedge [v]_0) \oplus r, \quad a, b \in \{0,1\},
\]
where $r \leftarrow \{0,1\}$ is a uniformly random mask, and $P_1$ acts as the receiver, selecting using index $([u]_1, [v]_1)$ to obtain $m_{[u]_1, [v]_1}$. Upon completion, $P_0$ holds share $r$ and $P_1$ holds share $([u]_0 \wedge [v]_1) \oplus ([u]_1 \wedge [v]_0) \oplus r$, which together reconstruct the cross terms correctly. Combining all terms, $P_0$ and $P_1$ hold additive secret shares of $w = u \wedge v$.

  \item \textbf{OR Gate.} For $w = u \vee v$, implemented via the identity:
\[
u \vee v = u \oplus v \oplus (u \wedge v),
\]
combining one AND gate (via OT) and two free XOR gates.

\end{itemize}
}
\smallskip

\noindent \textbf{Yao's garbled circuit approach:}
In Yao's garbled circuit~\cite{DBLP:conf/focs/Yao86}, we assume $P_0$ is the \emph{garbler} holding input $x$, and $P_1$ is the \emph{evaluator} holding input $y$. Together, they wich to securely compute $f(x, y)$.
The function $f$ is represented as a Boolean circuit $C$ over input gates (AND, XOR, OR, \ldots). Each gate $g$ has two input wires and one output wire. A wire $w$ carries a bit value in $\{0,1\}$.
For every wire $w$ in the circuit, the garbler assigns two binary strings of length $\ell$ (with $\ell=l(\lambda)$ and $l(\lambda)=c \cdot \lambda$ for some small constant $c \geq 1$), called wire labels (also called keys):
\[
k^w_0,\; k^w_1 \;\gets_R\; \{0,1\}^\ell,
\]
where $k_w^b$ is the label encoding the bit value $b \in \{0,1\}$.

Consider a gate $g$ with input wires $\alpha,\beta$ and output wire $\gamma$, computing $v_\gamma = g(v_\alpha, v_\beta)$. The {\em garbled gate} is a set of four ciphertexts, one per row of the truth table, constructed as:
 
\begin{equation}
  \mathrm{Garble}(g) \;=\; \Bigl\{\; H(k^\alpha_a \,\|\, k^\beta_b \,\|\, gid) \;\oplus\; ( k^\gamma_{g(a,b)}\| 0^{\ell}) \;\Bigm|\; a,b \in \{0,1\} \;\Bigr\}
  \label{eq:basic-garble}
\end{equation}

\noindent where $H:\{0,1\}^* \to \{0,1\}^{2\ell}$ is a hash function (usually modeled as a random oracle) and $gid$ is a unique gate identifier used as a nonce.

Given the active input labels $k^\alpha_{v_\alpha}$ and $k^\beta_{v_\beta}$ for a gate, $P_1$ recovers the output label by computing:
\[
k^\gamma_{v_\gamma}\|0^{\ell} \;=\; H(k^\alpha_{v_\alpha} \,\|\, k^\beta_{v_\beta} \,\|\, gid) \;\oplus\; e
\]
where $e \in \mathrm{Garble}(g)$ is a row in the garbled table. $P_1$ tries each of the four rows $e$ until one decrypts to a string of the valid label format (e.g., a string with a known suffix of $0^\ell$ bits serving as a validity check).

We describe Yao's garbled circuit protocol below:

\begin{algorithm}[H]
\caption{Yao's Garbled-Circuit 2PC Protocol}
\begin{algorithmic}[1]\label{prot-gc}
\Statex \hspace{-\algorithmicindent}\textbf{Pre-Condition:} 
\State \quad $P_0$ holds input $x$ and $P_1$ holds input $y$, where $x,y\in\{0,1\}^{\ell}$
\Statex \hspace{-\algorithmicindent}\textbf{Garbling phase:}
\setcounter{ALG@line}{0}
\State \quad $P_0$ generates labels $k^w_0, k^w_1$ for every wire $w$.
\State \quad For each gate $g$, $P_0$ computes $\mathrm{Garble}(g)$ as in Eq.~\eqref{eq:basic-garble}; randomly permute the four rows. We denote the garbled circuit as $\widetilde{C}$.
\State \quad $P_0$ sends $\widetilde{C}$ and $P_0$'s input labels $\{k^w_{x_i}\}_{i\in\ell}$ to $P_1$.
\State \quad $P_0$ runs $\binom{2}{1}$-OT with $P_1$ to deliver $P_1$'s input labels $\{k^w_{y_i}\}_{i\in\ell}$ without learning $y$.
\Statex \hspace{-\algorithmicindent}\textbf{Evaluation phase:}
\setcounter{ALG@line}{0}
\State \quad With all input labels in hand, $P_1$ evaluates each gate in topological order, results in $P_1$ holding the output wire key $k_{out}^{\mathsf{output}}$.

\Statex \hspace{-\algorithmicindent}\textbf{Opening phase:\footnote{This can be done by $P_0$ sends the output decode labels along with the garbled table. In our application, the output is only revealed in the final phase; we therefore introduce a separate opening phase.}}
\setcounter{ALG@line}{0}
\State \quad $P_1$ send output $k_{out}^{\mathsf{output}}$ to $P_0$.
\State \quad $P_0$ decodes $k_{out}^{\mathsf{output}}$ and gets the result $out$.  
\State \quad $P_0$ sends $out$ to $P_1$.
\end{algorithmic}
\end{algorithm}
In the basic construction, $P_1$ tries all four rows per gate to find the valid decryption—$O(n)$ hash evaluations for an $n$-gate circuit. \emph{Point-and-permute}~\cite{DBLP:conf/uss/MalkhiNPS04} eliminates this linear search.
 For each wire $w$, the garbler chooses a random \emph{select bit} (permutation bit) $p_w \in_R \{0,1\}$, append bit $p_w$ to $k_{0}^{w}$ and $1-p_w$ to $k_{1}^{w}$.
The garbler orders the four rows of each gate's garbled table by the concatenation of the least significant bits (permutation bit). 
 Therefore, the evaluator only needs to decrypt the garbled table row correspond to the permutation bits.

 Recall that the free-XOR technique~\cite{DBLP:conf/icalp/KolesnikovS08} 
 guarantees that XOR gates can be evaluated for free, without interaction of parties.
 The garbler fixes a single uniformly random global offset:
\[
  \Delta \;\gets_R\; \{0,1\}^\ell, \quad \Delta[0] = 1,
\]
where $\Delta[0]$ denotes the least-significant bit, forced to $1$ for compatibility with point-and-permute.
 For every wire $w$, the garbler sets:
\begin{equation}
  k^w_0 \;\gets_R\; \{0,1\}^\ell, \qquad k^w_1 \;=\; k^w_0 \;\oplus\; \Delta.
  \label{eq:freexor-labels}
\end{equation}
 
\noindent Therefore, the two labels for any wire 
differ by exactly $\Delta$.
$\Delta[0] = 1$ forces the LSBs (the permutation bit) to differ.

For an XOR gate $g$ with input wires $\alpha, \beta$ and output wire $\gamma$, the garbler defines:
\[
  k^\gamma_0 \;=\; k^\alpha_0 \;\oplus\; k^\beta_0, \qquad k^\gamma_1 \;=\; k^\gamma_0 \;\oplus\; \Delta.
\]
\noindent Given $k^\alpha_{v_\alpha}$ and $k^\beta_{v_\beta}$, the evaluator can directly compute:
\[
  k^\gamma_{v_\gamma} \;=\; k^\alpha_{v_\alpha} \;\oplus\; k^\beta_{v_\beta}.
\]
Note that no garbled table is generated or transmitted.

\juan{Commented out crash-tolerant THC.}
\ignore{
\paragraph{Conversion between Yao's 
and binary secret-shares.}
\juan{Add a brief description.} 
Different secure computation approach are best suited for different types of operations. Combining them within a single protocol requires converting between different type of secret shares.
This paragraph describe secret sharing conversion from the work of~\cite{DBLP:conf/ndss/Demmler0Z15}.
\begin{itemize}
    \item \textbf{Boolean-to-Yao:} This is similar as running the Yao's garbled circuit protocol:
    $P_0$ samples a fresh wire label $k^0 \in_R \{0,1\}^\kappa$. The two labels for the wire are then:
\[
  k^0 \quad \text{(encoding bit } 0\text{)}, \qquad k^1 = k^0 \oplus \Delta \quad \text{(encoding bit } 1\text{)}.
\]
$P_0$ knows both. To give $P_1$ the correct one, observe that:
 
\begin{itemize}
  \item If $x_1 = 0$: $P_1$ should receive the label encoding $x_0 \oplus 0 = x_0$.
  \item If $x_1 = 1$: $P_1$ should receive the label encoding $x_0 \oplus 1 = 1 - x_0$.
\end{itemize}
 
$P_0$ therefore prepares its two OT sender messages as:
\[
  m_0 \;=\; k^0 \oplus x_0 \cdot \Delta
        \;=\; k^{x_0},
  \qquad
  m_1 \;=\; k^0 \oplus (1-x_0) \cdot \Delta
        \;=\; k^{1-x_0}.
\]
$P_1$ uses $x_1$ as its OT selection bit and receives:
\[
  m_{x_1} \;=\; k^{x_0 \oplus x_1} \;=\; k^x.
\]
The conversion costs one OT operation.
\item \textbf{Yao-to-Boolean:} Converting a Yao share into a Boolean share requires no communication. The reason is that the permutation bits of the two parties' Yao shares already constitute a valid Boolean sharing of $x$.
Recall that the LSB of the Yao's share is:
\[
  [x]^Y_0[0] = k^{0}[0],
  \qquad
   [x]^Y_1[0] = k^{0}[0]\oplus \Delta[0].
\]
$P_0$ holds both $[x]^Y_0,[x]^Y_1$ while $P_1$ holds $[x]^Y_b = k^{0}[0]\oplus b*\Delta[0]$ (with either $b$ being the evaluation result or $P_1$'s input bit).
Recall that from freeXOR~\cite{DBLP:conf/icalp/KolesnikovS08}, $\Delta[0]$ is always set to $1$, in order to have the permutation bit of $[x]^Y_0$ and $[x]^Y_1$ always be different.

$P_0$ boolean share as $[X]^{B}_0 = [x]^Y_0[0]$ and $P_1$ set its boolean share as $[X]^{B}_1 = [x]^Y_b[0]$.

Checking the XOR reconstruction:
\[
  [X]^{B}_0 \oplus [X]^{B}_1
  \;=\; [x]^Y_0[0] \oplus [x]^Y_b[0]
  \;=\;  k^{0}[0]\oplus k^{0}[0]\oplus b*\Delta[0]
  \;=\; b. \quad
\]
\end{itemize}
}
\ignore{
\section{Proxy-aided Local Privacy Computation Sub-protocols}
\paragraph{Generate secret-shared random number.}
The node $u$ and its proxy $p_u$ both draw a uniform random value from ring $Z_{2^{n}}$, with $u$ and $p_u$ holding secret share $x_0,x_1$, respectively. The random value will then be $x=x_0\oplus x_1$.
\paragraph{Sending secret-shared messages.}
\jason{rewrite this as a point to point secure channel?}
In this paragraph, we describe how node $a$ secret shares its message $x$ to node $b$ and its proxy $p_b$.
We start at node $a$ and it's proxy $p_a$ holds the secret shares of node $a$'s message $x$. I.e., node $a$ and its proxy $p_a$ holds $x_0,x_1$, respectively. We intend to have node $b$ holds $x_1$ and node $p_b$ holds $x_0$.

\textbf{Node $a$ is not node b's proxy:}
Before the protocol start, node $p_b$ generates key pair $pk_{pb},sk_{pb}$. $p_b$ sends $pk_{pb}$ to $b$, $b$ then forward $pk_{pb}$ to $a$. Node $b$ also create key pair $pk_{ab},sk_{ab}$. $b$ sends $pk_{ab}$ to $a$, $a$ then forward $pk_{ab}$ to its proxy $p_a$.
\jason{observe here that there is a number of key blowup, the kab can not be reused to talk with other node. If another node d also chose c as its proxy, c will see two times kab, knowing that a and b are connected to a same node. A expensive solution/tradeoff, using MPC. One node has public key as input, another has the secret share. So the party holding the message will not know who this is for. Or we need a weaker security property.}

$p_a$ encrypts $x_1$ with $k_{ab}$, sends it to $a$. $a$ then forward $enc_{k_{ab}}(x_1)$ to $b$, $b$ decrypts and get $x_1$. 

$a$ encrypts $x_0$ with $k_{pb}$, sends it to $b$. $b$ then forward $enc_{k_{pb}}(x_0)$ to $pb$, $pb$ decrypts and get $x_0$. 
\textbf{Node $a$ is node $b$'s proxy:}
In this case, $b$ already holds the secret share of $a$'s message.

\textbf{Notes for achieving fully oblivious.}
The process above needs to run in parallel multiple instances. Each instance choose a different node as proxy, but only one instance contains the real computation (see the sending junk messages paragraph below).
We also require knowledge of maximum degree, and padds the number of messages to proxy equal to the maximum degree. The padding avoid the proxy learning how many neighbors the node has.
\jason{or we need a weaker property}
\jason{This means a blowup in the messages. The blowup factor is linear max-degree*neighbor}

\paragraph{Oblivious state update}
The node and its proxy holding secret shares of the message received and the node's state.
Observer in algorithm.~\ref{alg:plain-mis}, a node updates its state when a condition is met, based on its current state and the messages received from neighboring nodes.
With executing 2pc with the proxy, the node and the proxy holds secret share of the condition flag $flag$. If $flag$ is $1$ then update to the new state, if the $flag$ is 0, keep the old state. This can be done by running 2pc arithmetic computation to securely evaluate $flag*new\textit{-}val+(1-flag)*old\textit{-}val$.
\paragraph{Sending junk messages}
For every message sent, sender includes a secret shared bit $b$. If the message is a junk message, $b$ is $1$. Bit $b$ can then be used for running no-ops. E.g., When a node compares its rank with its neighbor, if neighbor's junk bit $b$ is $1$, then always output $1$ (smaller than), this can be achieved by securely OR $b$; when receiving neighbors 'Not in MIS', if neighbor's junk bit $b$ is $1$ always output $0$ (so does not effect the status), this can be achieve by securely AND $\lnot{b}$.

\paragraph{2pc Comparison.}
This can be done by garbled circuit~\cite{DBLP:conf/focs/Yao86,DBLP:conf/uss/MalkhiNPS04,DBLP:conf/icalp/KolesnikovS08}. 
\paragraph{2pc arithmetic computation}
This can be done by~\cite{DBLP:conf/stoc/GoldreichMW87}.

\paragraph{Open at last round.}
We achieve this by only have the proxy sends its secret share to the node at the last round.
}

\ignore{
\section{Crash Failure toleration of topology hiding multicast}\label{appendix:crash-tolerant}
\jason{redefine the thcmc to include crash neighbors and rounds in the ouptut}
\jason{show simulatable of one instance, then combine it in parallel, then show the simulatable with sequential "parallel instances"}
We extend $\Pithclocmc{v}{m}{G_u}$ to $\Pithclocmccrash{v}{m}{G_u}{\mathit{rnd}}$, which tolerates crash failures. Similar as $\Pithclocmc{v}{m}{G_u}$, the protocol proceeds in two rounds: in the first round (round $\mathit{rnd}$), the sender $v$ sends its ciphertexts to the center node $u$; in the second round (round $\mathit{rnd}+1$), $u$ forwards the ciphertexts to all nodes in $N_u \setminus \{v\}$. The key intuition is that when a the multicaster node $v$ crashed in the first round, the center node treats it as a dummy node by multicasting a uniformly random message on its behalf; conversely, when the center node crashes in either round, the perimeter nodes detect the failure and abort the protocol instance. Furthermore, each node $w$ maintains a crash log $\crashlog{w}$, recording which of its neighbors have crashed and in which round: for the center node $u$, the crash log records crashed perimeter nodes; for each perimeter node $v$, it records whether the center node $u$ has crashed. The crash log $\crashlog{w}$ is treated as part of the output of node $w$.
\begin{algorithm}[H]
\caption{Locally private multicast (crash-tolerant):
$\Pithclocmccrash{v}{m}{G_u}{\mathit{rnd}}$} 
\begin{algorithmic}[1]
\Statex \textbf{Input:} Node $v \in N_u$ is the sender, holds message $m$ and round number $\mathit{rnd}$, as well as the public key set $\{pk_{w}\}_{w \in N_u}\cup \{pk_{x}\}_{x \in D_u}$. All other nodes in $N_u$ also hold $\{pk_{w}\}_{w \in G_u}\cup \{pk_{x}\}_{x \in D_u}$.
\Statex \textbf{Output:} Every node $w \in N_u$ receives $m$.
\Statex \textbf{Storage:} Each node $w \in N_u$ maintains a crash log $\crashlog{w}$ (initialized to $\emptyset$ if in first round), storing tuples $(v, \mathit{rnd})$ for each node $v$ detected to have crashed in round $\mathit{rnd}$.\jason{put the crashlog to input?}
\Statex \textbf{Protocol:}
\State $v$ encrypts $m$ under each public key in $\{pk_{w}\}_{w \in N_u \setminus \{v\}}\cup \{pk_{x}\}_{x \in D_u}$, producing the ciphertext set $\{\mathsf{Enc}_{pk_{w}}(m), pk_{w}\}_{w \in G_u \cup D_u\setminus\{v\}}$, and sends it to $u$. \textbf{Upon crash detection:}
\begin{itemize}
    \item If $v$ detects that $u$ has crashed, $v$ records $(u, \mathit{rnd})$ in $\crashlog{v}$ and aborts.
    \item If $u$ detects that $v$ has crashed, $u$ records $(v, \mathit{rnd})$ in $\crashlog{u}$ if $(v, \cdot) \notin \crashlog{u}$. Regardless, $u$ samples $\tilde{m} \leftarrow \{0,1\}^{|m|}$ uniformly at random and produces the ciphertext set $\{\mathsf{Enc}_{pk_{w}}(\tilde{m}), pk_{w}\}_{w \in N_u \cup D_u\setminus\{v\}}$ on behalf of $v$.
\end{itemize}
\State $u$ forwards each ciphertext $\mathsf{Enc}_{pk_{w}}(m)$ to its corresponding recipient $w \in N_u$, who decrypts it and obtains $m$. \textbf{Upon crash detection:}
\begin{itemize}
   \item If $v$ has crashed, $u$ has already produced a ciphertext set on behalf of $v$ in Step 1, $u$ forwards each ciphertext $\mathsf{Enc}_{pk_{w}}(\tilde{m})$ to its corresponding recipient $w \in N_u\setminus\{v\}$.
    \item If any $w \in N_u \setminus \{v\}$ detects that $u$ has crashed, $w$ records $(u, \mathit{rnd}+1)$ in $\crashlog{w}$ and aborts.
    \item If any $u$ detects $w \in N_u \setminus \{v\}$ has crashed, $u$ records $(w, \mathit{rnd}+1)$ in $\crashlog{w}$ and aborts.
\end{itemize}
\end{algorithmic}\label{alg:thc-loc-mc-crash}
\end{algorithm}
\jason{proof intuition: only the rnd matters, which specific crash does not matter
because it node only accept at a single step in a instance specificed by round. for v, it receive nothing, for w, it only receive at one step from v, for other nodes, they also only receive at one step}
\begin{lemma}\label{lemma:sim-plm-crash}
    Protocol $\Pithclocmccrash{v}{\cdot}{\cdot}{\cdot}$ satisfies Local Privacy
    (Definition~\ref{def:local_priv}).
\end{lemma}
\begin{proof}
  \jason{the proof is copied from the non-crash version, need revision.}
Recall from Def.~\ref{def:local_priv} that a protocol satisfies Local Privacy if, for every node $v'$ participating in the computation, there exists a probabilistic polynomial-time simulator $S_{\Pithclocmccrash{v}{m}{G_u}{\mathit{rnd}},v'}$ such that with only the knowledge of $v^\prime$'s input/output (the output includes the crash log) and $\Inp_{v'}(G)$, it produces a view for $v'$ that is computationally indistinguishable from the one produced by the actual protocol execution, which implies that the protocol does not leak anything beyond $\Inp_{v'}(G)$ and $out_{v'}$.
We break the proof into three cases: 
\begin{newenum}
\item \textbf{$v'$ is the sender:}
$v^\prime$'s input include its original knowledge about the graph, including in particular that it is in $N_u$ and message $m$, and it does not receive 
an output; therefore, the simulator construction is straightforward.
\item \textbf{$v'$ is a receiver:}
In this case, $v'$ receives message $m$ and $\crashlog{v'}$ as output. If $(u, \cdot) \in \crashlog{v'}$, the simulator simply aborts the protocol instance, consistent with the real world behavior. Otherwise, if $u$ does not crash, the simulator computes the ciphertext received by $v'$ using the fact that $v'$'s public key $pk_{v'}$ is included in $\Inp_{v'}(G)$; the simulator therefore sends $\mathsf{Enc}_{pk_{v'}}(m)$ to $v'$ over edge $(u, v')$, which is also included in $\Inp_{v'}(G)$. By the semantic security (IND-CPA) of the encryption scheme (e.g., ElGamal), the real and simulated ciphertexts are computationally indistinguishable, and both correctly decrypt to $m$.

\item \textbf{$v' = u$:} 
In this case, the simulator needs to simulate the message the center node $u$ receives from the sender $v$. If $(v, \cdot) \in \crashlog{u}$, the simulator samples $\tilde{m} \leftarrow \{0,1\}^{|m|}$ uniformly at random and produces the ciphertext set $\{\mathsf{Enc}_{pk_{w}}(\tilde{m}), pk_{w}\}_{w \in N_u \cup D_u \setminus \{v\}}$ on behalf of $v$, consistent with the real protocol. Otherwise, the simulator sends encryptions $\{\mathsf{Enc}_{pk_{w}}(0), pk_{w}\}_{w \in N_u \cup D_u}$ on the edge connecting $v$ to $u$, which is included in $\Inp_u(G)$. Since $u$ does not hold any secret keys of its neighbors or dummy nodes, it cannot decrypt any of the ciphertexts. Combined with the semantic security (IND-CPA) of the encryption scheme, the real and simulated ciphertexts are computationally indistinguishable, and indistinguishability follows.
\end{newenum} 
\end{proof}
\paragraph{Parallel composition of crash tolerant local private multicast.}
Next, 
we proceed to show the security of composing parallel instances of $\Pithclocmccrash{v}{m}{G_u}{\mathit{rnd}}$, where all composed instances start at the same round. For $\Pithcgloblocmccrash{\cdot}{\mathit{rnd}}{G}$, composing parallel instances of $\Pithclocmccrash{v}{\cdot}{G_{v_j}}{\mathit{rnd}}$ to serve as a general building block for locally private algorithms, we impose an additional restriction beyond Definition~\ref{def:local_priv-rand-out}, as in $\Pithcgloblocmc{\cdot}$: namely, that for all instances $\Pithclocmccrash{v}{m}{G_{v_j}}{\mathit{rnd}}$, the message $m$ must be independent and uniformly random. The reason is the same as in $\Pithcgloblocmc{\cdot}{G}$: consider a node $v$ participating in multiple neighborhood instances. If $v$'s randomness is fixed across instances, the messages $v$ multicasts will follow a correlated distribution, and another node $v'$ that shares more than one neighborhood with $v$ could infer that there exists a node connected to more than one of $v'$'s neighbors --- information that lies strictly beyond $v'$'s initial graph information $\Inp_{v'}(G)$.

Similarly, we require that crash events are independent of the topology. Otherwise, if two neighbors of $v$, say $w$ and $w'$, crash simultaneously, $v$ may infer whether $w$ and $w'$ are connected to each other, leaking topology information beyond $\Inp_v(G)$.

Similar to $\Pithcgloblocmc{\cdot}$, we define the crash tolerant global local private multicast protocol by composing parallel executions of crash tolerant local private multicast protocol within each neighborhood $G_{v_i}$. Without loss of generality, we consider the scenario where each node $w \in N_{v_i}$ multicast a message to other nodes in $N_{v_i}$. Each local multicast instance is indexed by $(G_{v_i}, w)$, denoting that $w$ multicast a message $m^{G_{v_i}}_{w}$ to all nodes within $N_{v_i}$. Furthermore, 
we denote $M$ as the set of union of all such messages across all instances, defined formally as: \\
\[
M \triangleq \bigcup_{v_i \in V} \Big(\bigcup_{w \in D_{v_i}\cup N_{v_i}} m^{G_{v_i}}_{w}\Big)
\]

    With the notation and setup established above, we formally define the crash tolerant global local private multicast protocol as follows:
\[
\Pithcgloblocmccrash{M}{\mathit{rnd}}{G}\triangleq \Big\|_{v_i \in V} \Big(\Big\|_{w \in D_{v_i}\cup N_{v_i}} \Pithclocmccrash{w}{m^{G_{v_i}}}{G_{v_i}}{\mathit{rnd}}\Big).
\]

We then proceed to prove that under the assumption of $m\in M$ is uniformly random, the parallel composed $\Pithcgloblocmccrash{M}{\mathit{rnd}}{G}$ satisfies Definition~\ref{def:local_priv-rand-out}.

\begin{lemma}\label{lemma:parallal-thc-loc-mc-crash}
Protocol $\Pithcgloblocmccrash{\cdot}{\cdot}{\cdot}$ satisfies local privacy with simulatable output (Definition~\ref{def:local_priv-rand-out}), provided that all messages $m \in M$ are independently and uniformly random, and the crash event of any node $w$ is independent of the crash event of any other node $w'$.
\end{lemma}
\begin{proof}
 We show a simulator $S_{\Pithcgloblocmccrash{M}{\mathit{rnd}}{G},v}$
    that satisfy def.~\ref{def:local_priv-rand-out}. 

     In other words, $S_{\Pithcgloblocmccrash{M}{\mathit{rnd}}{G},v}$ satisfies:
    \[
    \bigl\{\, (out_v, S_{\Pithcgloblocmccrash{M}{\mathit{rnd}}{G},v}(\Inp_v(G), out_v,in_v)) : out_v \leftarrow \mathsf{OutDist}_{A,v}(\Inp_v(G),in_v) \,\bigr\}
    \]
    \[
    \;\approx_{\mathrm{c}}\;
    \bigl\{\, (\Out_v({\cal E}), \View_v({\cal E})) : {\cal E} \gets \exec_{\Pithcgloblocmccrash{M}{\mathit{rnd}}{G}}(G,in) \,\bigr\}
    \]
    when all the messages multicasted are uniformly random.
    
    There may be multiple parties intend to multicast a message to a neighborhood in parallel.
    Without loss of generality (which is also the scenario in our private MIS construction), we prove the scenario every node $v$ intends to send a different message to each neighborhood $G_{v_i}$, which $v$ resides in. 

    Recall we have:
\[
\Pithcgloblocmccrash{M}{\mathit{rnd}}{G}\triangleq \Big\|_{v_i \in V} \Big(\Big\|_{w \in D_{v_i}\cup N_{v_i}} \Pithclocmccrash{v}{m^{G_{v_i}}}{G_{v_i}}{\mathit{rnd}}\Big).
\]
Without loss of generality, fix an arbitrary ordering of the instances $\Pithclocmccrash{v}{m^{G_{v_i}}}{G_{v_i}}{\mathit{rnd}}$ and label them $1, \dots, p$, where $p$ is the total number of instances.

    We proceed to prove the security in hybrid argument.
    For $i = 0, 1, \dots, p$, define the hybrid $H_i$ as the experiment in which the first $i$ instances $\Pithclocmccrash{v}{m^{G_{v_i}}}{G_{v_i}}{\mathit{rnd}}$ (according to the fixed ordering) are executed as the real protocol, while the remaining $q - i$ instances are replaced by their simulated counterparts. That is:
\[
H_i \triangleq \underbrace{\Big\|_{k=1}^{i} \Pi_{k}}_{\textit{real}} \; \underbrace{\Big\|_{k=i+1}^{q} S_{k}}_{\textit{simulated}},
\]
where $\Pi_k$ denotes the $k$-th  $\Pithclocmccrash{v}{m^{G_{v_k}}}{G_{v_k}}{\mathit{rnd}}$, under the fixed labeling, and $S_k$ denotes the $k$-th $S_{\Pithclocmccrash{v}{m^{G_{v_k}}}{G_{v_k}}{\mathit{rnd}},v}$.
Observe that $H_0$ corresponds to the fully simulated execution and $H_q$ corresponds to the real execution.

We now show that for every $1\leq i \leq q$, the hybrids $H_{i}$ and $H_{i-1}$ are computationally indistinguishable. 

$H_{i-1}$ and $H_i$ differ only in the $i$-th instance: in $H_{i-1}$, instance $i$ is simulated via $S_i$, whereas in $H_i$, instance $i$ is the real protocol $\Pi_i$. All other instances $k \neq i$ are identical across $H_{i-1}$ and $H_i$. Hence, it suffices to argue indistinguishability in the $i$-th instance and that the remaining instances are independent of 
the $i$-th instance.

Without loss of generality, in the $i$-th instance, node $w\in N_{v_k}\cup D_{v_k}$ multicast message $m^{G_{v_k}}_{w}$ to all nodes $w'\in N_{v_{k}}\setminus\{w \}$, we therefore can write the $i$-th instance as $\Pithclocmccrash{v}{m^{G_{v_k}}}{G_{v_k}}{\mathit{rnd}}$ and its corresponding simulator as $S_{\Pithclocmccrash{w}{m^{G_{v_k}}}{G_{v_k}}{\mathit{rnd}},v}$.\michele{notation hard to read}

To simulate, the simulator samples an uniformly random message $m^{G_{v_k}}_{w}$ then reuse the same construction of simulator in Lemma~\ref{lemma:sim-plm-crash}. 

Since the output $m^{G_{v_k}}_{w}$ fed into both the real and simulated executions is uniformly at random, and the indistinguishability of the protocol messages follows directly from Lemma~\ref{lemma:sim-plm-crash}, the joint distribution of protocol messages and outputs is identical in the real and simulated worlds regardless any neighbors of $v_k$ crashes.

Furthermore,
 we claim that the $i$-th instance is independent of all other instances in the hybrids. We argue this formally for each case:
 
For $v$ being a perimeter node in $G_{v_k}$: By Lemma~\ref{lemma:sim-plm-crash}, for node $v \in N_{v_k}$ (recall that by definition $N_{v_k}$ excludes the center $v_k$, so $v$ is a perimeter node) participating in $\Pithclocmccrash{w}{m^{G_{v_k}}}{G_{v_k}}{\mathit{rnd}}$, there exists a simulator $S_{\Pithclocmccrash{w}{m^{G_{v_k}}}{G_{v_k}}{\mathit{rnd}},v}$ that, given the outputs $m$ and $\crashlog{v}$ together with $\Inp_v(G)$, can simulate the view of $v$ in $\Pithclocmccrash{w}{m^{G_{v_k}}}{G_{v_k}}{\mathit{rnd}}$. Since $\crashlog{v}$ records only whether the neighboring nodes (in this case, only the center node $v_k$) has crashed, the crash status of other perimeter nodes $w \in N_{v_k}$ is not captured in $\crashlog{v}$. Consequently, from $v$'s perspective, the view when the perimeter multicaster $w$ crashes is indistinguishable from the view when $w$ does not crash. Furthermore, the simulated message received by $v$ consists of encryptions of $m$ under the receiving node's public key, together with the plaintext $m$ itself. Since $m$ is sampled independently and uniformly at random across all instances, and the encryption of a uniformly random plaintext yields a uniformly random ciphertext, the views of the perimeter nodes are independent across all instances.

As if the center node ${v_k}$ crashes, $v$ as a perimeter node in the protocol instance $\Pithclocmccrash{w}{m^{G_{v_k}}}{G_{v_k}}{\mathit{rnd}}$, simply abort that instance. By assuming the crash of any node is independent, the view of $v$ are independent across all instances.

For $v$ being the center node $v_k$: If the multicaster $w$ does not crash, $v$ receives only a set of ciphertexts and public keys. Since the public keys are fixed and identically distributed in both the real and simulated worlds (as they are part of the input fed into both executions), and the ciphertexts are encryptions of independently and uniformly random plaintexts, the view of the center node carries no correlation across instances and is therefore independent of all other instances in both worlds. In the case where $w$ crashes, $v$ receives nothing and hence no message needs to be simulated. By the assumption that crash events are mutually independent, the view of $v$ remains independent across all instances.

Thus, $H_{i}$ and $H_{i-1}$ are indistinguishable.

Repeating the above argument for every $i \in \{1, \dots, q\}$ and invoking transitivity of computational indistinguishability, we conclude that
\[
H_0 \approx_c H_1 \approx_c \cdots \approx_c H_q,
\]
and hence the fully simulated execution $H_0$ is computationally indistinguishable from the real execution $H_q$.
\end{proof}

} 

\end{document}